\documentclass[twocolumn]{aastex701}
\usepackage{textcomp}
\usepackage{graphicx}
\usepackage{placeins}
\usepackage{subcaption}
\usepackage{caption}
\usepackage[varg]{txfonts}  

\begin{document}
\title{Divergent Dynamical Histories: Planet and Brown Dwarf Eccentricities from exoGRAVITY \footnote{Based on observations collected at the European Southern Observatory under ESO programmes 1104.C-0651(B), 1104.C-0651(F), 109.238N.002, 109.238N.004, 1104.C-0651(D), 110.249U.001, 109.238N.001, 60.A-9102(J), 109.238N.003, 114.27UV.001, 109.238N.001, 109.238N.003, 1104.C-0651(C), 1103.B-0626(E), 1104.C-0651(B), 1104.C-0651(G), 1103.B-0626(D), 1104.C-0651(D), 109.238N.003, 109.238N.004, 109.238N.002, 109.238N.004, 109.238N.001, 109.238N.003, 1104.C-0651(G), 109.238N.003, 109.238N.001, 0101.B-0576(H)}}

\author[0000-0003-1278-4722]{Jonathan Roberts}
\affiliation{Center for Interdisciplinary Exploration and Research in Astrophysics (CIERA), Northwestern University, 1800 Sherman Avenue, Evanston, IL 60201, USA}
\email{jonathanroberts572@gmail.com}
\affiliation{Department of Physics and Astronomy, Northwestern University, 2145 Sheridan Road, Evanston, IL 60208, USA}

\author[0000-0003-0774-6502]{Jason~J.~Wang}
\email{jason.wang@northwestern.edu}
\affiliation{Center for Interdisciplinary Exploration and Research in Astrophysics (CIERA), Northwestern University, 1800 Sherman Avenue, Evanston, IL 60201, USA}
\affiliation{Department of Physics and Astronomy, Northwestern University, 2145 Sheridan Road, Evanston, IL 60208, USA}

\author{K.~Abd~El~Dayem}
\email{Karim.Abdeldayem@obspm.fr}
\affiliation{LIRA, Observatoire de Paris, Universit\'e PSL, CNRS, Sorbonne Universit\'e, Universit\'e Paris Cit\'e, 5 place Jules Janssen, 92195 Meudon, France}

\author{R.~Abuter}
\email{rabuter@eso.org}
\affiliation{European Southern Observatory, Karl-Schwarzschild-Stra\ss e 2, 85748 Garching, Germany}

\author{A.~Amorim}
\email{antonio.amorim@sim.fc.ul.pt}
\affiliation{Universidade de Lisboa - Faculdade de Ci\^encias, Campo Grande, 1749-016 Lisboa, Portugal}
\affiliation{CENTRA - Centro de Astrof\' isica e Gravita\c c\~ao, IST, Universidade de Lisboa, 1049-001 Lisboa, Portugal}

\author{W.~O.~Balmer}
\email{wbalmer1@jhu.edu}
\affiliation{Department of Physics \& Astronomy, Johns Hopkins University, 3400 N. Charles Street, Baltimore, MD 21218, USA}
\affiliation{Space Telescope Science Institute, 3700 San Martin Drive, Baltimore, MD 21218, USA}

\author{M.~Benisty}
\email{benisty@mpia.de}
\affiliation{Univ. Grenoble Alpes, CNRS, IPAG, 38000 Grenoble, France}

\author{J.-P.~Berger}
\email{bergejea@univ-grenoble-alpes.fr}
\affiliation{Univ. Grenoble Alpes, CNRS, IPAG, 38000 Grenoble, France}

\author[0009-0001-3428-1029]{A.~Bernardi}
\email{andrea.bernardi@mail.udp.cl}
\affiliation{Instituto de Estudios Astrof\'isicos, Facultad de Ingenier\'ia y Ciencias, Universidad Diego Portales, Av. Ej\'ercito Libertador 441, Santiago, Chile}
\affiliation{Millennium Nucleus on Young Exoplanets and their Moons (YEMS)}

\author{H.~Beust}
\email{herve.beust@univ-grenoble-alpes.fr}
\affiliation{Univ. Grenoble Alpes, CNRS, IPAG, 38000 Grenoble, France}

% ...


\begin{abstract}
Orbital eccentricity is a powerful tracer of the formation and dynamical history of substellar companions. Direct imaging has uncovered a growing population of wide-orbit giant planets and brown dwarfs ($\sim$3--7,000~au, $\sim$2--75~$M_\mathrm{Jup}$), yet individual eccentricities remain poorly constrained by short observational baselines. We overcome this by obtaining new high-precision \textsc{GRAVITY} interferometry for 13 systems, enabling revised orbital fits for 12 of these companions. Compiling all available literature astrometry, we construct a sample of $27$ planetary-mass companions and $46$ brown dwarfs for population-level modeling. Using hierarchical Bayesian analysis, we identify a stark dynamical boundary at $12 \pm 2~M_\mathrm{Jup}$ ($z$-score = $4.3$) separating two distinct eccentricity populations. Companions below this threshold (2--12~$M_\mathrm{Jup}$) exhibit a distribution heavily skewed toward low eccentricities, peaking at $e = 0$. In contrast, the 12--75~$M_\mathrm{Jup}$ population displays a broader distribution peaking near $e \sim 0.5$. We conclude these distinct mass regimes reflect a transition in dominant formation mechanisms near the deuterium-burning limit, an alignment we interpret as coincidental rather than physically driven by fusion. Furthermore, we find a strong dependence on system architecture: multi-planet systems are dynamically cold, exhibiting significantly lower eccentricities than single-planet systems and single brown dwarfs ($z = 4.6$). Ultimately, the low eccentricities of planetary-mass and multi-companion systems strongly support formation via core accretion in a protoplanetary disk, where gas damping circularizes orbits. Conversely, the more eccentric distribution of wide-orbit brown dwarfs suggests formation via gravitational disk instability, which naturally yields dynamically hotter architectures.
\end{abstract}

\section{Introduction}

Orbital eccentricity is one of the most powerful diagnostics of the formation and dynamical evolution of exoplanetary systems. In the simplest theoretical picture, giant planets assembling within a protoplanetary disk are expected to form on nearly circular and coplanar orbits, as interactions with the surrounding gas efficiently damp deviations from circularity (e.g., \citealt{armitage2013}). Departures from these low-eccentricity initial conditions therefore encode a system’s subsequent dynamical history. Eccentricities may be excited through a variety of mechanisms, including planet--planet scattering \citep{RasioFord1996,juric2008,dawson2013}, secular interactions with distant companions such as Kozai--Lidov forcing \citep{naoz2016}, resonant perturbations, or gravitational torques arising from the disk itself \citep{goldreich2003}. Conversely, dissipative processes can act to circularize planetary orbits over time. While tidal interactions with the host star \citep{ogilvie2014} efficiently damp the eccentricities of close-in planets, they are negligible for wide-separation companions, where any early circularization would instead be driven by dynamical friction from residual gas or planetesimals \citep{Duffell_2015, morbidelli2018}. As a result, the population-level eccentricity distribution across a wide range of companion masses and orbital separations provides a sensitive probe of the relative importance of these physical processes. 

For planets on short-period orbits ($a \lesssim 1~\mathrm{au}$), radial velocity surveys spanning more than three decades have revealed an eccentricity distribution that exhibits multiple distinct components, including a pile-up at low eccentricities and a broad tail extending to high values \citep{butler2006, udry2007, mayor2011, wright2011, rosenthal2021}. Although a substantial fraction of close-in planets reside on nearly circular orbits, eccentricities extend across much of the bound range, reflecting the combined imprint of formation and post-formation dynamical evolution. The prevalence of low-eccentricity systems is broadly consistent with expectations from core accretion, which naturally produces circular orbits within gaseous protoplanetary disks \citep{Kipping2013}. At the same time, the presence of a pronounced high-$e$ tail provides compelling evidence for the widespread operation of dynamical excitation mechanisms following disk dispersal. Several processes have been proposed to explain this excitation, with collisions, ejections, and general planet--planet scattering playing a dominant role in shaping the final eccentricity distributions \citep{RasioFord1996, Chatterjee2008, juric2008, Marleau2019, frelikh2019, Gilbert_2026, Blunt_2026}. Additional mechanisms include long-term secular interactions with distant companions \citep{FabryckyTremaine2007, Naoz2013}, perturbations from stellar fly-bys \citep{DeRosaKalas2019}, and interactions between planets and their natal disks \citep{Duffell_2015}.

At wide orbital separations, direct imaging has revealed a rapidly growing population of young, self-luminous giant planets and brown dwarfs spanning projected separations of approximately 3 to 7,000~au and companion masses of $\sim$2--75~$M_{\mathrm{Jup}}$ (e.g., \citealt{zuckerman2009}; \citealt{bowler2016}). A diverse set of formation pathways has been proposed to explain these objects, including core accretion or pebble-assisted growth within protoplanetary disks \citep{pollack1996,lambrechts2012,lambrechts2014}, gravitational instability in massive disks \citep{boss1997,durisen2007}, stellar-like fragmentation during molecular cloud collapse \citep{bate2009}, and dynamical scattering driven by massive inner companions \citep{boss2006,veras2009,scharf2009}.

These formation channels predict qualitatively distinct orbital eccentricity distributions. Companions formed in disks via core accretion are expected to originate on nearly circular orbits, with substantial eccentricities arising only through subsequent dynamical excitation. In contrast, objects formed through gravitational instability or cloud fragmentation are predicted to occupy broad, dynamically hot eccentricity distributions more akin to those of stellar binaries.

For individual directly imaged systems, eccentricities often remain weakly constrained due to the limited orbital coverage provided by short astrometric time baselines. However, population-level inference using hierarchical Bayesian modeling (HBM) enables recovery of the underlying eccentricity distribution from an ensemble of partially observed orbits \citep{hogg2010}. Applying this approach to a sample of 27 directly imaged companions, \citet{Bowler_2020} found evidence for distinct eccentricity distributions between giant planets ($<15~M_{\mathrm{Jup}}$) and brown dwarfs ($15$--$75~M_{\mathrm{Jup}}$), providing an early indication that these populations may form through different mechanisms. More recently, studies have highlighted the methodological hurdles inherent in modeling these sparsely sampled orbits. \citet{doo_2023} showed that derived eccentricity distributions are highly sensitive to the choice of orbital priors, proposing observable-based priors to mitigate biases in partially observed orbits. Building on this, \citet{nagpal2023} demonstrated that HBM reconstructions are equally sensitive to population-level hyperprior choices, further emphasizing the challenges posed by small sample sizes and limited astrometric baselines in inferring the true shape of the underlying eccentricity distribution.

Over the past several years, these limitations have been substantially mitigated by the advent of interferometric astrometry from \textsc{GRAVITY}. Operating at the Very Large Telescope Interferometer, \textsc{GRAVITY} delivers astrometric precision at the tens of microarcsecond level—representing up to an order-of-magnitude improvement over traditional adaptive optics imaging for favorable targets \citep{gravity2019,GravityCollaboration:2020a}. This dramatic gain in precision has enabled the detection of orbital curvature and acceleration in systems previously consistent with linear motion, yielding substantially tighter eccentricity constraints and enabling more robust population-level inference.

In this work, we build upon the analyses of \citet{Bowler_2020} and \citet{nagpal2023} by presenting the results of a multi-year astrometric monitoring campaign of dozens of directly imaged companions with \textsc{GRAVITY}. By combining these newly available astrometric time series with updated direct-imaging measurements, we re-examine the eccentricity distribution of wide-orbit substellar companions. The expanded dataset offers significant improvements in orbital constraints, providing both an increased sample size and a more sensitive test of mass-dependent structure in the eccentricity distribution. Furthermore, we perform a suite of hierarchical Bayesian modeling experiments to explore potential secondary dependencies. Specifically, we test for differences between single- and multi-companion systems. For each subdivision, we repeat the inference using multiple prior prescriptions on the population-level eccentricity parameters—including uniform, Gaussian, and log-uniform priors—to assess the robustness of our conclusions to hyperprior assumptions.

In this paper, we assemble and uniformly analyze the full set of direct-imaging and \textsc{GRAVITY} astrometry currently available for wide-orbit substellar companions, derive updated orbital solutions, and recalculate stellar line-of-sight obliquities for 16 systems using revised stellar rotation periods, radii, and projected rotational velocities. Section~2 describes the observational data and astrometric compilation. Section~3 presents updated orbital fits and stellar obliquity estimates for systems with new measurements. In Section~4, we perform population-level inference and quantify the statistical evidence for two distinct eccentricity populations. Section~5 discusses the implications for formation pathways and the nature of the planet--brown dwarf boundary.

\section{Observations}

\subsection{GRAVITY Observations}
We present new astrometric measurements for 15 directly imaged substellar companions, obtained with the GRAVITY instrument \citep{GravityCollaboration:2017a} on the Very Large Telescope Interferometer (VLTI) at the European Southern Observatory (ESO). These observations were conducted to refine the orbital solutions and assess the dynamical architectures of the systems. We derive updated orbital parameters for 12 of these companions. For $\beta$ Pic b and c, while new GRAVITY measurements were obtained, the timing of these observations relative to their orbits did not provide additional leverage on the existing posteriors. Specifically, the new epochs did not capture phases of high orbital curvature or acceleration that were not already tightly constrained by previous monitoring. Therefore, rather than refitting, we adopt the robust orbital solutions from \citet{lacour_2021}. The VLTI combines the light from either four 8.2 m Unit Telescopes (UTs) or four 1.8 m Auxiliary Telescopes (ATs), enabling near-infrared interferometry with microarcsecond precision. GRAVITY operates in the K band (2.0–2.4 $\mu$m) and uses dual-field interferometry, which allows a bright reference star to be used for fringe tracking while a fainter companion is observed simultaneously. This phase-referencing capability is essential for obtaining high-accuracy relative astrometry of brown dwarf and exoplanet companions, whereas relative astrometry of brighter stellar binaries can typically be achieved without this dual-field mode.

All observations in this study were carried out using GRAVITY’s dual-field mode in either on-axis or off-axis configurations, depending on target brightness and separation. The host stars served as phase reference sources when possible.  The observations were obtained under the ExoGRAVITY program through ESO Program IDs [1104.C-0651(B), 1104.C-0651(F), 109.238N.002, 109.238N.004, 1104.C-0651(D), 110.249U.001, 109.238N.001, 60.A-9102(J), 109.238N.003, 114.27UV.001, 109.238N.001, 109.238N.003, 1104.C-0651(C), 1103.B-0626(E), 1104.C-0651(B), 1104.C-0651(G), 1103.B-0626(D), 1104.C-0651(D), 109.238N.003, 109.238N.004, 109.238N.002, 109.238N.004, 109.238N.001, 109.238N.003, 1104.C-0651(G), 109.238N.003, 109.238N.001, 0101.B-0576(H)]. A complete observing log, including dates, exposure times, and observing conditions for all targets, is summarized in Table~\ref{tab:observing_log}.

\begin{deluxetable*}{lccccccc}
    \tablewidth{\textwidth}
    \tablecaption{Orbital Parameters for Benchmark Directly Imaged Companions \label{tab:orbital_params}}
    \tablehead{
        \colhead{\textbf{Name}} &
        \colhead{\textbf{$a$ (AU)}} &
        \colhead{\textbf{$e$}} &
        \colhead{\textbf{$i$ (deg)}} &
        \colhead{\textbf{$\omega$ (deg)}} &
        \colhead{\textbf{$\Omega$ (deg)}} &
        \colhead{\textbf{$M_\mathrm{tot}$ ($M_\odot$)}} &
        \colhead{\textbf{$M_\mathrm{comp}$ ($M_\mathrm{Jup}$)}} 
    }
    \startdata
    CD$-$35 2722 B & $63.9^{+6.2}_{-6.2}$ & $0.79^{+0.05}_{-0.05}$ & $150.2^{+12.4}_{-12.4}$ & $195^{+20}_{-20}$ & $284^{+25}_{-25}$ & $0.43^{+0.05}_{-0.05}$ & \nodata \\
    HD 984 B & $13.20^{+0.05}_{-0.05}$ & $0.370^{+0.001}_{-0.001}$ & $119.41^{+0.13}_{-0.13}$ & $263.5^{+1.0}_{-179.5}$ & $202.65^{+0.39}_{-179.80}$ & $1.26^{+0.01}_{-0.01}$ & $59.3^{+6.3}_{-9.0}$ \\
    HD 1160 B & $70^{+21}_{-9}$ & $0.46^{+0.16}_{-0.26}$ & $89.90^{+0.77}_{-0.77}$ & $177^{+60}_{-43}$ & $244.38^{+0.12}_{-180.00}$ & $2.01^{+0.06}_{-0.06}$ & $22^{+49}_{-19}$ \\
    HD 4113 C & $29.7^{+3.4}_{-1.4}$ & $0.41^{+0.16}_{-0.05}$ & $94.83^{+0.64}_{-0.90}$ & $351.6^{+7.5}_{-296.2}$ & $215.8^{+3.3}_{-0.8}$ & $1.66^{+0.05}_{-0.05}$ & $45.0^{+22.0}_{-10.0}$ \\
    HD 4747 B & $9.66^{+0.11}_{-0.11}$ & $0.69^{+0.01}_{-0.01}$ & $44.42^{+0.84}_{-0.84}$ & $80.67^{+0.57}_{-0.57}$ & $276.71^{+0.91}_{-0.91}$ & $0.91^{+0.04}_{-0.04}$ & $57.1^{+2.6}_{-2.3}$ \\
    HR 7672 B & $16.59^{+0.14}_{-0.14}$ & $0.43^{+0.01}_{-0.01}$ & $97.35^{+0.11}_{-0.11}$ & $85.70^{+0.25}_{-0.25}$ & $151.7^{+0.1}_{-0.1}$ & $1.15^{+0.04}_{-0.04}$ & $78.2^{+1.4}_{-1.3}$ \\
    HD 95086 b & $49.4^{+5.5}_{-2.5}$ & $0.14^{+0.04}_{-0.06}$ & $166.3^{+7.5}_{-9.3}$ & $181^{+115}_{-63}$ & $124^{+113}_{-56}$ & $1.7^{+0.1}_{-0.1}$ & $7.1^{+14.8}_{-5.2}$ \\
    HIP 64892 b & $148^{+63}_{-39}$ & $0.46^{+0.39}_{-0.29}$ & $81.0^{+3.6}_{-8.1}$ & $183^{+135}_{-136}$ & $143^{+175}_{-9}$ & $2.35^{+0.09}_{-0.09}$ & $17^{+32}_{-13}$ \\
    HR 3549 B & $69.3^{+3.2}_{-3.3}$ & $0.62^{+0.02}_{-0.05}$ & $161.6^{+7.0}_{-10.4}$ & $202^{+36}_{-17}$ & $213^{+39}_{-18}$ & $2.30^{+0.15}_{-0.15}$ & $9^{+31}_{-7}$ \\
    $\mu^2$ Sco b & $260^{+101}_{-59}$ & $0.52^{+0.31}_{-0.29}$ & $68.0^{+7.7}_{-20.2}$ & $178^{+122}_{-62}$ & $239^{+16}_{-166}$ & $9.1^{+0.3}_{-0.3}$ & $15^{+30}_{-13}$ \\
    PZ Tel B & $25.3^{+2.3}_{-1.1}$ & $0.61^{+0.03}_{-0.03}$ & $91.41^{+0.12}_{-0.12}$ & $206^{+9}_{-174}$ & $59.0^{+180.0}_{-0.1}$ & $1.3^{+0.2}_{-0.2}$ & $44^{+23}_{-18}$ \\
    HIP 39017 B & $22.3^{+7.0}_{-4.1}$ & $0.48^{+0.30}_{-0.27}$ & $109^{+12}_{-6}$ & $165^{+103}_{-74}$ & $244^{+9}_{-174}$ & $1.61^{+0.27}_{-0.27}$ & $22.50^{+18.00}_{-12.00}$ \\
    HIP 81208 B & $43^{+27}_{-9}$ & $0.45^{+0.13}_{-0.21}$ & $36^{+22}_{-18}$ & $143^{+118}_{-59}$ & $121^{+105}_{-83}$ & $2.58^{+0.06}_{-0.06}$ & $22.00^{+24.00}_{-15.00}$ \\
    \enddata
    \tablecomments{The values presented here are the result of updated orbital fits incorporating new GRAVITY astrometry. $\beta$ Pictoris b \& c are excluded from this table, as their new GRAVITY epochs did not provide additional leverage over existing posteriors; their adopted orbital parameters are listed with the full population sample in Table \ref{tab:astrometry_sample}. Empty values (\nodata) indicate that the companion mass was not fit during the orbital fitting process.}
\end{deluxetable*}

\subsection{Calibration and Data Reduction}

For off-axis observations, astrometric calibration followed the procedure described in \citet{Lacour_2020}, using well-characterized binary systems as phase-reference calibrators drawn from \citet{GravityCollaboration:2020a}. The calibrator stars used for each target are listed in Table \ref{appendix:observing_log_appendix}
Raw data were reduced using the ESO GRAVITY pipeline \citep{Lapeyrere:2014a}, version 1.6.6 (Public Release, 1 March 2024)\footnote{\url{https://www.eso.org/sci/software/pipelines/gravity}}. Following basic reduction, we processed the data using the open-source \texttt{exogravity} analysis pipeline\footnote{\url{https://gitlab.obspm.fr/mnowak/exogravity}}, which isolates the companion signal from stellar contamination. The metrology zero point was determined using the calibrator binaries, and the companion’s interferometric signal was modeled following the approach detailed in \citet{GravityCollaboration:2020a}, combining a point-source model for the companion with a baseline- and time-dependent polynomial model for the host star.
Astrometric positions were extracted by computing $\chi^{2}$ maps over the fiber field of view and identifying the minimum value corresponding to the best-fit position of the companion, consistent with the method outlined by \citet{Blunt_2023}. The associated uncertainties were estimated from the scatter in position measurements across individual exposures within each epoch \citep[e.g.,][]{GravityCollaboration:2020a}, providing robust estimates that incorporate both random and systematic contributions. The final astrometric measurements for all targets are reported in Table \ref{tab:astrom}. 

\subsection{Literature and Archival Data}
For the systems where we present updated orbital solutions, we incorporated all available literature and archival astrometric measurements to complement our new \textsc{GRAVITY} epochs. By combining these historical observations with our new data, we establish the long temporal baselines necessary to effectively constrain orbital curvature. A comprehensive list of every object included in our population-level analysis, along with the origin of its orbital parameters, is provided in Table \ref{tab:orbit_compilation}. For the subset of these systems where we present updated fits, the specific compilation of relative astrometry used is detailed in Table \ref{tab:astrometry_sample}. We note an important distinction for our population-level analysis: while we compiled an exhaustive astrometric dataset for our own orbit fitting, for systems where we instead adopted existing orbital posteriors directly from the literature those original analyses did not necessarily incorporate this full historical dataset.

Our new \textsc{GRAVITY} astrometry improves the precision of previous measurements by approximately an order of magnitude in both right ascension and declination, substantially refining these orbital constraints. For selected targets, additional information such as relative radial velocities from high-resolution spectroscopy \citep[e.g.,][]{zhang2024} was incorporated when available. These measurements provide line-of-sight velocity offsets between the companion and host, which help resolve degeneracies in inclination and true mass.

Furthermore, for systems with available long-term proper motion data, we included constraints from the Hipparcos--Gaia Catalog of Accelerations (HGCA; \citealt{brandt_2018,brandt_tim_2021_edr3}) to further refine our updated orbital solutions by capturing the dynamical motion of the host stars. Together, the interferometric astrometry, historical archival astrometry, and available RV and proper motion measurements provide a comprehensive dataset for the robust orbit fitting described in Section~\ref{sec:updated_orbits}.

\section{Updated Orbit Fits}
\label{sec:updated_orbits}
\subsection{Orbital Modeling Methodology}

To derive the posterior distributions for the orbital elements of our sample, we utilized the \texttt{orbitize!} software package \citep{Blunt2024}, which employs a parallel-tempered affine-invariant Markov chain Monte Carlo (MCMC) algorithm to fit relative astrometry. 
For the majority of our sample, high-precision VLTI/GRAVITY astrometry provides the dominant orbital constraints. Because many of our systems feature young host stars or spectral types where obtaining precise stellar radial velocities is challenging, incorporating RV data would introduce potential complications for minimal informational gain. Consequently, stellar radial velocities were excluded from our baseline MCMC framework. However, for a select subset of companions (e.g., HR 7672 B and HD 4113 C) orbiting older, solar-like stars where robust radial velocities are straightforward to obtain, these data were incorporated into the joint fit to break specific kinematic degeneracies.


For each system, our MCMC framework utilized 20 temperatures and 1000 walkers. We computed a total of $5 \times 10^7$ orbits across all walkers, discarding the first 140,000 steps as burn-in to ensure robust convergence. The resulting chains were subsequently thinned by a factor of 10 to mitigate autocorrelation. Computations were parallelized across 52 threads to optimize computational efficiency. 

The adopted priors for our orbital fits reflect standard physical and geometric assumptions for directly imaged companions. We applied a log-uniform prior to the semimajor axis and a uniform prior between 0 and 1 for the eccentricity. The inclination was drawn from a sine prior from $0^\circ$ to $180^\circ$ to account for geometric projection, while the argument of periastron and longitude of ascending node were assigned uniform priors across all possible angles. System-specific Gaussian priors were applied to the total system mass and parallax based on established literature values and \textit{Gaia}~DR3 astrometry, respectively. A complete summary of the adopted baseline priors is provided in Table~\ref{tab:orbital_priors}.

While the detailed orbital parameters for each system are discussed individually below, we note that across the 12 revised systems, our updated fits yield parameter distributions that are highly consistent with prior literature values. Notably, the inclusion of our new high-precision astrometry has decreased the uncertainties on orbital eccentricity by up to a factor of 2.0 compared to previously published constraints.

\begin{deluxetable*}{lcc}
    \tablewidth{\textwidth}
    \tablecaption{Adopted Priors for Orbital Modeling
    \label{tab:orbital_priors}}
    \tablehead{
        \colhead{\textbf{Parameter}} & 
        \colhead{\textbf{Symbol}} & 
        \colhead{\textbf{Prior}}
    }
    \startdata
    Semi-major axis             & $a$                 & Log-uniform \\
    Eccentricity                & $e$                 & Uniform [0, 1] \\
    Inclination                 & $i$                 & Sine [$0^\circ$, $180^\circ$] \\
    Argument of periastron      & $\omega$            & Uniform [$0^\circ$, $360^\circ$] \\
    Longitude of ascending node & $\Omega$            & Uniform [$0^\circ$, $360^\circ$] \\
    Total System Mass           & $M_\mathrm{tot}$    & Normal (System specific) \\
    Parallax                    & $\pi$               & Normal (System specific)
    \enddata
\end{deluxetable*} 

\subsection{CD--35 2722 B}

CD--35~2722~B is a young L4$\pm$1 brown dwarf companion originally discovered by \citet{Wahhaj_2011} during the Gemini NICI Planet-Finding Campaign \citep{Liu_2010}. For our orbital analysis, we adopt the total system mass of $0.43 \pm 0.05~M_{\odot}$ utilized by \citet{Bowler_2020}, alongside an updated \textit{Gaia}~DR3 parallax of $44.7203 \pm 0.0128$~mas \citep{gaiaedr3}.

The addition of the \textsc{GRAVITY} data substantially improves the constraints on the system's orbital architecture. Our updated fit yields a semimajor axis of $a = 60^{+3}_{-5}$~au and strongly favors a highly eccentric orbit with $e = 0.71^{+0.06}_{-0.04}$. While these parameters fall well within the broader credible intervals previously derived by \citet{Bowler_2020}, the unparalleled astrometric precision of our new measurements significantly tightens the posterior distributions, definitively reinforcing the high-eccentricity nature of the companion's orbit (Figure~\ref{fig:orbits_set1}).

\subsection{HD 1160 B}

The low-mass companion HD~1160~B, along with the wider tertiary HD~1160~C at $\approx 5''$, was discovered during the Gemini NICI Planet-Finding Campaign \citep{Nielsen_2012}. Subsequent characterization by \citet{Garcia_2017} classified HD~1160~B as a mid-M dwarf with a highly age-dependent mass estimate of $35$--$90\,M_\mathrm{Jup}$. More recently, \citet{Curtis_2019} identified the HD~1160 system as a likely member of the $\approx 120$~Myr Pisces--Eridanus stream; at this age, the inferred mass of the companion approaches the stellar regime at $\approx 0.12\,M_\odot$. For our orbital modeling, we adopt a total system mass of $2.2 \pm 0.06~M_{\odot}$ \citep{siess_2000} and an updated \textit{Gaia}~DR3 parallax of $8.277 \pm 0.035$~mas \citep{gaiaedr3}.

Previous orbital constraints for this system relied on imaging epochs spanning 2002 to 2018 \citep{Nielsen_2012, maire2016, Currie_2018, Bowler_2020}. In our analysis, we augment this historical baseline with three new high-precision \textsc{GRAVITY} astrometric epochs. 

The addition of the interferometric \textsc{GRAVITY} data resolves a nearly edge-on configuration. Our updated fit yields a semimajor axis of $a = 70^{+21}_{-9}$~au and an eccentricity of $e = 0.46^{+0.2}_{-0.3}$, with the posterior distribution peaking near $e \approx 0.5$ (Figure~\ref{fig:orbits_set1}).

\subsection{HD 4747 B}

HD~4747~B is a substellar companion that has been extensively characterized through both long-term radial velocity monitoring of its host star \citep{Butler_2017} and nearly a decade of high-contrast imaging spanning multiple facilities, including Keck/NIRC2, Gemini/GPI, VLT/NACO, and VLT/SPHERE \citep{Crepp_2016, Crepp_2018, Peretti_2019}. Consistent with the methodology of \citet{Brandt_2020}, our analysis excludes the anomalous position angle measurements from GPI in favor of the high-precision astrometry presented by \citet{Peretti_2019}. For our orbital modeling, we adopt a host star mass of $0.856 \pm 0.014~M_\odot$ \citet{Peretti_2019}.

The addition of the interferometric \textsc{GRAVITY} measurements further refines the system's orbital architecture. Our updated fit yields a tightly constrained semimajor axis of $a = 9.66^{+0.10}_{-0.10}$~au and an eccentricity of $e = 0.69 \pm 0.01$, alongside an orbital inclination of $44.43 \pm 0.90^\circ$. While these parameters remain fully consistent with the architecture proposed by \citet{Brandt_2019}, the exquisite precision of the new astrometry significantly tightens the posterior distributions (Figure~\ref{fig:orbits_set1}).

\subsection{HR 7672 B}

HR~7672~B is an L-type brown dwarf companion originally discovered by \citet{Liu2002} using adaptive optics imaging. For our updated orbital analysis, we adopt a host star mass of $1.08 \pm 0.04~M_\odot$ \citet{Brandt_2019} alongside a \textit{Gaia}~DR3 parallax of $56.2693 \pm 0.0433$~mas \citep{gaiaedr3}.

To build upon previous orbital constraints, we incorporate three new high-precision \textsc{GRAVITY} astrometric epochs. We additionally include host star radial velocities from \citet{rosenthal2021} alongside Hipparcos--Gaia absolute astrometry in our fit.

\begin{figure*}[t]
    \centering
    \begin{minipage}{0.48\textwidth}
        \centering
        \includegraphics[width=\linewidth]{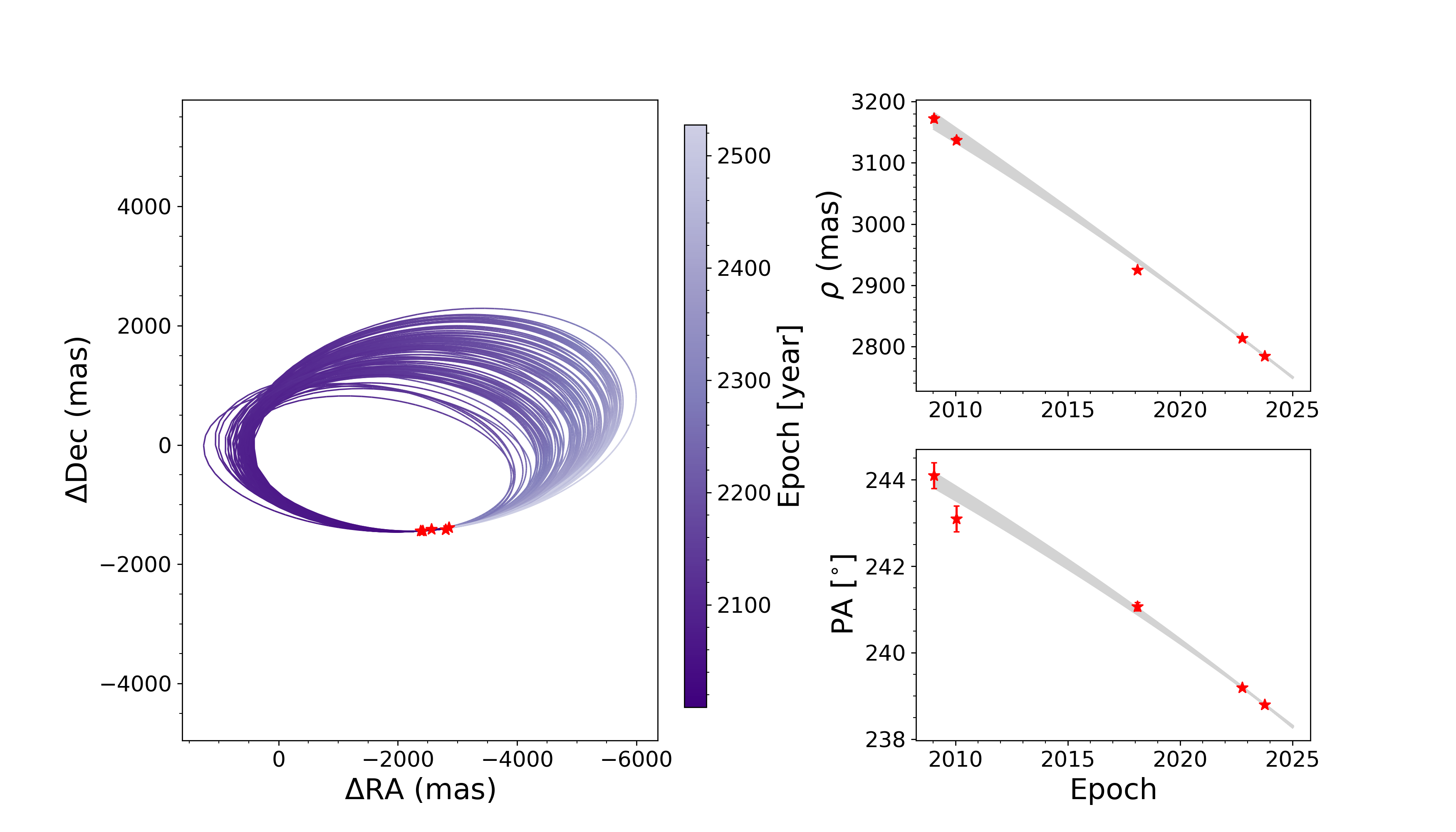}
        \par\vspace{0.3em}
        {\small CD-35 2722 b}
    \end{minipage}
    \hfill
    \begin{minipage}{0.48\textwidth}
        \centering
        \includegraphics[width=\linewidth]{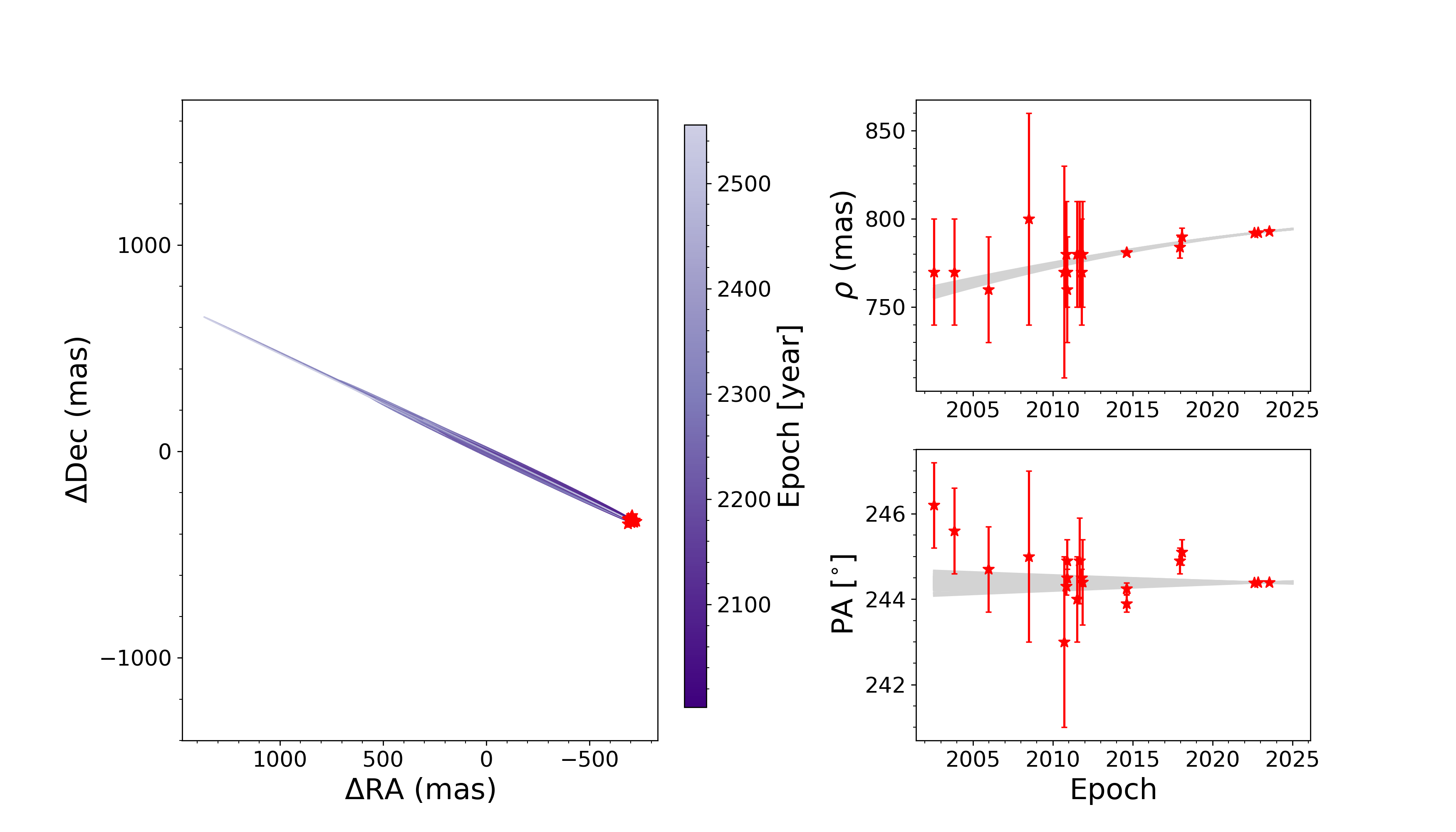}
        \par\vspace{0.3em}
        {\small HD 1160 b}
    \end{minipage}

    \vspace{0.8em}

    \begin{minipage}{0.48\textwidth}
        \centering
        \includegraphics[width=\linewidth]{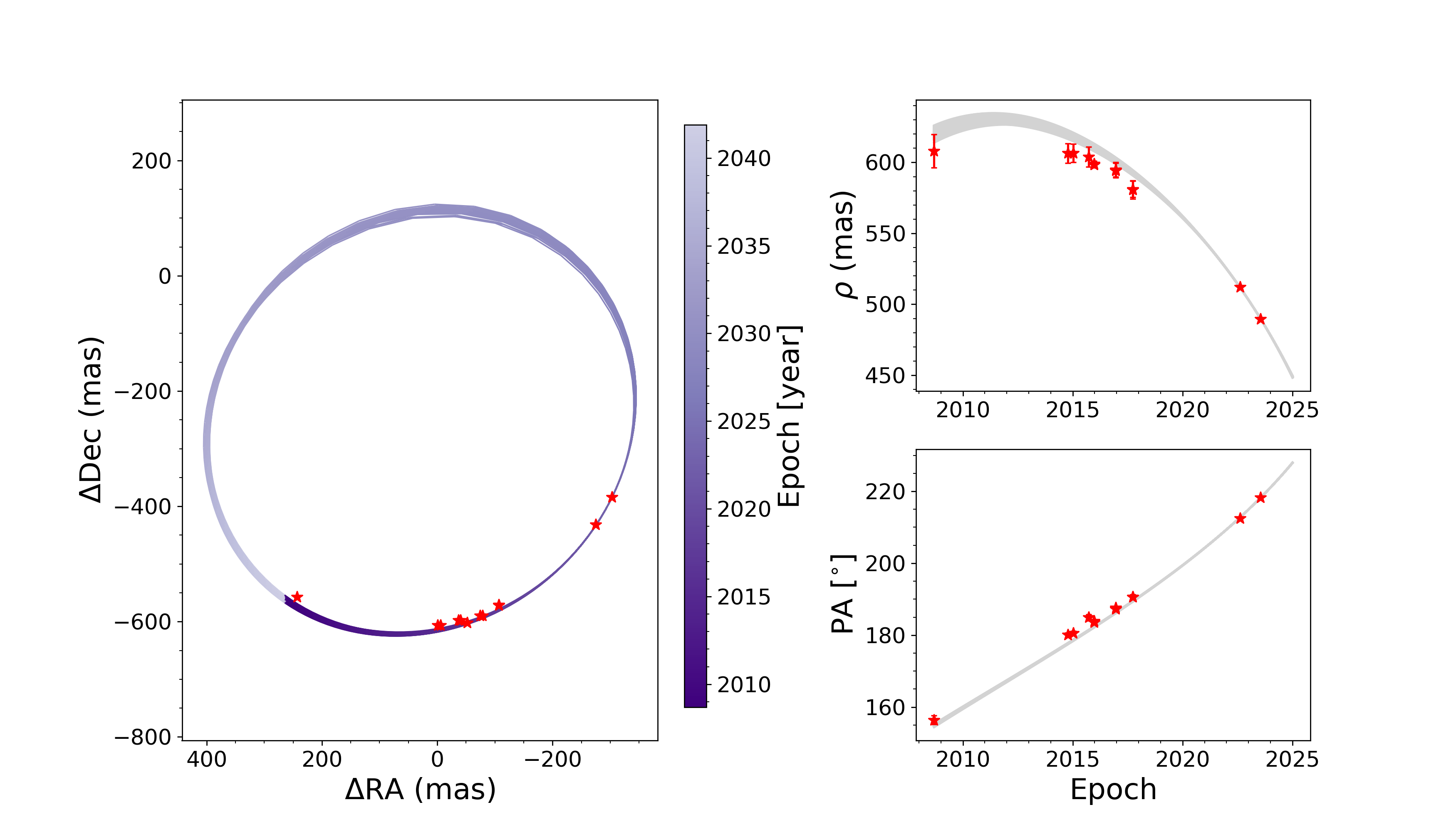}
        \par\vspace{0.3em}
        {\small HD 4747 b}
    \end{minipage}
    \hfill
    \begin{minipage}{0.48\textwidth}
        \centering
        \includegraphics[width=\linewidth]{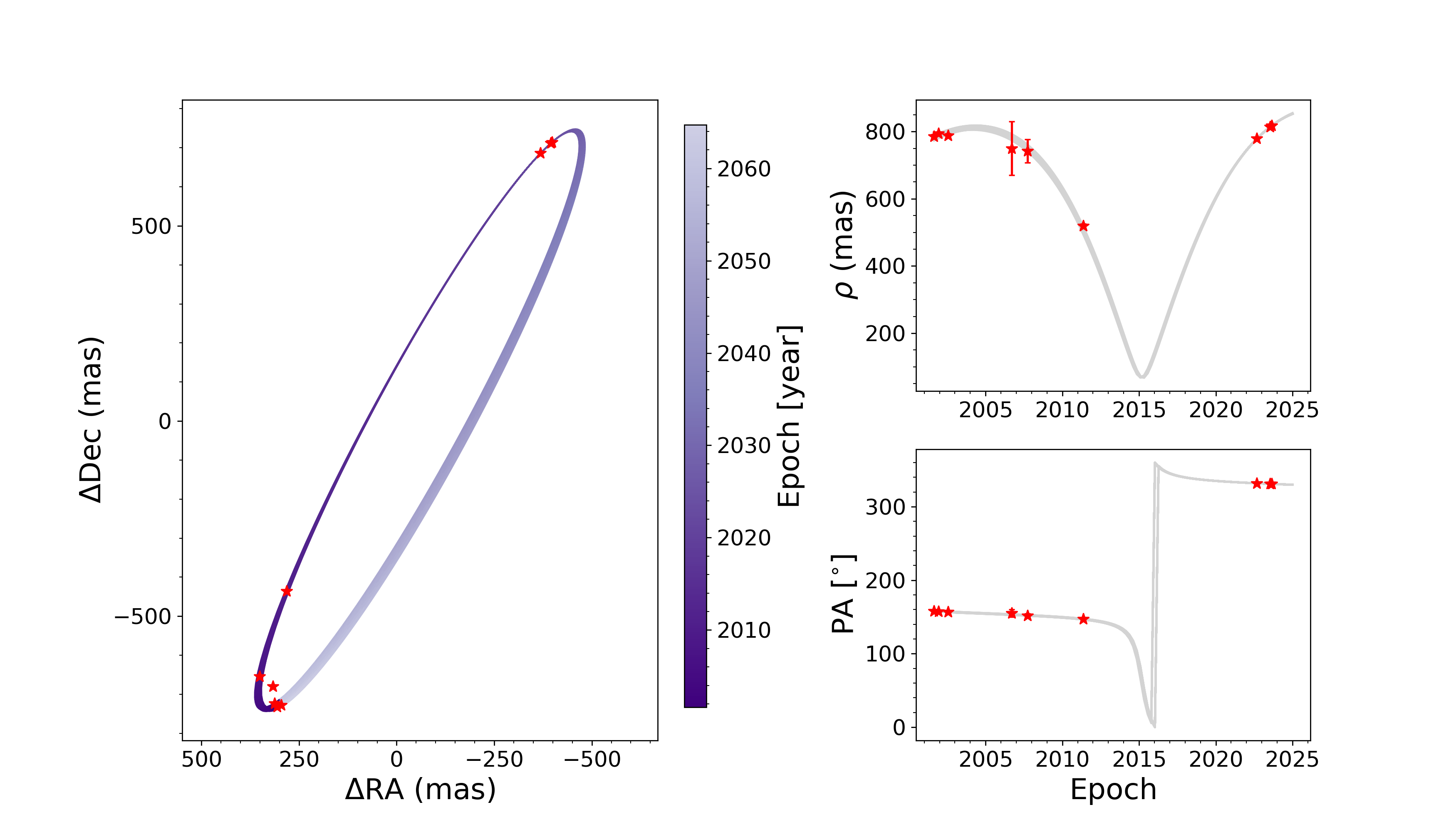}
        \par\vspace{0.3em}
        {\small HR 7672 b}
    \end{minipage}

    \caption{Updated orbit fits for CD-35 2722 B, HD 1160 b, HD 4747 b, and HR 7672 b. For each system, the left subpanel displays the relative astrometry ($\Delta$RA vs.\ $\Delta$Dec) of the companion. Red stars denote the observational data, while the shaded tracks represent a random subset of orbits drawn from the posterior distribution, colored by epoch. The right subpanels show the projected separation ($\rho$, top right) and position angle (PA, bottom right) as a function of time, with grey bands illustrating the model spread.}
    \label{fig:orbits_set1}
\end{figure*}

The combination of interferometric astrometry, relative radial velocities, and host star proper motion anomalies yields a tightly constrained orbital architecture. Our updated fit yields a semimajor axis of $a = 16.59^{+0.14}_{-0.13}$~au and an eccentricity of $e = 0.43 \pm 0.01$. These new measurements significantly extend the temporal and observational coverage of HR~7672~B, providing refined dynamical constraints that align with previous studies while further improving the precision of the system's orbital parameters (Figure~\ref{fig:orbits_set1}).

\subsection{HD 984 B}

HD~984~B is a substellar companion originally identified by \citet{Meshkat2015} and subsequently analyzed in population-level studies such as \citet{Bowler_2020}. For our updated orbital modeling, we adopt a host star mass of $1.20 \pm 0.01~M_\odot$ \citep{HD984_1,HD984_2} alongside a \textit{Gaia}~DR3 parallax of $21.877 \pm 0.025$~mas \citep{gaiaedr3}. To further refine the dynamical constraints, we also incorporate proper motion anomalies from the HGCA into our joint fit.

The inclusion of these recent interferometric measurements resolves much of the previous orbital ambiguity, yielding a substantially more tightly constrained solution. Our updated fit gives a semimajor axis of $a = 13.2 \pm 0.1$~au and confirms a moderate eccentricity of $e = 0.37 \pm 0.01$. By anchoring the orbit with \textsc{GRAVITY} astrometry, these results significantly refine the dynamical architecture of the system compared to earlier analyses that relied solely on traditional high-contrast imaging (Figure~\ref{fig:orbits_set2}).

\subsection{HD 4113 C}

HD~4113~C is a cold, late-T brown dwarf companion first directly imaged by \citet{Cheetham2018} using VLT/SPHERE. Their initial characterization revealed a significant tension between the object's model-derived isochronal mass ($\sim 36~M_{\mathrm{Jup}}$) and its dynamical mass ($\sim 66~M_{\mathrm{Jup}}$), hinting at the potential presence of an unresolved sub-companion. For our updated orbital modeling, we focus our fit exclusively on this sub-companion, HD~4113~C. We do not perform a fit for HD~4113~b, as its omission does not meaningfully impact the derived orbital eccentricity, the primary parameter of interest for our comparative analysis of these populations. For a more accurate mass estimate and a comprehensive joint orbital fit of both components B and C, we refer the reader to Matthews et al.\ (in prep.). To ground our fit, we adopt the host star mass of $1.05 \pm 0.04~M_{\odot}$ \citet{Cheetham2018} and utilize a \textit{Gaia}~DR3 parallax of $23.8256 \pm 0.024$~mas.

To build upon the foundational 27-year radial velocity and imaging baseline established by \citet{Cheetham2018}, we incorporate two new epochs of high-precision \textsc{GRAVITY} interferometric astrometry. Furthermore, we augment the dynamical constraints by including updated host star proper motion anomalies from the HGCA, alongside long-term archival Keck/HIRES stellar radial velocities \citet{Butler_2017}. 

\begin{figure*}[t]
    \centering
    \begin{minipage}{0.48\textwidth}
        \centering
        \includegraphics[width=\linewidth]{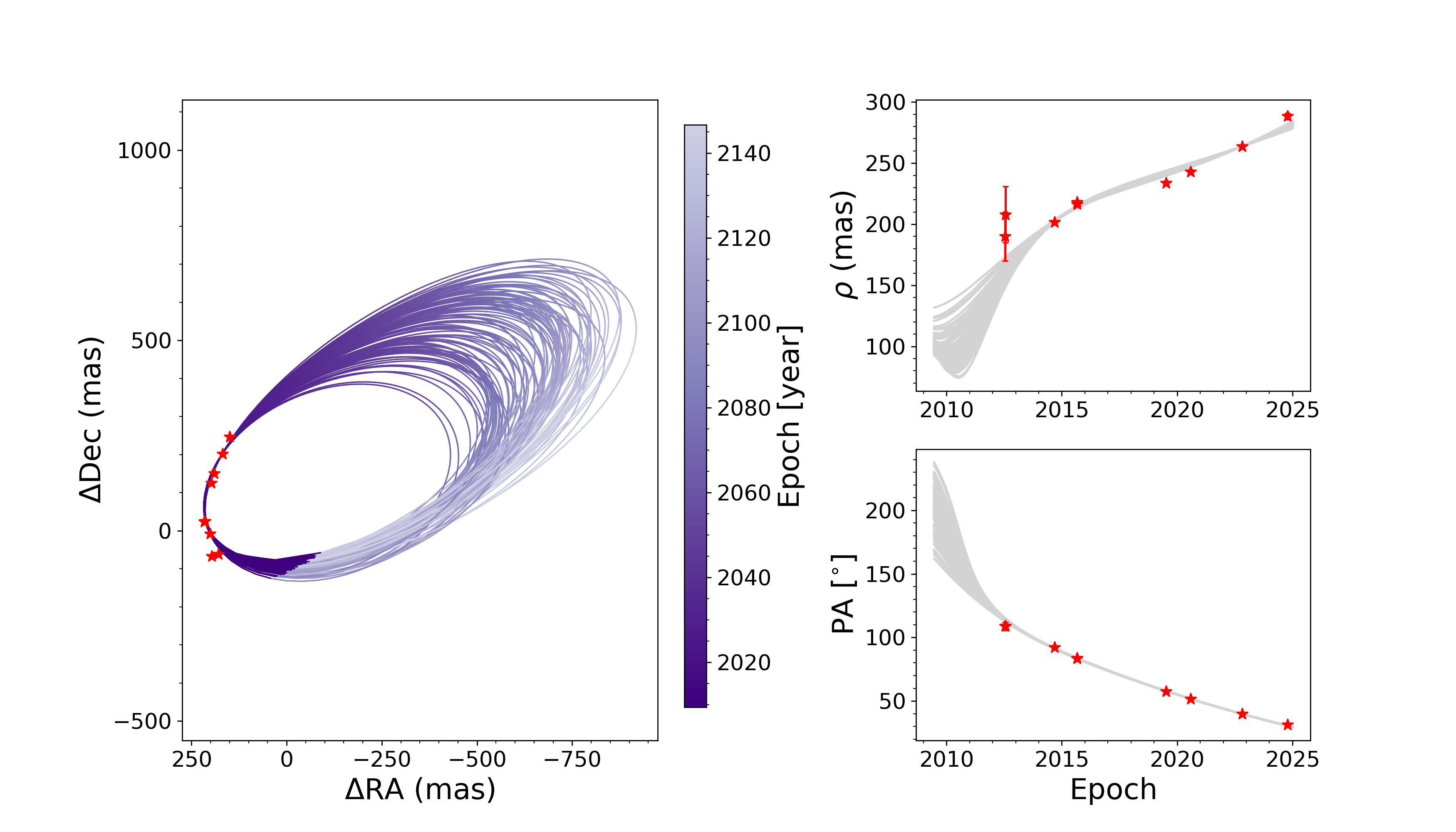}
        \par\vspace{0.3em}
        {\small HD 984 B}
    \end{minipage}
    \hfill
    \begin{minipage}{0.48\textwidth}
        \centering
        \includegraphics[width=\linewidth]{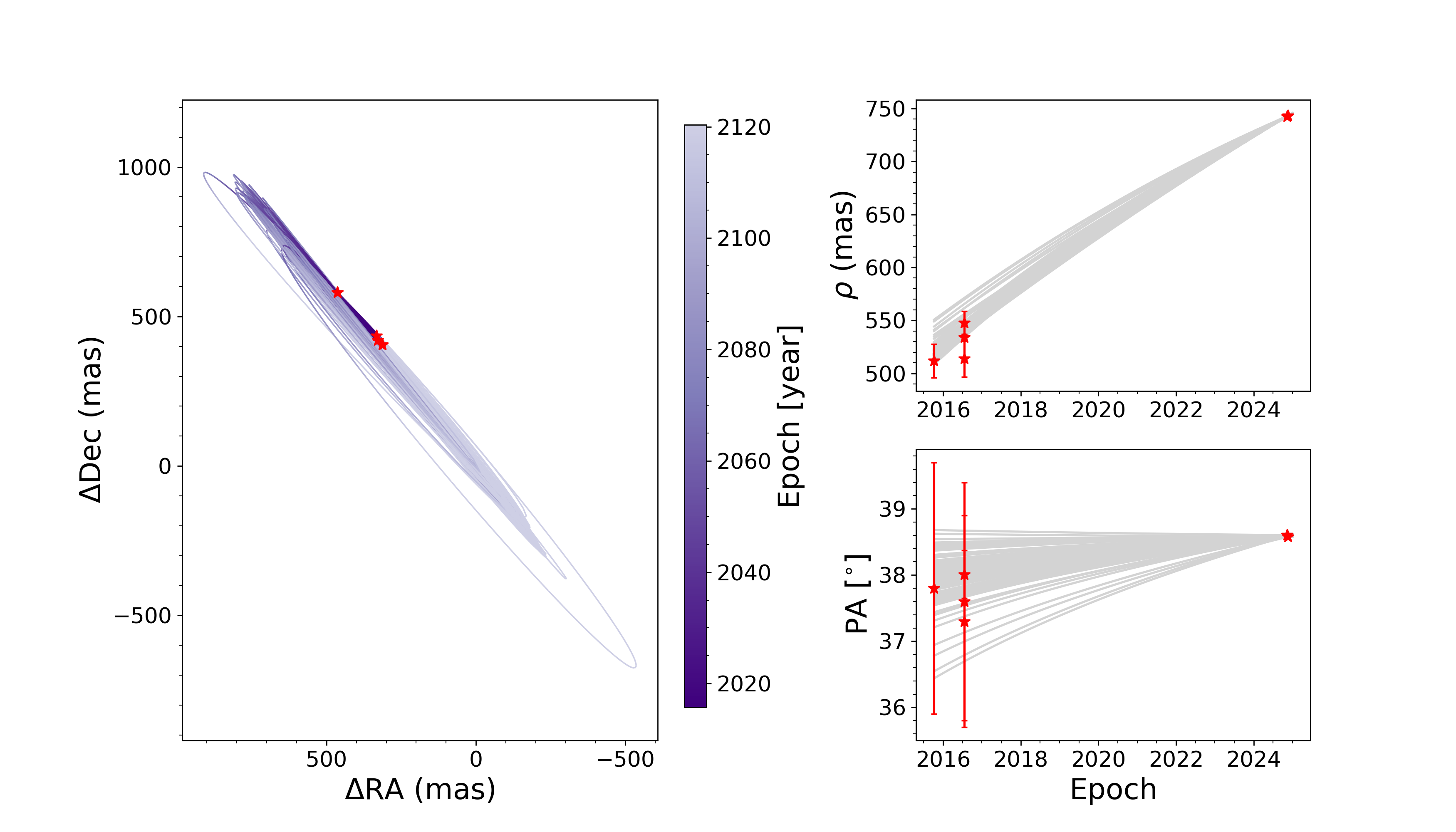}
        \par\vspace{0.3em}
        {\small HD 4113 C}
    \end{minipage}

    \vspace{0.8em}

    \begin{minipage}{0.48\textwidth}
        \centering
        \includegraphics[width=\linewidth]{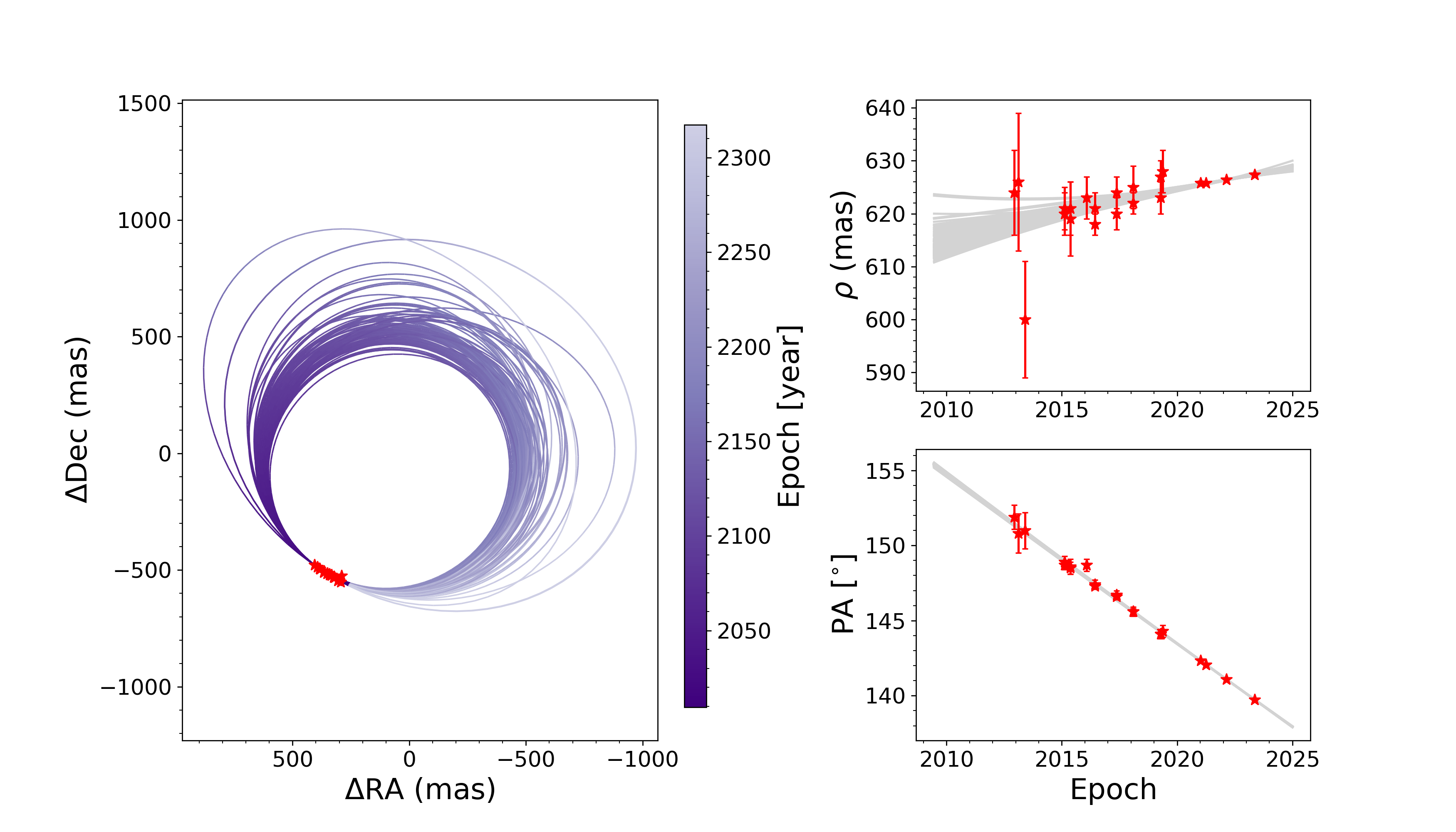}
        \par\vspace{0.3em}
        {\small HD 95086 b}
    \end{minipage}
    \hfill
    \begin{minipage}{0.48\textwidth}
        \centering
        \includegraphics[width=\linewidth]{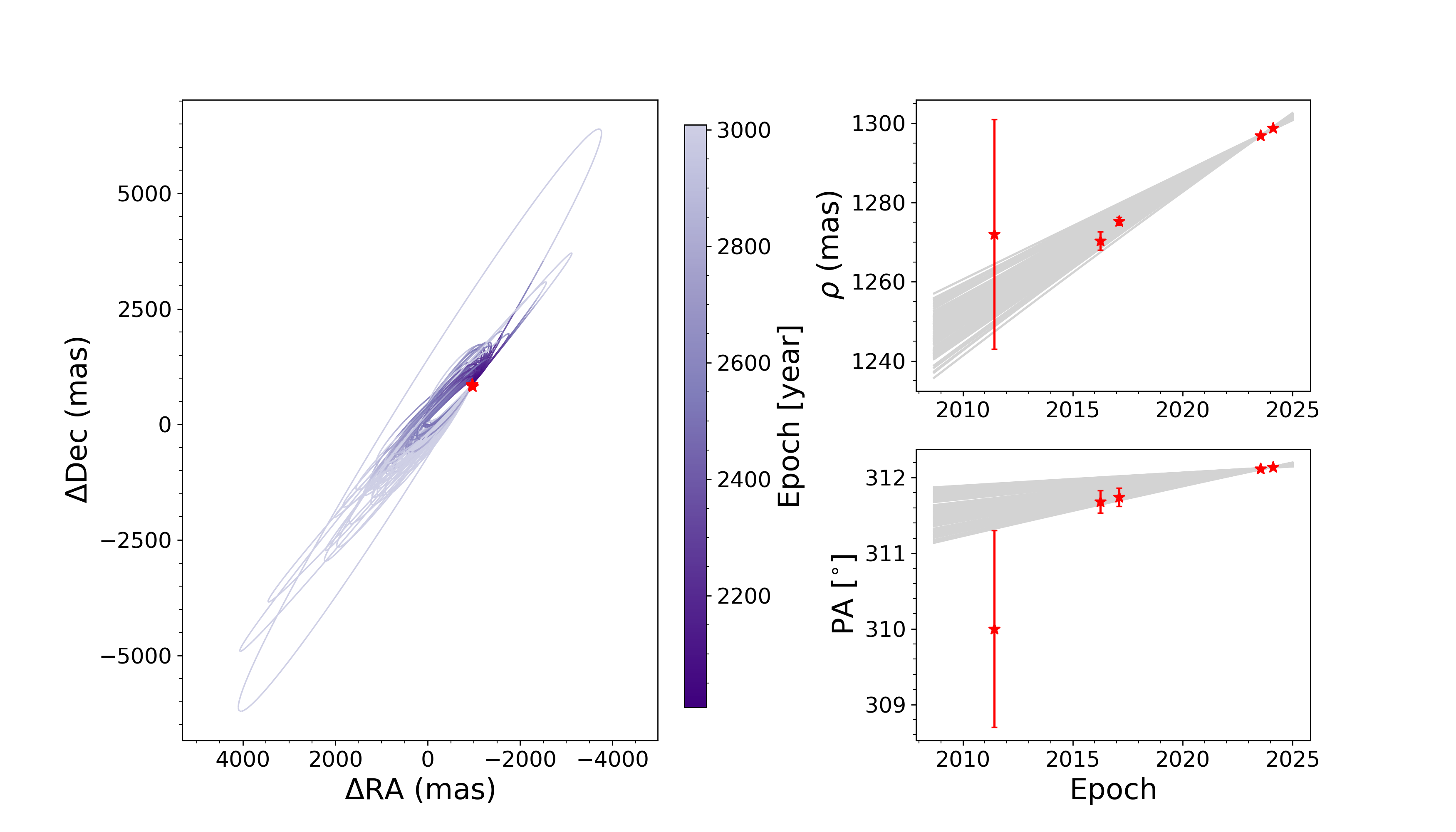}
        \par\vspace{0.3em}
        {\small HIP 64892 b}
    \end{minipage}

    \caption{Updated orbit fits for HD 984 B, HD 4113 C, HD 95086 b, and HIP 64892 b. Panel layouts and plotting conventions are identical to those described in Figure~\ref{fig:orbits_set1}.}
    \label{fig:orbits_set2}
\end{figure*}

The inclusion of the \textsc{GRAVITY} data and updated kinematic constraints substantially refines the orbital geometry of the system. Our fit for HD~4113~C yields a tightly constrained semimajor axis of $a = 29.7^{+3.4}_{-1.4}$~au and an eccentricity of $e = 0.41^{+0.20}_{-0.10}$. We also determine an orbital inclination of $i = 94.83^{+0.70}_{-0.90}\,^{\circ}$ (Figure~\ref{fig:orbits_set2}).

\subsection{HD 95086 b}

HD~95086~b is a young, directly imaged giant planet orbiting a $1.7~M_\odot$ A-type star, first discovered and confirmed through high-contrast imaging by \citet{Rameau_2013a} and \citet{Rameau_2013b}. Subsequent monitoring campaigns utilizing instruments such as Gemini/GPI \citep{Rameau_2016} and VLT/SPHERE \citep{Chauvin_2018} have historically favored wide, low-eccentricity orbital configurations aligned with the host star's debris disk. For our updated orbital modeling, we adopt a host star mass of $1.6 \pm 0.1~M_\odot$ \citet{hd95086_mass} and an updated \textit{Gaia}~DR3 parallax of $11.5659 \pm 0.0187$~mas \citep{gaiaedr3}.

The synthesis of this extensive astrometric dataset yields a well-constrained orbital solution. Our updated fit determines a semimajor axis of $a = 49.37^{+6.00}_{-2.00}$~au and confirms a distinctly low eccentricity of $e = 0.14^{+0.04}_{-0.06}$. These posterior distributions align closely with the earlier findings of \citet{Bowler_2020}, reinforcing the conclusion that HD~95086~b occupies a nearly circular, disk-aligned orbit. Such an architecture continues to establish this system as a vital benchmark for investigating the early dynamical evolution of giant planets within young debris disks (Figure~\ref{fig:orbits_set2}).

\subsection{HIP 64892 B}

HIP~64892~B is a young, early L-dwarf substellar companion orbiting a B9.5~V primary, first identified through high-contrast imaging with VLT/SPHERE by \citet{Cheetham2018}. Due to its proximity to the hydrogen-burning limit, it serves as an important benchmark system for studying the formation and evolution of massive companions around intermediate-mass stars. For our orbital modeling, we adopt a host star mass of $2.35 \pm 0.09~M_\odot$ \citet{Cheetham2018} and an updated \textit{Gaia}~DR3 parallax of $8.3595 \pm 0.0483$~mas \citep{gaiaedr3}.

Anchoring the system's limited observational baseline with high-precision interferometric astrometry enables us to establish robust orbital constraints for HIP 64892 B. The resulting posterior distributions yield a semimajor axis of $a = 147.61^{+63.45}_{-38.50}$~au and an eccentricity of $e = 0.46^{+0.40}_{-0.30}$. The orbit is also found to be moderately inclined, with the posterior peaking near $i = 80.95^{+3.60}_{-8.10}~~^\circ$. While the broad credible intervals reflect the relatively short fractional orbital coverage, these \textsc{GRAVITY} measurements provide the crucial first step toward defining the long-term dynamical history of HIP~64892~B (Figure~\ref{fig:orbits_set2}).

\subsection{HR 3549 B}

HR~3549~B is a young, low-mass substellar companion orbiting an A0-type primary star, initially discovered via VLT/NaCo high-contrast imaging by \citet{Mawet_2015}. Follow-up observations utilizing VLT/SPHERE \citep{Mesa_2016} provided early astrometric constraints that hinted at a moderately to highly eccentric orbit ($e \gtrsim 0.3$), but these estimates suffered from significant uncertainties due to the brief observational baseline. For our updated orbital modeling, we adopt a host star mass of $2.3 \pm 0.1~M_\odot$ \citet{Mawet_2015} and an updated \textit{Gaia}~DR3 parallax of $10.55 \pm 0.0383$~mas \citep{gaiaedr3}.

To overcome the limitations of the previously sparse astrometric record, we incorporate two new high-precision \textsc{GRAVITY} epochs into our analysis, alongside the historical imaging data and proper motion anomalies from the HGCA. This extended temporal baseline effectively anchors the companion's orbital motion. The inclusion of these interferometric measurements breaks the kinematic degeneracies that plagued earlier models, which previously could only establish lower bounds on the orbital eccentricity. 

The synthesis of this expanded dataset yields a significantly refined dynamical architecture. Our updated joint fit implies a tightly constrained semimajor axis of $a = 69.27^{+3.17}_{-3.26}$~au and an eccentricity of $e = 0.62^{+0.02}_{-0.05}$, alongside an orbital inclination of $i = 161.58^{+7.00}_{-10.50}~^\circ$. By anchoring the orbit with microarcsecond-precision astrometry, we confirm that HR~3549~B follows a moderately eccentric, inclined orbit, reflecting a complex dynamical history and setting a robust baseline for future monitoring (Figure~\ref{fig:orbits_set3}).

\subsection[mu Sco B]{$\mu^2$ Sco B}

$\mu^2$~Sco~B is a substellar companion to an early-type primary star, recently discovered via high-contrast imaging with VLT/SPHERE by \citet{squicciarini2022}. Residing in the transitional mass regime between giant planets and low-mass brown dwarfs at $14.4 \pm 0.8~M_j$ \citet{squicciarini2022}, it provides a valuable probe into companion formation around massive stars. For our orbital modeling, we adopt a host star mass of $9.1 \pm 0.3~M_\odot$ \citet{squicciarini2022} alongside a \textit{Gaia}~DR3 parallax of $5.66 \pm 2.75$~mas \citep{gaiaedr3}.

\begin{figure*}[t]
    \centering
    \begin{minipage}{0.48\textwidth}
        \centering
        \includegraphics[width=\linewidth]{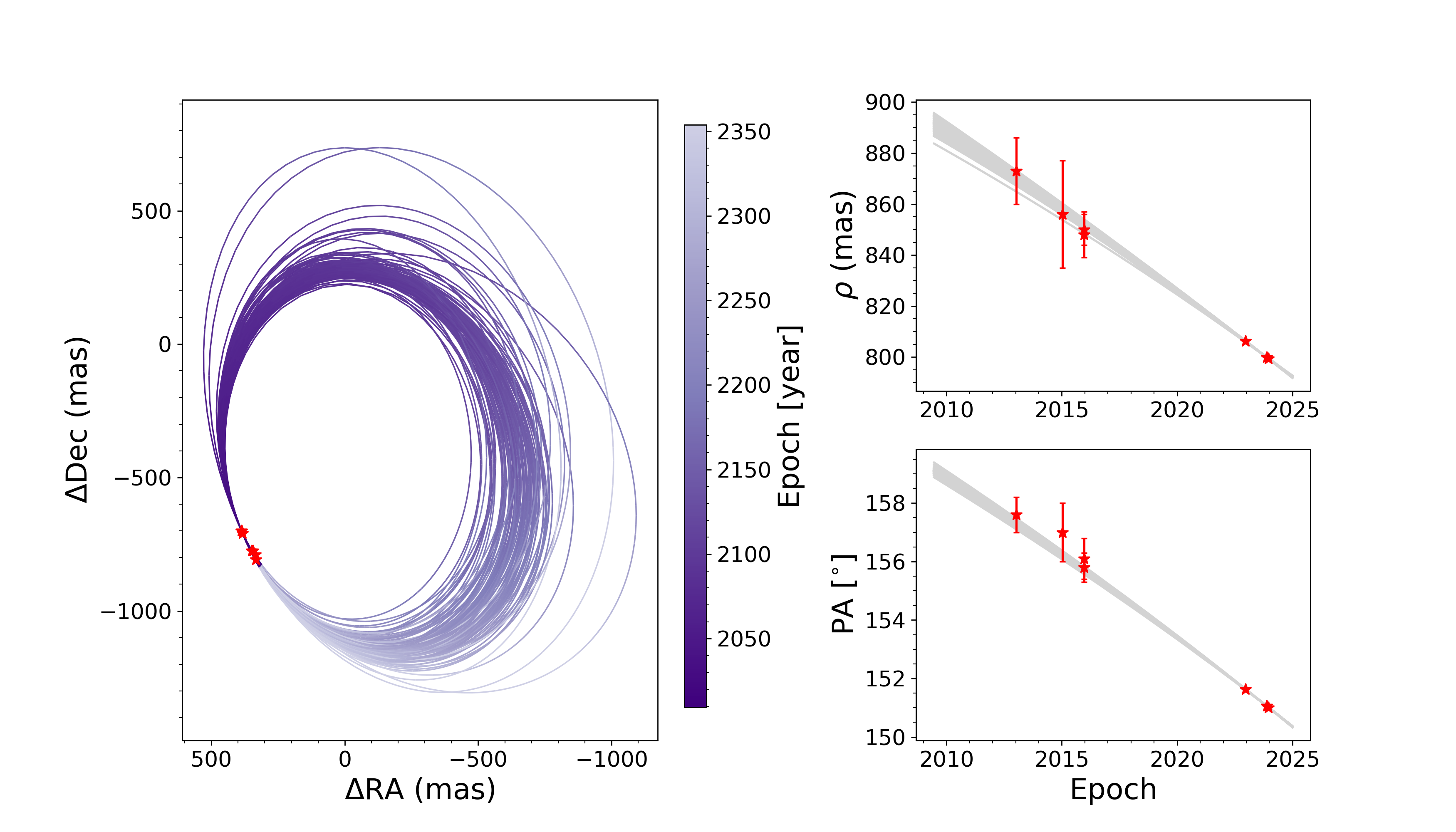}
        \par\vspace{0.3em}
        {\small HR 3549 B}
    \end{minipage}
    \hfill
    \begin{minipage}{0.48\textwidth}
        \centering
        \includegraphics[width=\linewidth]{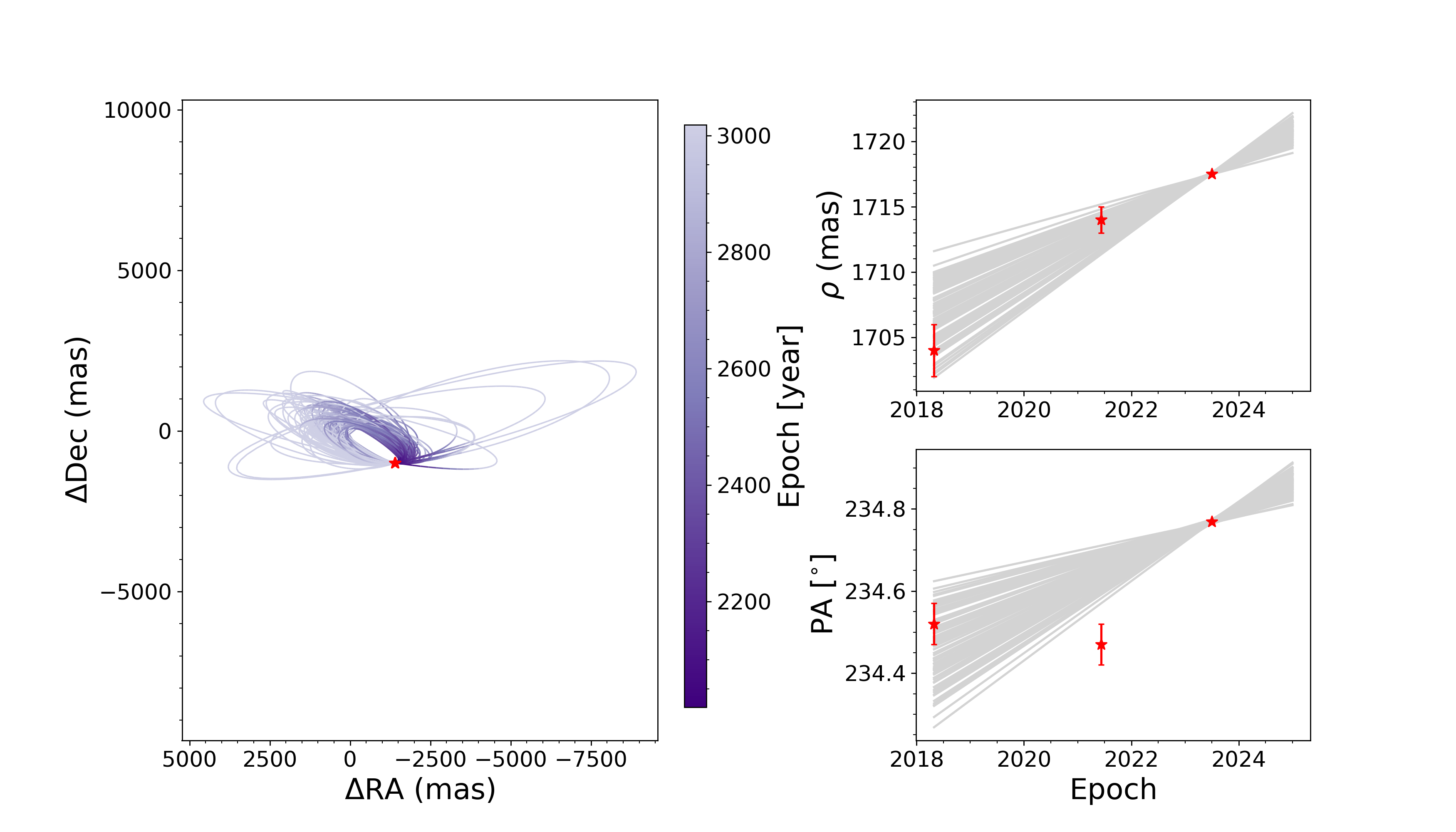}
        \par\vspace{0.3em}
        {\small $\mu^2$ Sco B}
    \end{minipage}

    \vspace{0.8em}

    \begin{minipage}{0.48\textwidth}
        \centering
        \includegraphics[width=\linewidth]{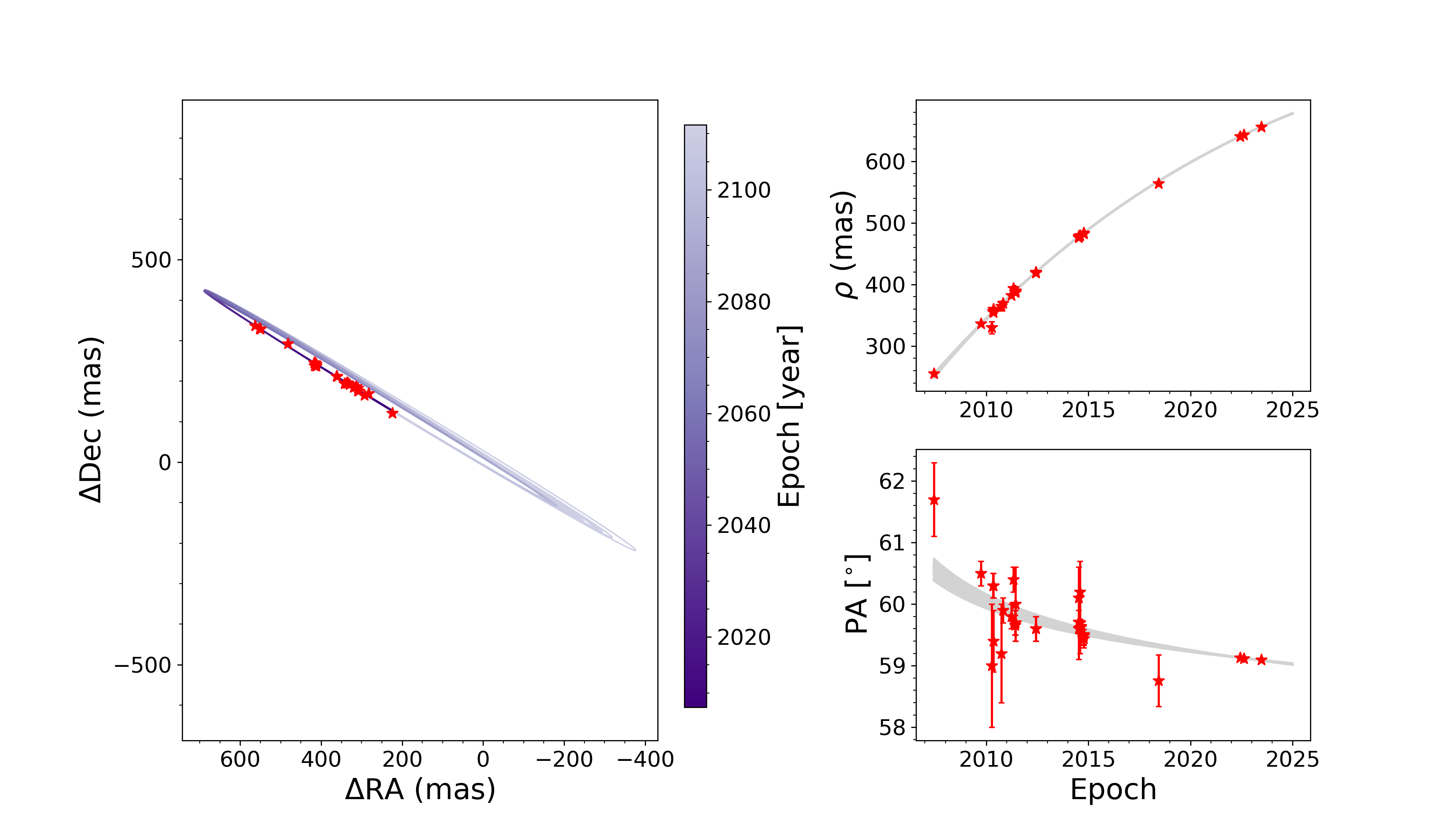}
        \par\vspace{0.3em}
        {\small PZ Tel B}
    \end{minipage}
    \hfill
    \begin{minipage}{0.48\textwidth}
        \centering
        \includegraphics[width=\linewidth]{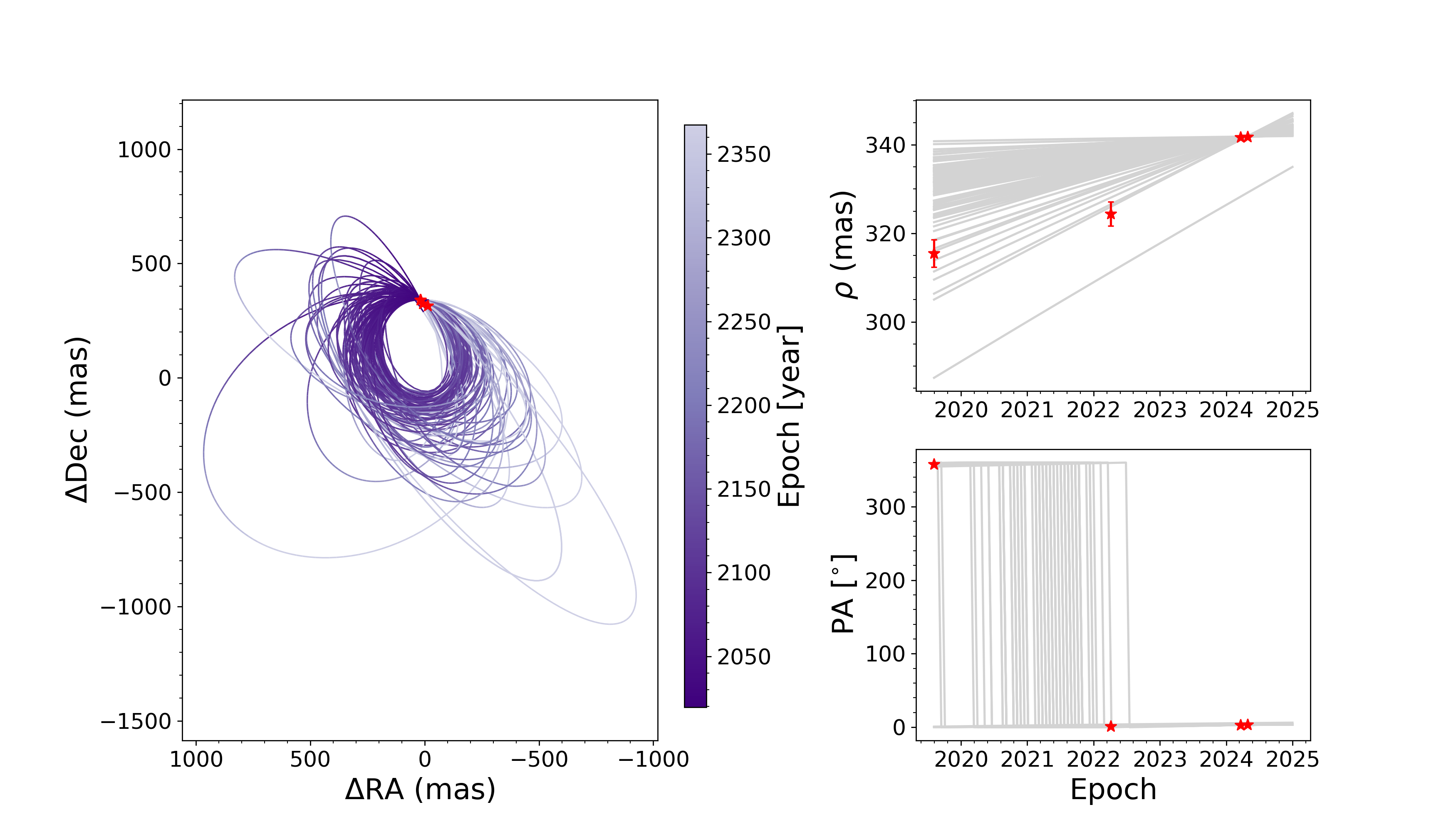}
        \par\vspace{0.3em}
        {\small HIP 81208 B}
    \end{minipage}

    \vspace{0.8em}

    \begin{minipage}{0.48\textwidth}
        \centering
        \includegraphics[width=\linewidth]{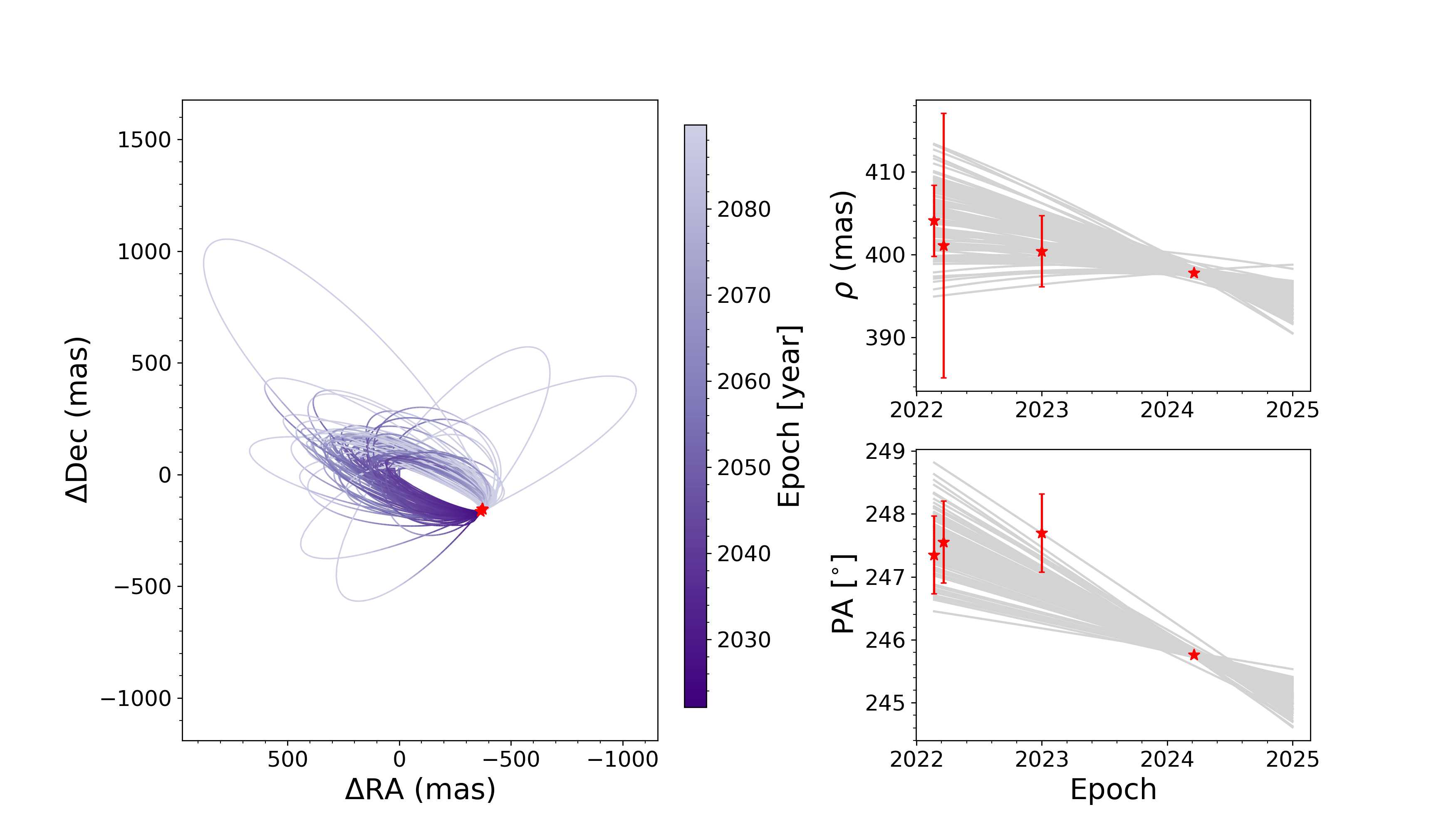}
        \par\vspace{0.3em}
        {\small HIP 39017 B}
    \end{minipage}

    \caption{Updated orbit fits for HR 3549 B, $\mu^2$ Sco B, PZ Tel B, HIP 81208 B, and HIP 39017 B. Panel layouts and plotting conventions are identical to those described in Figure~\ref{fig:orbits_set1}.}
    \label{fig:orbits_set3}
\end{figure*}

The inclusion of this single interferometric measurement noticeably narrows the posterior distributions compared to the discovery study. Our updated joint fit yields a semimajor axis of $a = 259.92^{+100.80}_{-58.85}$~au and an eccentricity of $e = 0.52^{+0.40}_{-0.30}$. Furthermore, the orbit is found to be highly inclined, centered near $i = 67.97^{+7.70}_{-20.20}~^\circ$ (Figure~\ref{fig:orbits_set3}).

\subsection{PZ Tel B}

PZ~Tel~B is a young brown dwarf companion orbiting a solar-type pre-main-sequence primary, discovered independently via high-contrast imaging by \citet{biller2010} and \citet{mugrauer2010}. As one of the earliest directly imaged substellar companions, it serves as a critical benchmark for the dynamical evolution of young systems. For our orbital analysis, we adopt a host star mass of $1.36 \pm 0.16~M_\odot$ from \citet{Franson_2023_PZTelB} and an updated \textit{Gaia}~DR3 parallax of $21.1621 \pm 0.023$~mas \citep{gaiaedr3}, ensuring consistency with long-term proper motion kinematics derived from the HGCA.

Early astrometric monitoring of PZ~Tel~B revealed rapid orbital motion and significant curvature, initially hinting at a highly eccentric trajectory \citep{biller2010, Ginski_2014, maire2016}. To build upon this extensive historical baseline, our updated analysis incorporates three new high-precision \textsc{GRAVITY} astrometric epochs. The inclusion of these interferometric measurements substantially enhances the available astrometric precision, extending the temporal coverage and anchoring the companion's rapid orbital progression.

This comprehensive dataset yields the most precise orbital characterization of PZ~Tel~B to date. Our joint fit determines a tightly constrained semimajor axis of $a = 25.28^{+2.30}_{-1.10}$~au and an eccentricity of $e = 0.61^{+0.05}_{-0.10}$. We also find the orbit to be nearly edge-on, with the inclination $i = 91.41 \pm 0.12~^\circ$. Notably, this \textsc{GRAVITY}-anchored eccentricity is significantly more moderate than the highly eccentric $e > 0.74$ solution previously reported by \citet{Bowler_2020}. These results demonstrate the power of microarcsecond astrometry to resolve kinematic degeneracies while maintaining excellent agreement with the observed orbital curvature (Figure~\ref{fig:orbits_set3}).

\subsection{HIP 39017 B}

HIP~39017~b is a massive, L/T transition substellar companion orbiting a young $\gamma$~Doradus-type variable star. It was recently discovered by \citet{Tobin_2024} using SCExAO/CHARIS and Keck/NIRC2 high-contrast imaging, having been targeted specifically due to the host star's long-term astrometric acceleration. For our updated orbital modeling, we adopt a host star mass of $1.53 \pm 0.28~M_\odot$ \citet{Tobin_2024} and a \textit{Gaia}~DR3 parallax of $15.1783$~mas \citep{gaiaedr3}.

Initial orbit models by \citet{Tobin_2024}, based on the discovery imaging and proper motion anomalies from the HGCA, constrained the dynamical mass ($\sim 24$--$30\,M_\mathrm{Jup}$) and semimajor axis ($\sim 24$~au) but left the broader orbital architecture highly uncertain due to the short observational arc. To overcome these limitations, our analysis incorporates a new, high-precision \textsc{GRAVITY} astrometric epoch.

The synthesis of this augmented dataset yields the most precise orbital characterization of HIP~39017~b to date. Our updated joint fit tightly constrains the semimajor axis to $a = 22.3^{+2.04}_{-4.12}$~au and yields an eccentricity of $e = 0.48^{+0.30}_{-0.30}$. Furthermore, the orbital inclination is now securely bounded near $i = 109.17^{+12.00}_{-6.45}~^\circ$, with no change to the dynamic mass estimate (Figure~\ref{fig:orbits_set3}). 

\subsection{HIP 81208 B}

HIP~81208~B is a massive ($\sim 67\,M_\mathrm{Jup}$) brown dwarf companion orbiting a young B9V primary, discovered by \citet{Viswanath_2023} via VLT/SPHERE high-contrast imaging during the BEAST survey \citep{2021A&A...646A.164J}. As a prominent substellar component within a complex, hierarchical quadruple system, it serves as a unique laboratory for testing brown dwarf formation pathways in dynamically active environments. For our orbital modeling, we adopt a primary mass of $2.58 \pm 0.06~M_\odot$ \citet{Viswanath_2023} and a \textit{Gaia}~DR3 parallax of $6.8424$~mas \citep{gaiaedr3}. 

While initial discovery astrometry confirmed that the companion is gravitationally bound at a projected separation of $\sim 50$~au, the short observational baseline left the broader orbital architecture largely unconstrained. To overcome this limitation, our analysis incorporates two new high-precision \textsc{GRAVITY} astrometric epochs alongside proper motion anomalies from the HGCA.

The synthesis of this relative and absolute astrometry within a hierarchical Bayesian framework substantially refines the system's dynamical architecture. Our updated joint fit yields a semimajor axis of $a = 43.44^{+26.90}_{-8.80}$~au and an eccentricity of $e = 0.45^{+0.15}_{-0.25}$. Furthermore, the orbit is found to be moderately inclined at $i = 36.28^{+21.90}_{-18.50}~^\circ$ (Figure~\ref{fig:orbits_set3}).



\subsection{Stellar Line-of-Sight Obliquities}

The relative orientation between a host star's spin axis and a companion's orbital plane, measured as the minimum line-of-sight obliquity ($\Delta i$), provides a critical tracer of a system's formation and dynamical history. \citet{Bowler_2023} recently conducted a comprehensive population-level analysis of these architectures, revealing distinct spin-orbit alignment trends between directly imaged giant planets and brown dwarfs. Building directly upon their framework, we calculate the line-of-sight obliquities for a subset of 16 systems within our sample (summarized in Table~\ref{tab:stellar_obliquities}). Of this subset, 12 systems were included in the original \citet{Bowler_2023} analysis, allowing for a direct benchmark comparison.

We derive these updated constraints by combining our newly refined, \textsc{GRAVITY}-anchored orbital inclinations with the most up-to-date stellar parameters available in the literature, specifically rotation periods ($P_\mathrm{rot}$), stellar radii ($R_\star$), and projected rotational velocities ($v \sin i$). 

The inclusion of microarcsecond-precision interferometry yields a marked improvement to the obliquity constraints compared to \citet{Bowler_2023}. First, the remarkably precise orbital inclinations significantly tighten the posterior distributions of $\Delta i$, reducing the geometrical ambiguity inherent in shorter-baseline imaging. While half of our overlapping sample (e.g., 1RXS~J034231, HD~49197~B, and PDS~70~b) remains in excellent agreement with the architectures proposed by \citet{Bowler_2023}, our updated fits systematically shift several previously misaligned systems toward much stronger spin-orbit alignment. Most notably, our posteriors for TWA~5~B, and CD-35~2722 yield median obliquities that are $\approx 20^\circ$ to $60^\circ$ lower (more aligned) than prior estimates. 

Because this work adopts the identical host star parameters ($P_\mathrm{rot}$, $R_\star$, and $v \sin i$) compiled by \citet{Bowler_2023}, the resulting updates to the stellar inclinations ($i_\star$) remain unchanged. Consequently, the observed shifts and precision gains in $\Delta i$ for Gl~229, TWA~5, and CD-35~2722 are entirely driven by the improved precision and shifted centroids of our \textsc{GRAVITY}-anchored orbital inclinations ($i_\mathrm{orbit}$). While our revised measurements point to a higher degree of alignment for these specific targets, our updated sample-wide posteriors do not alter the broader population-level conclusions regarding spin-orbit alignment previously established by \citet{Bowler_2023}. The line-of-sight obliquities figures are presented in Appendix \ref{appendix:obliquities_appendix}.

\begin{deluxetable*}{lccccccc}
\tablecaption{Stellar Obliquities for Directly Imaged Companions. The table includes the stellar rotation period, stellar radius, and projected rotational velocity ($v \sin i$), alongside the derived median line-of-sight obliquity and its 16th and 84th percentiles.
\label{tab:stellar_obliquities}}
\tablehead{
\colhead{Name} &
\colhead{Rotation Period $P$ (days)} &
\colhead{Stellar Radius $R_\odot$} &
\colhead{$v \sin i$ (km/s)} &
\colhead{Ref.} &
\colhead{Median Obliquity ($^\circ$)} &
\colhead{16th Percentile ($^\circ$)} &
\colhead{84th Percentile ($^\circ$)}
}
\startdata
1RXS J034231.8+121622 & $7.2 \pm 0.4$ & $0.35 \pm 0.03$ & $5 \pm 2$ & 1, 2 & 26.6 & 5.4 & 57.8 \\
51 Eri b & $0.9 \pm 0.2$ & $1.66 \pm 0.005$ & $65.2 \pm 0.6$ & 3, 4 & 38.9 & 20.9 & 51.6 \\
AF Lep b & $1.007 \pm 0.009$ & $1.21 \pm 0.06$ & $54.7 \pm 0.5$ & 5, 6 & 14.7 & 5.0 & 26.4 \\
$\beta$ Pic b & $0.73 \pm 0.024$ & $1.8 \pm 0.04$ & $124 \pm 3$ & 16 & 10.0 & 2.5 & 18.5 \\
$\beta$ Pic c & $0.73 \pm 0.024$ & $1.8 \pm 0.04$ & $124 \pm 3$ & 16 & 10.1 & 2.6 & 18.7 \\
CD-35 & $1.717 \pm 0.028$ & $0.56 \pm 0.04$ & $13 \pm 0.4$ & 1, 2 & 34.9 & 21.4 & 43.1 \\
GQ Lup b & $8.4 \pm 0.5$ & $1.7 \pm 0.2$ & $6.34 \pm 0.07$ & 8 & 12.3 & 3.8 & 24.7 \\
HD 984 B & $1.39 \pm 0.05$ & $1.15 \pm 0.098$ & $40.1 \pm 1$ & 1, 2 & 18.0 & 5.9 & 30.3 \\
HR 7672 B & $14 \pm 1$ & $1.07 \pm 0.09$ & $4.2 \pm 0.7$ & 9, 2 & 21.6 & 6.8 & 40.4 \\
HD 19467 B & $30 \pm 4$ & $1.3 \pm 0.05$ & $1.68 \pm 0.08$ & 10, 11 & 35.3 & 19.1 & 46.5 \\
HD 49197 B & $2.4 \pm 0.1$ & $1.12 \pm 0.09$ & $22.6 \pm 1$ & 1, 2 & 18.2 & 6.0 & 31.0 \\
HIP 65426 b & $0.327 \pm 0.003$ & $1.77 \pm 0.05$ & $280 \pm 13$ & 12, 13 & 11.1 & 3.4 & 20.7 \\
HR 8799 b & $0.69 \pm 0.31$ & $1.502 \pm 0.035$ & $50.5 \pm 1$ & 17 & 60.6 & 55.5 & 63.9 \\
HR 8799 c & $0.69 \pm 0.31$ & $1.502 \pm 0.035$ & $50.5 \pm 1$ & 17 & 60.6 & 55.6 & 63.9 \\
HR 8799 d & $0.69 \pm 0.31$ & $1.502 \pm 0.035$ & $50.5 \pm 1$ & 17 & 58.7 & 53.7 & 62.0 \\
HR 8799 e & $0.69 \pm 0.31$ & $1.502 \pm 0.035$ & $50.5 \pm 1$ & 17 & 64.1 & 59.1 & 67.5 \\
PDS 70 b & $3.03 \pm 0.1$ & $1.3 \pm 0.2$ & $17.16 \pm 0.16$ & 1, 14 & 45.9 & 31.6 & 65.6 \\
PDS 70 c & $3.03 \pm 0.1$ & $1.3 \pm 0.2$ & $17.16 \pm 0.16$ & 1, 14 & 32.3 & 12.3 & 46.3 \\
TWA 5 B & $0.73 \pm 0.008$ & $0.89 \pm 0.1$ & $55 \pm 2.5$ & 1, 15 & 24.0 & 8.6 & 37.8 \\
PZ Tel B & $0.948 \pm 0.01$ & $1.26 \pm 0.12$ & $69.3 \pm 0.7$ & 1, 2 & 14.2 & 4.5 & 25.9 \\
\enddata

\tablecomments{
\textbf{References.}
1. \citet{Bowler_2023}; 2. \citet{Stassun_2019}; 3. \citet{Sepulveda2022_51Eridani_GammaDor}; 4. \citet{Simon2011_BPicDiameters}; 5. \citet{Zhang2023_ELPIS_I}; 6. \citet{Marsden2014_BCool}; 7. \citet{Suarez2016_MagneticCycles}; 8. \citet{Donati2012_GQLup_Magnetometry}; 9. \citet{Donahue1996_ActivityRotation}; 10. \citet{Maire2020A_A639_A47}; 11. \citet{Wood2019ApJ87383}; 12. \citet{Sepulveda2024_HIP65426}; 13. \citet{Chauvin2017_HIP65426b}; 14. \citet{Muller2018_PDS70b}; 15. \citet{Oelkers2018_Variability4M}; 16. \citet{betapic_mass}; 17. \citet{Sepulveda_8799}.
}
\end{deluxetable*}

\begin{deluxetable*}{lcccccc}
    \tablewidth{\textwidth}
    \tablecaption{New relative astrometry presented in this paper. $\sigma_{\rm R.A.}$ and $\sigma_{\rm Dec.}$ denote the uncertainties in astrometric position, and $\rho_{\rm R.A., Decl.}$ denotes the correlation between the measurements.
    \label{tab:astrom}}
    \tablehead{ Object & Date & R.A. & $\sigma_{\rm R.A.}$ & Decl. & $\sigma_{\rm Decl.}$ & $\rho_{\rm R.A., Decl.}$ \\ & [MJD] & [mas] & [mas] & [mas] & [mas] & }
    \startdata
    $\beta$ Pic b & 59604.160 & 256.668 & 0.042 & 421.839 & 0.118 & 0.096 \\
    $\beta$ Pic b & 59809.384 & 273.777 & 0.076 & 447.840 & 0.059 & -0.729 \\
    \hline
    $\beta$ Pic c & 59604.160 & 22.935 & 0.343 & 39.319 & 0.472 & -0.823 \\
    $\beta$ Pic c & 59809.384 & 49.277 & 0.466 & 81.836 & 0.318 & -0.879 \\
    \hline
    CD-35 b & 59859.320 & -2416.292 & 0.080 & -1440.827 & 0.244 & -0.324 \\
    CD-35 b & 60221.324 & -2381.907 & 0.108 & -1442.561 & 0.060 & 0.573 \\
    \hline
    HD 1160 B & 59802.322 & -714.239 & 0.040 & -342.405 & 0.059 & -0.460 \\
    HD 1160 B & 59891.186 & -714.472 & 0.045 & -342.455 & 0.125 & 0.703 \\
    HD 1160 B & 60143.374 & -715.060 & 0.037 & -342.728 & 0.069 & -0.702 \\
    \hline
    HD 196885 B & 59802.254 & 280.523 & 0.041 & 428.768 & 0.097 & -0.516 \\
    HD 196885 B & 59826.173 & 278.536 & 0.044 & 28.271 & 0.055 & -0.576 \\
    HD 196885 B & 60117.398 & 251.432 & 0.024 & 427.324 & 0.032 & -0.144 \\
    \hline
    HD 4113 C & 60627.161 & 463.182 & 0.078 & 580.074 & 0.146 & -0.084 \\
    HD 4113 C & 60632.026 & 463.313 & 0.064 & 580.792 & 0.111 & -0.684 \\
    \hline
    HD 4747 B & 59802.384 & -275.045 & 0.116 & -431.989 & 0.097 & -0.690 \\
    HD 4747 B & 60146.341 & -303.320 & 0.039 & -384.159 & 0.074 & -0.666 \\
    \hline
    HD 95086 b & 59220.288 & 382.361 & 0.284 & -495.378 & 0.350 & -0.766 \\
    HD 95086 b & 59305.169 & 384.731 & 0.153 & -493.525 & 0.282 & -0.301 \\
    HD 95086 b & 59630.292 & 393.441 & 0.037 & -487.416 & 0.079 & 0.253 \\
    HD 95086 b & 60074.044 & 405.435 & 0.056 & -478.784 & 0.172 & -0.701 \\
    \hline
    HD 984 B & 59876.065 & 168.990 & 0.049 & 202.521 & 0.036 & 0.247 \\
    \hline
    HIP 39017 B & 60388.140 & -362.717 & 0.237 & -163.314 & 0.180 & 0.423 \\
    \hline
    HIP 64892 B & 60145.019 & -961.985 & 0.079 & 869.771 & 0.046 & -0.119 \\
    HIP 64892 B & 60145.992 & -962.027 & 0.049 & 869.722 & 0.061 & 0.102 \\
    HIP 64892 B & 60351.267 & -963.054 & 0.063 & 871.337 & 0.066 & -0.814 \\
    \hline
    HIP 79098 B & 59827.003 & 2127.812 & 0.154 & -1025.171 & 0.105 & -0.664 \\
    HIP 79098 B & 60147.127 & 2122.769 & 0.031 & -1022.316 & 0.096 & -0.238 \\
    \hline
    HIP 81208 B & 60388.325 & 18.233 & 0.046 & 341.211 & 0.131 & -0.725 \\
    HIP 81208 B & 60428.289 & 19.238 & 0.039 & 341.267 & 0.038 & -0.615 \\
    \hline
    HR 3549 B & 59933.225 & 383.139 & 0.092 & -709.323 & 0.074 & -0.355 \\
    HR 3549 B & 60266.277 & 386.979 & 0.068 & -700.023 & 0.071 & -0.097 \\
    HR 3549 B & 60296.278 & 387.437 & 0.044 & -699.230 & 0.111 & -0.580 \\
    \hline
    HR 7672 B & 59827.148 & -368.523 & 0.063 & 686.030 & 0.116 & -0.837 \\
    HR 7672 B & 60146.264 & -395.146 & 0.040 & 711.767 & 0.074 & -0.641 \\
    HR 7672 B & 60176.194 & -397.628 & 0.055 & 714.064 & 0.089 & -0.700 \\
    \hline
    $\mu^2$ Sco B & 60127.102 & -1402.929 & 0.048 & -990.781 & 0.073 & -0.675 \\
    \hline
    PZ Tel B & 59740.396 & 549.685 & 0.071 & 328.570 & 0.078 & 0.833 \\
    PZ Tel B & 59805.233 & 552.075 & 0.048 & 330.174 & 0.046 & 0.602 \\
    PZ Tel B & 60117.326 & 563.160 & 0.049 & 337.081 & 0.063 & 0.260 \\
    \enddata
\end{deluxetable*}

\section{Population-level Eccentricities of Brown Dwarfs and Giant Planets}
\subsection{Sample Definition and Selection Criteria}
For this study, we compiled a unified sample of 27 directly imaged exoplanets and 46 directly imaged brown dwarfs with published astrometric measurements suitable for orbital analysis. The sample was assembled through a comprehensive survey of the literature, long-baseline astrometric monitoring programs, and catalog efforts targeting wide-separation substellar companions. Full references for all literature systems are provided in Table \ref{tab:orbit_compilation}

\cleardoublepage

\startlongtable
\begin{deluxetable*}{lcccccc}
\setlength{\tabcolsep}{4pt}
\tablecaption{Orbital Parameters for Directly Imaged and Wide-Separation Companions
\label{tab:orbit_compilation}}
\tablehead{
\colhead{Name} &
\colhead{$a$ (au)} &
\colhead{$e$} &
\colhead{Host Mass ($M_{\odot}$)} &
\colhead{Comp. Mass ($M_{\mathrm{Jup}}$)} &
\colhead{Mass Ratio ($q$)} &
\colhead{Ref.}
}
\startdata
14 Herculis c & $2.839^{+0.039}_{-0.041}$ & $0.3683\pm0.0029$ & $1.00\pm0.01$ & $6.9^{+1.6}_{-1.0}$ & $0.00659^{+0.00153}_{-0.00096}$ & 1 \\
1RXS J034231.8+121622 B & $37.68^{+9.88}_{-7.05}$ & $0.49^{+0.19}_{-0.21}$ & $0.3\pm0.15$ & $84\pm11$ & $0.267\pm0.136$ & 2 \\
1RXS 2351+3127 B & $102^{+43}_{-27}$ & $0.46^{+0.25}_{-0.17}$ & $0.20\pm0.05$ & $32\pm6$ & $0.153\pm0.046$ & 3 \\
2M0122--2439 B & $43.61^{+51.41}_{-14.04}$ & $0.85^{+0.10}_{-0.42}$ & $0.41$ & $19.5\pm7.5$ & $0.0466\pm0.0179$ & 4 \\
2M1559+4403 B & $289^{+80}_{-140}$ & $0.47^{+0.28}_{-0.34}$ & $0.54\pm0.10$ & $43\pm9$ & $0.0761\pm0.0163$ & 3 \\
51 Eri b & $9.33^{+0.07}_{-0.05}$ & $0.57^{+0.00}_{-0.01}$ & $1.75\pm0.05$ & $2.6\pm0.3$ & $0.00142\pm0.00016$ & 5, 30 \\
AB Pic b & $237^{+115}_{-55}$ & $0.54^{+0.32}_{-0.28}$ & $0.90\pm0.10$ & $10^{+24}_{-8}$ & $0.0106^{+0.0273}_{-0.0087}$ & 58 \\
AF Lep b & $8.89^{+0.15}_{-0.08}$ & $0.01\pm0.02$ & $1.22\pm0.04$ & $3.75\pm0.5$ & $0.00294\pm0.00041$ & 6 \\
CD$-$35 2722 B & $63.9^{+6.2}_{-6.2}$ & $0.79^{+0.05}_{-0.05}$ & $0.43^{+0.05}_{-0.05}$ & $31\pm8$ & $0.0739\pm0.0191$ & 48, 56 \\
CT Cha b & $520^{+380}_{-170}$ & $0.60^{+0.29}_{-0.38}$ & $0.80\pm0.03$ & $9.7^{+1.2}_{-1.1}$ & $0.0116\pm0.0015$ & 58 \\
DH Tau b & $234^{+102}_{-41}$ & $0.58^{+0.32}_{-0.26}$ & $1.20\pm0.04$ & $14.5\pm6.5$ & $0.0115\pm0.0048$ & 3, 31, 58 \\
Eps Indi Ab & $22.06^{+5.33}_{-3.53}$ & $0.16^{+0.15}_{-0.12}$ & $0.782\pm0.023$ & $3.25^{+0.39}_{-0.65}$ & $0.0040\pm0.0008$ & 7, 32 \\
GJ 504 B & $41.3^{+4.0}_{-10.0}$ & $0.22^{+0.11}_{-0.17}$ & $1.10\mbox{--}1.25$ & $23^{+10}_{-9}$ & $0.0187\pm0.0082$ & 3, 33 \\
Gl 758 B & $29.7^{+5.3}_{-4.7}$ & $0.24\pm0.11$ & $0.83\pm0.11$ & $42^{+19}_{-7}$ & $0.0483\pm0.0220$ & 8, 34 \\
GQ Lup B & $97.7^{+9.0}_{-7.1}$ & $0.35\pm0.10$ & $1.03\pm0.05$ & $25\pm15$ & $0.0232\pm0.0141$ & 9, 35 \\
GSC 6214--210 B & $230^{+70}_{-105}$ & $0.66^{+0.28}_{-0.15}$ & $0.9\pm0.1$ & $14.5\pm2$ & $0.0154\pm0.0022$ & 10 \\
H II 1348 B & $181^{+49}_{-32}$ & $0.61^{+0.09}_{-0.14}$ & $0.67\pm0.07$ & $61\pm2$ & $0.7799\pm0.0098$ & 52, 58 \\
HD 984 B & $13.20^{+0.05}_{-0.05}$ & $0.370^{+0.001}_{-0.001}$ & $1.26^{+0.01}_{-0.01}$ & $99.75^{+0.17}_{-0.38}$ & $0.0506\pm0.0033$ & 48 \\
HD 1160 B & $70^{+21}_{-9}$ & $0.46^{+0.16}_{-0.26}$ & $2.01^{+0.06}_{-0.06}$ & $22^{+49}_{-19}$ & $0.0162\pm0.0044$ & 48 \\
HD 4113 C & $29.7^{+3.4}_{-1.4}$ & $0.41^{+0.16}_{-0.05}$ & $1.66^{+0.05}_{-0.05}$ & $98.5^{+1.1}_{-2.9}$ & $0.0600\pm0.0045$ & 48 \\
HD 4747 B & $9.66^{+0.11}_{-0.11}$ & $0.69^{+0.01}_{-0.01}$ & $0.91^{+0.04}_{-0.04}$ & $57.1^{+2.6}_{-2.3}$ & $0.0775\pm0.0040$ & 48 \\
HD 13724 B & $12.4\pm0.5$ & $0.34\pm0.03$ & $1.14\pm0.06$ & $36.2^{+1.6}_{-1.5}$ & $0.0304\pm0.0015$ & 11 \\
HD 19467 B & $47.0\pm8.1$ & $0.54\pm0.11$ & $0.95\pm0.02$ & $65.4^{+5.9}_{-4.6}$ & $0.0657^{+0.0061}_{-0.0046}$ & 8 \\
HD 23514 B & $417^{+100}_{-160}$ & $0.29^{+0.11}_{-0.49}$ & $1.35\pm0.01$ & $62.8\pm10.5$ & $0.0445\pm0.0071$ & 3 \\
HD 33632 Ab & $24.46^{+2.31}_{-2.58}$ & $0.08^{+0.10}_{-0.06}$ & $1.1\pm0.1$ & $50^{+5.5}_{-5.0}$ & $0.0437\pm0.0048$ & 8 \\
HD 47127 B & $73^{+16}_{-21}$ & $0.40^{+0.25}_{-0.53}$ & $1.02\pm0.05$ & $122.5\pm54.5$ & $0.1149\pm0.0514$ & 17 \\
HD 49197 B & $29.1^{+6.7}_{-9.7}$ & $0.73^{+0.27}_{-0.22}$ & $1.11\pm0.06$ & $62.8^{+12.6}_{-20.9}$ & $0.0540\pm0.0181$ & 3, 38 \\
HD 72946 B & $6.45\pm0.02$ & $0.50\pm0.01$ & $1.245\pm0.030$ & $69.5\pm0.5$ & $0.0533\pm0.0004$ & 18 \\
HD 95086 b & $49.4^{+5.5}_{-2.5}$ & $0.14^{+0.04}_{-0.06}$ & $1.7^{+0.1}_{-0.1}$ & $7.1^{+14.8}_{-5.2}$ & $0.00146\pm0.001$ & 48 \\
HD 106906 b & $850^{+560}_{-260}$ & $0.44^{+0.28}_{-0.31}$ & $2.71\pm0.14$ & $11\pm2$ & $0.0039\pm0.0007$ & 53, 54 \\
HD 112863 B & $207.4^{+4.3}_{-4.2}$ & $0.346\pm0.004$ & $0.85\pm0.02$ & $77.7^{+3.4}_{-3.3}$ & $0.0876\pm0.0039$ & 11 \\
HD 130948 B & $71.28^{+7.91}_{-8.01}$ & $0.86\pm0.03$ & $1.12\pm0.14$ & $59.8\pm0.6$ & $0.0507\pm0.0005$ & 12, 36 \\
HD 135344 Ab & $16.5^{+2.8}_{-2.0}$ & $0.50\pm0.20$ & $2.32\pm0.01$ & $10^{+1.4}_{-1.9}$ & $0.00415\pm0.00036$ & 13 \\
HD 136164 AB & $22.32^{+1.03}_{-1.06}$ & $0.43\pm0.03$ & $1.87\pm0.07$ & $35\pm10$ & $0.0200\pm0.0057$ & 14 \\
HD 142527 B & $10.68^{+0.21}_{-0.20}$ & $0.46\pm0.01$ & $2.2\pm0.05$ & $356\pm63$ & $0.1548\pm0.0274$ & 28, 44\\
HD 143811 AB b & $64^{+32}_{-14}$ & $0.23^{+0.24}_{-0.16}$ & $1.30\pm0.05$ & $5.6\pm1.1$ & $0.0041\pm0.0008$ & 55 \\
HD 167665 B & $5.57^{+0.04}_{-0.03}$ & $0.33\pm0.01$ & $1.11\pm0.03$ & $60.3\pm0.7$ & $0.0519\pm0.00061$ & 29 \\
HD 206505 B & $317.0\pm4.0$ & $0.597^{+0.009}_{-0.008}$ & $0.93\pm0.02$ & $79.8\pm1.8$ & $0.0920\pm0.0021$ & 11 \\
HD 206893 B & $9.6^{+0.4}_{-0.3}$ & $0.14\pm0.05$ & $1.32\pm0.02$ & $11.5\pm3.5$ & $0.0142\pm0.0015$ & 15, 37 \\
HD 206893 C & $3.53^{+0.08}_{-0.06}$ & $0.41\pm0.03$ & $1.32\pm0.02$ & $12.7^{+1.2}_{-1.0}$ & $0.0092^{+0.0009}_{-0.0008}$ & 15, 37 \\
HD 284149 AB b & $412^{+68}_{-113}$ & $0.24^{+0.53}_{-0.18}$ & $1.13\pm0.06$ & $28.26^{+0.75}_{-1.0}$ & $\sim 0.024$ & 16 \\
HIP 21152 B & $17.03^{+5.25}_{-3.62}$ & $0.36^{+0.37}_{-0.25}$ & $1.40\pm0.05$ & $24^{+6}_{-4}$ & $0.0164^{+0.0040}_{-0.0029}$ & 19 \\
HIP 39017 B & $23.8^{+8.7}_{-6.1}$ & $0.55\pm0.35$ & $1.61\pm0.27$ & $23.6\pm9.1$ & $0.0148\pm0.0070$ & 47 \\
HIP 54515 & $24.8^{+7.2}_{-4.7}$ & $0.42\pm0.14$ & $1.88\pm0.11$ & $17.7\pm7.7$ & $0.009\pm0.0036$ & 50 \\
HIP 64892 B & $148^{+63}_{-39}$ & $0.46^{+0.39}_{-0.29}$ & $2.35^{+0.09}_{-0.09}$ & $17^{+32}_{-13}$ & $0.0134\pm0.0016$ & 48 \\
HIP 65426 b & $93.92^{+91.23}_{-31.89}$ & $0.55^{+0.30}_{-0.37}$ & $1.96\pm0.04$ & $3.11^{+0.24}_{-0.16}$ & $0.00152^{+0.00013}_{-0.00011}$ & 20 \\
HIP 78530 B & $550^{+360}_{-160}$ & $0.65^{+0.19}_{-0.26}$ & $2.69\pm0.14$ & $14^{+26}_{-11}$ & $0.0050^{+0.0093}_{-0.0039}$ & 57 \\
HIP 81208 B & $53.98^{+32.22}_{-15.00}$ & $0.45\pm0.21$ & $2.58\pm0.06$ & $67\pm7$ & $0.0248\pm0.0027$ & 48, 49 \\
HIP 99770 B & $15.77^{+1.71}_{-1.00}$ & $0.31^{+0.06}_{-0.12}$ & $1.67\mbox{--}1.75$ & $17^{+6}_{-5}$ & $0.0095^{+0.0032}_{-0.0030}$ & 51 \\
HR 2562 B & $22.15^{+3.81}_{-2.92}$ & $0.34^{+0.23}_{-0.18}$ & $1.37\pm0.02$ & $13.25\pm5$ & $0.00923\pm0.00347$ & 21, 39 \\
HR 3549 B & $69.3^{+3.2}_{-3.3}$ & $0.62^{+0.02}_{-0.05}$ & $2.30^{+0.15}_{-0.15}$ & $9^{+31}_{-7}$ & $0.0187\pm0.0021$ & 48 \\
HR 7672 B & $16.59^{+0.14}_{-0.14}$ & $0.43^{+0.01}_{-0.01}$ & $1.15^{+0.04}_{-0.04}$ & $78.2^{+1.4}_{-1.3}$ & $0.0613\pm0.0065$ & 48 \\
HR 8799 b & $70.53\pm0.30$ & $0.00\pm0.02$ & $1.48\pm0.05$ & $5^{+2}_{-1}$ & $0.00322^{+0.00129}_{-0.00064}$ & 22, 40 \\
HR 8799 c & $43.0^{+0.20}_{-0.25}$ & $0.00\pm0.01$ & $1.48\pm0.05$ & $7^{+3}_{-2}$ & $0.00450^{+0.00201}_{-0.00120}$ & 22, 40 \\
HR 8799 d & $26.07\pm0.15$ & $0.11\pm0.01$ & $1.48\pm0.05$ & $7^{+3}_{-2}$ & $0.00450^{+0.00201}_{-0.00120}$ & 22, 40 \\
HR 8799 e & $15.62\pm0.06$ & $0.14\pm0.01$ & $1.48\pm0.05$ & $9.6^{+1.9}_{-1.8}$ & $0.00620^{+0.00156}_{-0.00153}$ & 22, 41 \\
PDS 70 b & $20.1\pm0.7$ & $0.21\pm0.05$ & $0.76\pm0.02$ & $10^{+10}_{-7}$ & $0.0126\pm0.0088$ & 23 \\
PDS 70 c & $31.9\pm1.0$ & $0.065\pm0.017$ & $0.76\pm0.02$ & $9^{+8}_{-6}$ & $0.0114\pm0.0076$ & 23 \\
PZ Tel B & $25.3^{+2.3}_{-1.1}$ & $0.61^{+0.03}_{-0.03}$ & $1.3^{+0.2}_{-0.2}$ & $44^{+23}_{-18}$ & $0.0540\pm0.0042$ & 48 \\
Ross 458 B & $4.95\pm0.01$ & $0.2419\pm0.0010$ & $0.553\pm0.007$ & $11.3\pm4.5$ & $0.0196\pm0.0078$ & 3 \\
ROXs 12 B & $331.38^{+211}_{-110}$ & $0.68^{+0.18}_{-0.24}$ & $0.65\pm0.09$ & $14\pm4$ & $0.0327\pm0.0092$ & 24 \\
RX J1609.5-2105 b & $385^{+110}_{-78}$ & $0.21^{+0.14}_{-0.14}$ & $0.7\pm0.1$ & $9.5^{+1.5}_{-1.7}$ & $0.0130^{+0.0028}_{-0.0030}$ & 57 \\
TWA 5 B & $146^{+30}_{-45}$ & $0.43\pm0.10$ & $0.40\pm0.01$ & $25^{+120}_{-20}$ & $0.0597^{+0.2856}_{-0.0476}$ & 3, 42 \\
TYC 8047-232-1 B & $265^{+80}_{-13}$ & $0.82^{+0.10}_{-0.26}$ & $0.83\pm0.08$ & $13.1^{+0.2}_{-0.3}$ & $0.0151\pm0.0015$ & 57 \\
VHS 1256--1257 AB b & $383_{-150}^{+99}$ & $0.70_{-0.09}^{+0.07}$ & $0.141\pm0.008$ & $12.0\pm0.1$ & $\sim 0.1$ & 25 \\
Wispit 2 b & $52.52^{+29.45}_{-9.50}$ & $0.22^{+0.25}_{-0.16}$ & $1.08\pm0.17$ & $4.9^{+0.9}_{-0.6}$ & $0.00434^{+0.00087}_{-0.00057}$ & 26 \\
YSES 1 B & $146.10^{+16.22}_{-10.35}$ & $0.44^{+0.17}_{-0.18}$ & $1\pm0.10$ & $21.8\pm3$ & $0.0208\pm0.00286$ & 21, 43 \\
$\beta$ Pic b & $9.93\pm0.03$ & $0.103\pm0.003$ & $1.75^{+0.03}_{-0.02}$ & $11.90^{+2.93}_{-3.04}$ & $0.00649^{+0.00160}_{-0.00166}$ & 27 \\
$\beta$ Pic c & $2.68\pm0.02$ & $0.32\pm0.02$ & $1.75^{+0.03}_{-0.02}$ & $8.89\pm0.75$ & $0.00485\pm0.00041$ & 27 \\
$\beta$ Pic d & $26.0_{-6.1}^{+2.2}$ & $<0.44$ & $1.79_{-0.03}^{+0.02}$ & $2.4\pm0.6$ & $0.00128\pm0.00032$ & 57 \\
$\eta$ Tel B & $148^{+60}_{-34}$ & $0.67^{+0.27}_{-0.41}$ & $2.09\pm0.07$ & $11^{+35}_{-8}$ & $0.0050^{+0.0167}_{-0.0037}$ & 58 \\
$\kappa$ And B & $76.5^{+51.7}_{-19.8}$ & $0.16\pm0.15$ & $2.8\pm0.1$ & $13\pm2$ & $0.00442\pm0.00064$ & 45, 46 \\
$\mu^2$ Sco B & $260^{+101}_{-59}$ & $0.52^{+0.31}_{-0.29}$ & $9.1^{+0.3}_{-0.3}$ & $15^{+30}_{-13}$ & $0.0110\pm0.0017$ & 48 \\
\enddata

\tablecomments{%
\textbf{References.} 
1. \citet{Bardalez_Gagliuffi_2025}; 2. \citet{DoO2024}; 3. \citet{Bowler_2020}; 4. \citet{Bryan_2020}; 5. Balmer et al. (in prep.); 6. \citet{Balmer_2025}; 7. Matthews et al. (in prep.); 8. \citet{Hoch_2024}; 9. \citet{Venkatesan_2025}; 10. \citet{Pearce_2019}; 11. Rickman et al. (in prep.); 12. Wang et al. (in prep.); 13. \citet{stolker_2025}; 14. \citet{Balmer_2024}; 15. \citet{hinkley_2023}; 16. \citet{Hoch_2023}; 17. \citet{Bowler_mass}; 18. \citet{Balmer_2023}; 19. \citet{Franson_2023_AFLep}; 20. \citet{Blunt_2023}; 21. \citet{Roberts_2025}; 22. Chavez et al. (in prep.); 23. \citet{trevascus_2025}; 24. \citet{Bryan_2016}; 25. \citet{Poon_2024}; 26. \citet{Capelleveen_2025}; 27. \citet{lacour_2021}; 28. \citet{Nowak_2024}; 29. \citet{maire_2024}; 30. \citet{Rosa_2015}; 31. \citet{bonnefoy_2014}; 32. \citet{bonnefoy_2014}; 33. \citet{bonnefoy_2018}; 34. \citet{bowler_2018}; 35. \citet{stolker_2021}; 36. \citet{baraffe_2015}; 37. \citet{kramerer_2021}; 38. \citet{metchev_2004}; 39. \citet{godoy_2024}; 40. \citet{marois2010images}; 41. \citet{brandt_8799}; 42. \citet{neuhauser2010orbital}; 43. \citet{Bohn_2020}; 44. \citet{Christiaens_2018}; 45. \citet{Carson_2013}; 46. \citet{Currie_2018}; 47. \citet{Tobin_2024}; 48. This Work; 49. \citet{Viswanath_2023}; 50. \citet{Currie_2025}; 51. \citet{winter_2025}; 52. \citet{Weible_2025}; 53. \citet{Nguyen_2020}; 54. \citet{Bailey_2014}; 55. \citet{Jones_2025}; 56. \citet{Wahhaj_2011}; 57. \citet{Sutlieff_2026}; 58. \citet{Bernardi_2026}
}
\end{deluxetable*}

\begin{figure*}[htbp]
    \centering
    \includegraphics[width=\textwidth]{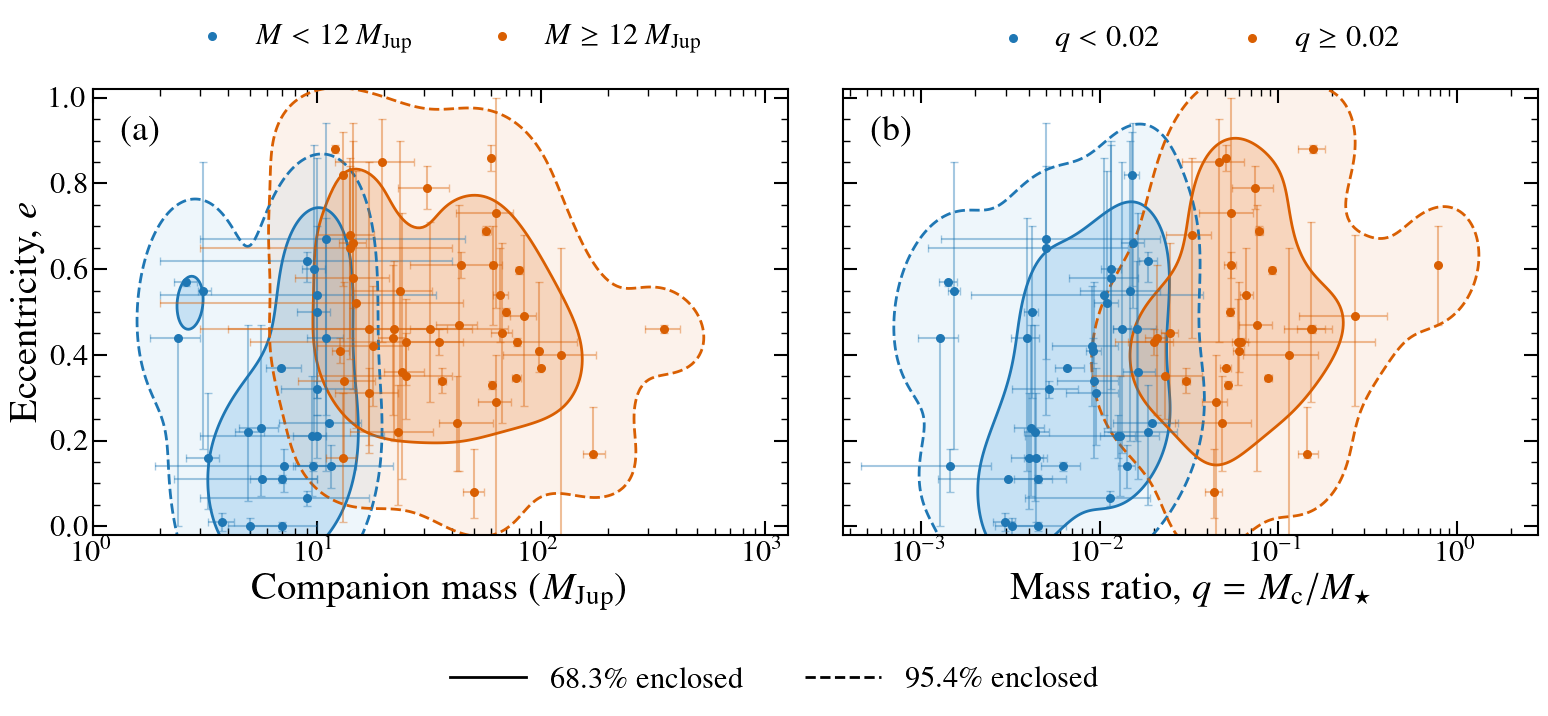}
    \caption{Population-level orbital eccentricity distributions as a function of (a) companion mass and (b) mass ratio for the updated sample of 73 directly imaged substellar companions. Individual systems and their corresponding $1\sigma$ uncertainties are color-coded to distinguish giant planets (blue; $M < 12\,M_{\mathrm{Jup}}$, $q < 0.02$) from brown dwarfs (orange; $M \geq 12\,M_{\mathrm{Jup}}$, $q \geq 0.02$). The underlying shaded regions represent two-dimensional Gaussian kernel density estimations for each sub-population. Overlaid contours delineate the 68.3\% ($1\sigma$; solid lines) and 95.4\% ($2\sigma$; dashed lines) enclosed highest-density intervals, illustrating the distinct dynamical footprints of the two populations.}
    \label{fig:ecc_mass_ratio}
\end{figure*}

The goal of this analysis is to study the orbital architectures of giant planets and brown dwarfs to better understand their early formation and dynamical evolution. First, we required each companion to orbit a stellar primary, thereby avoiding biases associated with near-equal-mass, binary-like systems involving brown dwarf hosts. For the purposes of this study, we explicitly distinguish between these populations based on their measured dynamical masses, defining giant planets as having masses $<12\,M_{\mathrm{Jup}}$ and brown dwarfs as having masses between $12\,M_{\mathrm{Jup}}$ and $75\,M_{\mathrm{Jup}}$. This $12\,M_{\mathrm{Jup}}$ boundary was chosen to maximize statistical significance, as detailed in Section~\ref{sec:optimal_boundaries}. An updated overview of all the objects included in this analysis, illustrating their measured eccentricities as a function of both companion mass and mass ratio, is presented in Figure \ref{fig:ecc_mass_ratio}.

\subsection{Hierarchical Bayesian Inference of Eccentricity Distributions}
\label{subsec:hbm_inference}
\begin{figure*}
    \centering
    \includegraphics[width=\textwidth]{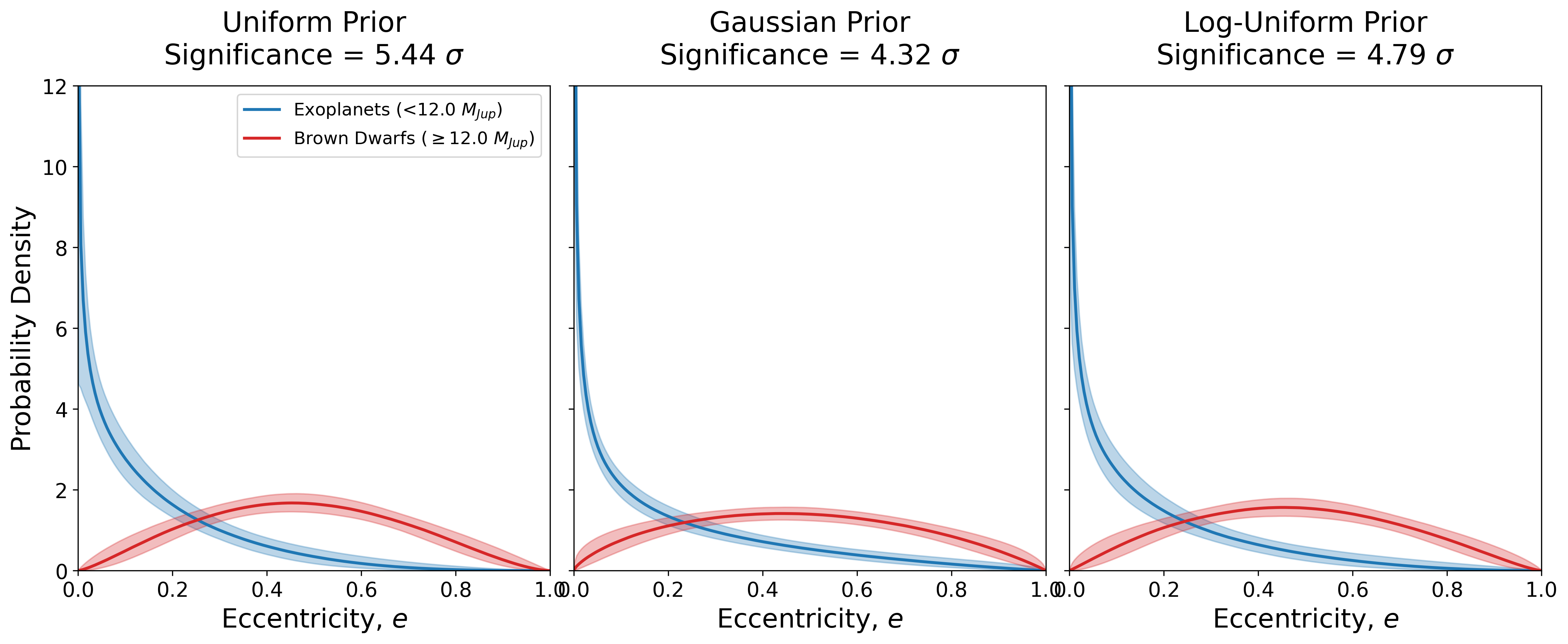}
    \caption{Inferred population-level eccentricity probability density functions for exoplanets (blue) and drown dwarfs (red), shown with 68\% credible bands. These distributions are sampled directly from the $\alpha$ and $\beta$ posteriors, demonstrating how different hyper-priors shape the final eccentricity distributions. A statistical significance score is provided above each panel to quantify the distinctness between the two populations under each prior assumption.}
    \label{fig:hbm_ecc_pdfs}
\end{figure*}

\begin{figure*}
    \centering
    \includegraphics[width=\textwidth]{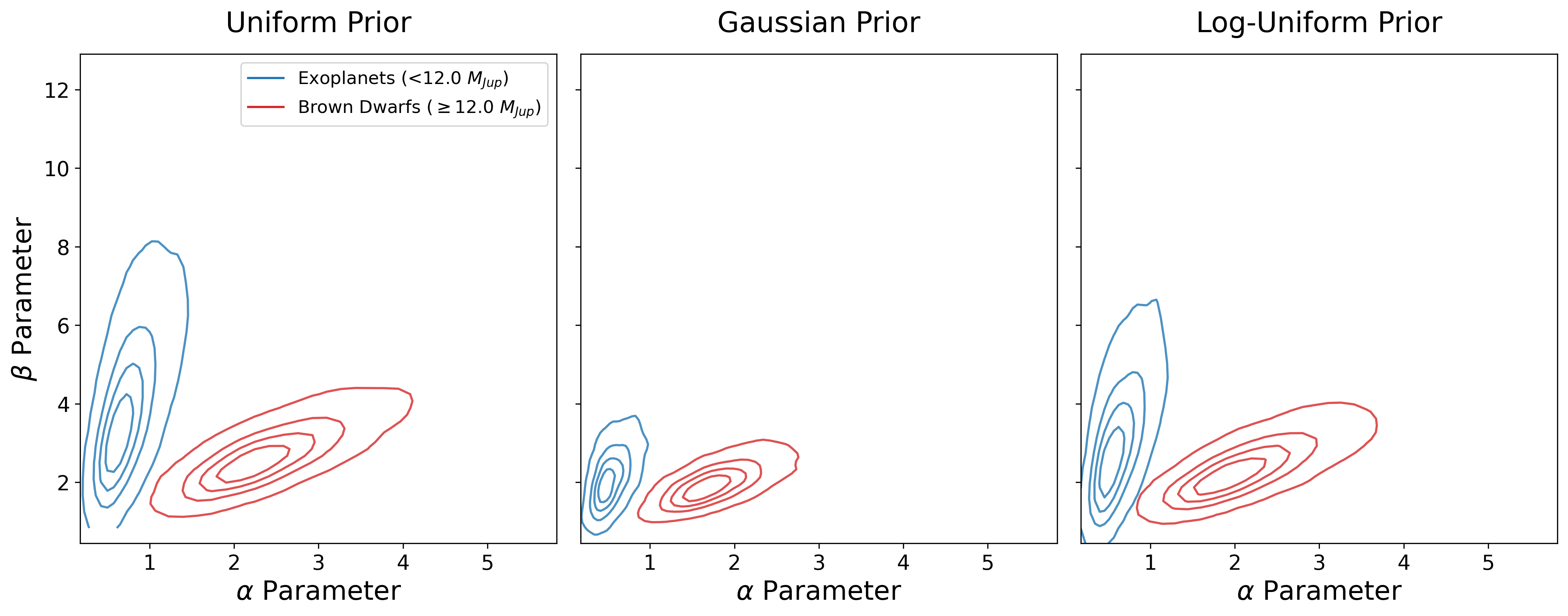}
    \caption{Joint posterior probability distributions for the hierarchical hyperparameters $\alpha$ and $\beta$, defining the Beta distribution used to model population-level eccentricity. Contours represent linearly spaced density levels (from 5\% to 100\% of the peak posterior density) for exoplanets (blue, $<12\,M_{\mathrm{Jup}}$) and brown dwarfs (red, $\ge12\,M_{\mathrm{Jup}}$) across three hyper-prior choices: Uniform, Gaussian, and Log-Uniform. These distributions illustrate the distinct dynamical regimes inferred for planetary-mass and brown dwarf populations.}
    \label{fig:hbm_alpha_beta_contours}
\end{figure*}

To investigate the population-level orbital eccentricity distributions of these directly imaged companions, we employed the open-source package \textit{ePop!} \citep{nagpal2023}. This framework implements a hierarchical Bayesian approach for population-level inference using precomputed eccentricity posteriors of individual sources. For a given subsample, we modeled the underlying population eccentricity distribution as a Beta distribution parameterized by $(\alpha, \beta)$, following the likelihood formalism described by \citet{hogg2010}. Posterior sampling of the hyperparameters was performed using the affine-invariant ensemble sampler \textit{emcee} \citep{ForemanMackey2013}. Following \citet{nagpal2023}, who demonstrated that the shapes of inferred eccentricity distributions are highly sensitive to the choice of hyperprior, we adopted three distinct hyperpriors---Uniform, Gaussian, and Log-Uniform---to explicitly assess the robustness of our results. In our nominal analysis, we apply this HBM framework to examine the inferred distributions when dividing the full sample at a mass threshold of $12~M_{\mathrm{Jup}}$, with the resulting probability density functions visualized in Figure~\ref{fig:hbm_ecc_pdfs}. The underlying joint posterior probability distributions for the $\alpha$ and $\beta$ hyperparameters are shown in Figure~\ref{fig:hbm_alpha_beta_contours}, and all inferred subsample fits are tabulated in Table~\ref{tab:hbm_posteriors}.

\begin{deluxetable*}{lcccccccccccc}
\tabletypesize{\scriptsize}
\tablecaption{Hierarchical Bayesian Modeling Posteriors and Population Statistics \label{tab:hbm_posteriors}}
\tablehead{
\colhead{} & \multicolumn{3}{c}{Exoplanets ($<12\,M_\mathrm{Jup}$)} & \colhead{} & \multicolumn{3}{c}{Brown Dwarfs ($\ge 12\,M_\mathrm{Jup}$)} & \colhead{} & \colhead{} & \colhead{} & \colhead{} & \colhead{} \\
\cline{2-4} \cline{6-8}
\colhead{Prior} & \colhead{$\alpha$} & \colhead{$\beta$} & \colhead{$\langle e \rangle$} & \colhead{} & \colhead{$\alpha$} & \colhead{$\beta$} & \colhead{$\langle e \rangle$} & \colhead{} & \colhead{Z-Score} & \colhead{} & \colhead{} & \colhead{}
}
\startdata
\multicolumn{13}{c}{\textbf{Two-Population Division}} \\
\hline
Uniform     & $0.73 \pm 0.26$ & $3.82 \pm 1.68$ & $0.17 \pm 0.04$ && $2.35 \pm 0.63$ & $2.64 \pm 0.68$ & $0.47 \pm 0.04$ && 5.44 &&& \\
Gaussian    & $0.52 \pm 0.15$ & $2.08 \pm 0.61$ & $0.21 \pm 0.05$ && $1.73 \pm 0.37$ & $1.93 \pm 0.41$ & $0.47 \pm 0.04$ && 4.32 &&& \\
Log-Uniform & $0.61 \pm 0.22$ & $2.99 \pm 1.33$ & $0.18 \pm 0.05$ && $2.09 \pm 0.59$ & $2.32 \pm 0.62$ & $0.47 \pm 0.04$ && 4.79 &&& \\
\hline\hline
\multicolumn{13}{c}{\textbf{Three-Population Division}} \\
\hline
\colhead{} & \multicolumn{3}{c}{Multi-Planets} & \multicolumn{3}{c}{Single Exoplanets} & \multicolumn{3}{c}{Brown Dwarfs} & \multicolumn{3}{c}{Z-Scores} \\
\cline{2-4} \cline{5-7} \cline{8-10} \cline{11-13}
Prior & $\alpha$ & $\beta$ & $\langle e \rangle$ & $\alpha$ & $\beta$ & $\langle e \rangle$ & $\alpha$ & $\beta$ & $\langle e \rangle$ & $Z_\mathrm{M-S}$ & $Z_\mathrm{S-B}$ & $Z_\mathrm{M-B}$ \\
\hline
Uniform     & $0.96 \pm 0.45$ & $11.04 \pm 6.44$ & $0.09 \pm 0.03$ & $2.08 \pm 1.18$ & $5.62 \pm 3.18$ & $0.28 \pm 0.06$ & $2.98 \pm 0.85$ & $3.10 \pm 0.86$ & $0.49 \pm 0.04$ & 2.72 & 3.00 & 8.60 \\
Gaussian    & $0.42 \pm 0.15$ & $2.02 \pm 0.68$ & $0.18 \pm 0.05$ & $0.90 \pm 0.35$ & $1.89 \pm 0.64$ & $0.33 \pm 0.08$ & $1.94 \pm 0.42$ & $2.00 \pm 0.43$ & $0.49 \pm 0.04$ & 1.53 & 1.80 & 4.63 \\
Log-Uniform & $0.62 \pm 0.33$ & $6.09 \pm 4.63$ & $0.10 \pm 0.04$ & $1.17 \pm 0.79$ & $3.11 \pm 2.19$ & $0.29 \pm 0.08$ & $2.57 \pm 0.78$ & $2.66 \pm 0.75$ & $0.49 \pm 0.04$ & 2.08 & 2.39 & 6.83 \\
\enddata
\tablecomments{Mean inferred hyperparameters ($\alpha$, $\beta$) with standard deviations, mean eccentricities ($\langle e \rangle$) with standard deviations, and statistical divergences (Z-scores) for the two- and three-population HBM fits across distinct hyperprior choices. In the three-population division, ``M'' refers to multi-planet systems, ``S'' to single exoplanets, and ``B'' to brown dwarfs.}
\end{deluxetable*}

To quantify the statistical divergence between the resulting populations, we compute a standard two-sample Z-score based on the expected values of the population eccentricities ($\langle e \rangle$):
$$Z = \frac{\langle e \rangle_1 - \langle e \rangle_2}{\sqrt{\sigma_1^2 + \sigma_2^2}}$$
where $\sigma_1$ and $\sigma_2$ represent the uncertainties on the population mean eccentricities. Specifically, these values are calculated directly from the HBM posteriors as the standard deviations of the expected values at each chain step. As a reminder, the expected value (or mean) of a Beta distribution is given by its shape parameters as $\frac{\alpha}{\alpha+\beta}$. Because these expected values and their standard deviations are drawn directly from the HBM framework, the measurement uncertainties of individual orbital eccentricities ($\sigma_{e, i}$) are not ignored; rather, they are forward-modeled into the population-level uncertainties ($\sigma_1$ and $\sigma_2$).

We note that this metric is inherently conservative; because it compares only the first moments, Beta distributions with distinctly different shapes but similar expected values ($\langle e \rangle$) will not be strongly distinguished by this Z-score. Despite this conservative approach, adopting the $12\,M_{\mathrm{Jup}}$ threshold yields a clear divergence between the two populations across all tested hyperprior families, with high statistical significance ($>4\sigma$). The higher-mass population ($\ge 12\,M_{\mathrm{Jup}}$) exhibits a broad distribution indicating a preference for moderately eccentric orbits. In contrast, the lower-mass population ($< 12\,M_{\mathrm{Jup}}$) shows a sharp concentration toward low eccentricities, peaking near $e \simeq 0$.

\subsection{Determining the Optimal Boundaries}
\label{sec:optimal_boundaries}
While the boundary between giant planets and brown dwarfs is traditionally placed at the deuterium-burning limit of $\sim13\,M_{\mathrm{Jup}}$, we sought to empirically determine how to divide our sample to yield the maximum statistical difference in orbital eccentricity. To achieve this, we repeated the hierarchical Bayesian inference process described above, but considered a range of sliding mass boundaries ($M_{c}$) between $5$ and $60\,M_{\mathrm{Jup}}$. For each tested cutoff, the full sample was divided into two subsets defined as $M < M_{c}$ and $M \ge M_{c}$. 

\begin{figure}[ht!]
    \centering
    \includegraphics[width=\columnwidth]{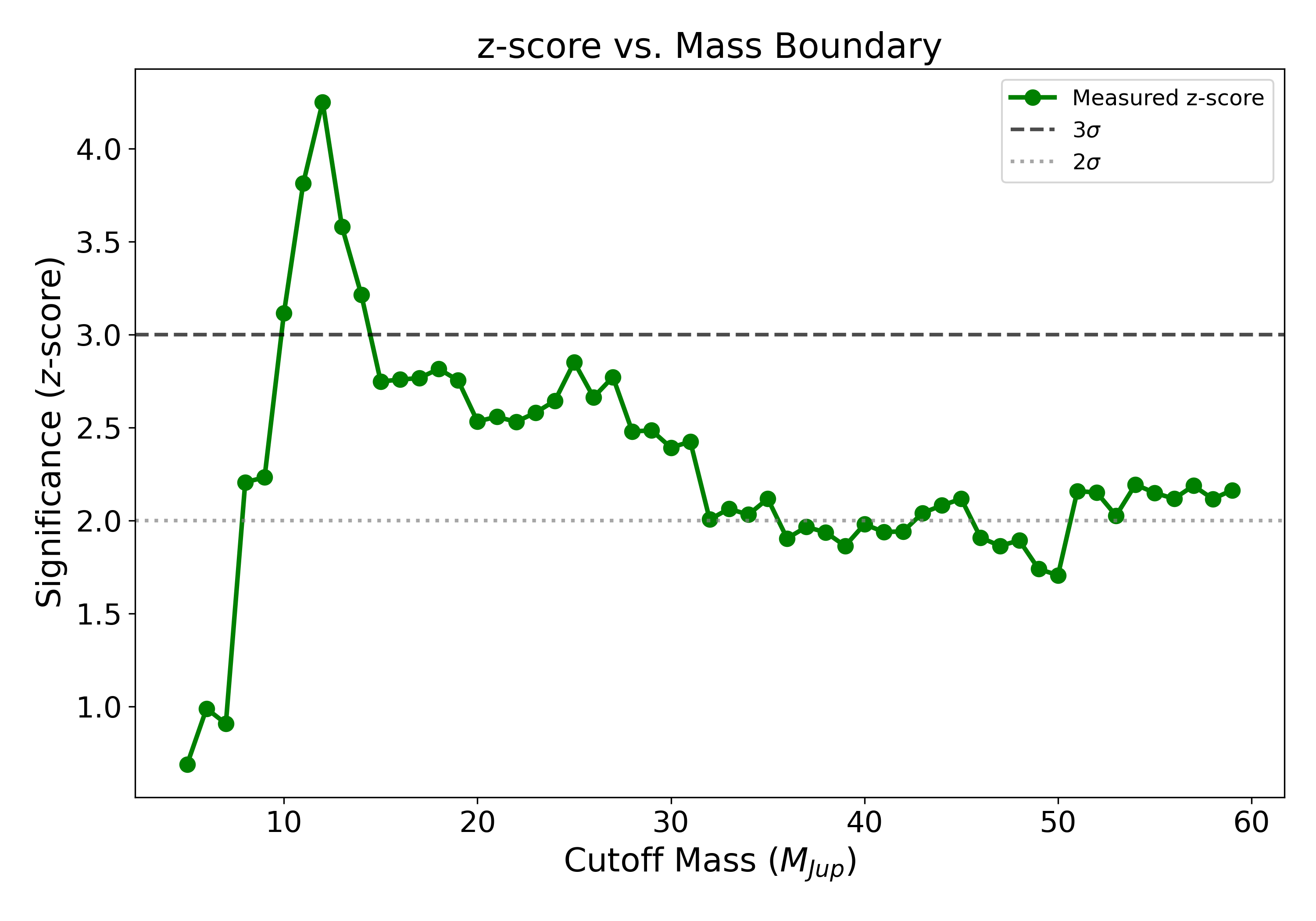}
    \caption{Statistical significance (Z-score) of the divergence in mean orbital eccentricity between low-mass and high-mass companion populations as a function of the dividing mass boundary. The Z-score is calculated by comparing the mean eccentricities of companions below and above each tested mass cutoff. A distinct peak in statistical separation ($Z = 3.95$) emerges near $11$--$12\,M_\mathrm{Jup}$, empirically motivating the division of our sample into planetary-mass ($<12\,M_\mathrm{Jup}$) and brown dwarf ($\ge12\,M_\mathrm{Jup}$) dynamical regimes. Horizontal lines denote the $2\sigma$ and $3\sigma$ for reference.}
    \label{fig:z_score_analysis}
\end{figure}

Our analysis indicates that a distinct peak in statistical separation ($Z = 3.95$) emerges when dividing the sample between $12\,M_{\mathrm{Jup}}$ (Figure~\ref{fig:z_score_analysis}). This peak empirically motivates our decision to split the sample into planetary-mass ($<12\,M_\mathrm{Jup}$) and brown dwarf ($\ge12\,M_\mathrm{Jup}$) dynamical regimes. We note, however, that a boundary at $13\,M_{\mathrm{Jup}}$ yields a comparable statistical significance ($Z = 3.2$). Given the inherent uncertainties in mass estimates, we do not claim $12\,M_{\mathrm{Jup}}$ as a novel fundamental boundary; rather, we utilize it as the optimal statistical threshold for this specific dataset to maximally differentiate between the two populations.

\begin{figure}[ht!]
    \centering
    \includegraphics[width=\columnwidth]{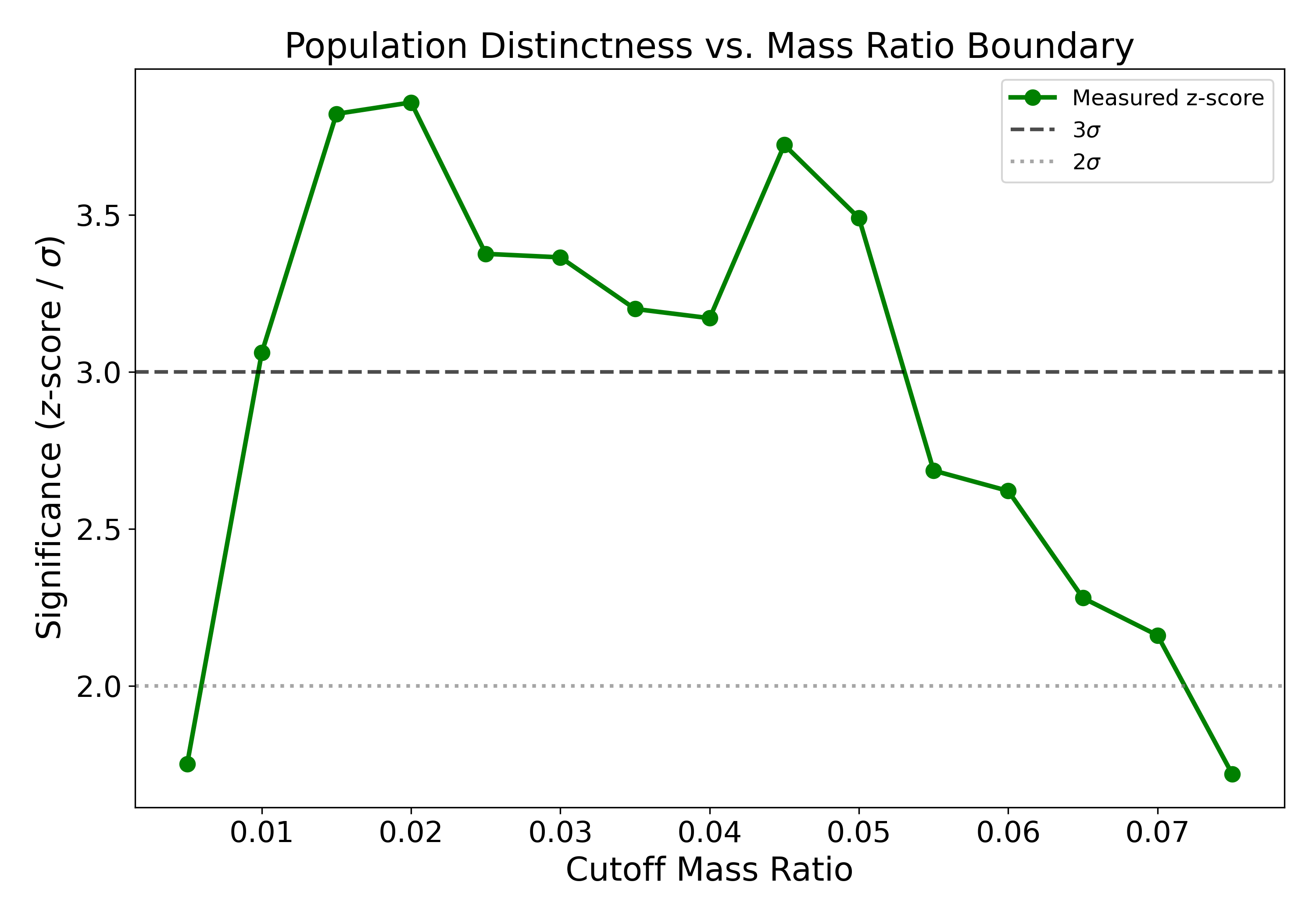}
    \caption{Statistical significance (Z-score) of the divergence in mean orbital eccentricity between companion populations as a function of the dividing mass ratio boundary. A distinct peak in statistical separation ($Z = 3.86$) emerges at a cutoff mass ratio of $0.02$, supporting a dynamical distinction between populations below and above this threshold. Horizontal lines denote the $2\sigma$ and $3\sigma$ significance levels for reference.}
    \label{fig:z_score_massratio_analysis}
\end{figure}

In addition to absolute mass, we also investigated the optimal division using the companion-to-host mass ratio ($q$). Applying the same sliding boundary technique, we evaluated mass ratio cutoffs ranging from $0.005$ to $0.075$. As shown in Figure~\ref{fig:z_score_massratio_analysis}, this analysis reveals a similarly high, albeit broader, peak in statistical separation ($Z = 3.86$) at a mass ratio of $0.02$.

While absolute companion mass exhibits a sharp statistical peak determining the dynamical boundary near $12\,M_\mathrm{Jup}$ (Figure~\ref{fig:z_score_analysis}), the divergence across mass ratios (Figure~\ref{fig:z_score_massratio_analysis}) reveals a broader, moderately significant plateau ($Z>3$) spanning $q = 0.015$ to $0.05$. This broader significance range in mass ratio likely reflects the underlying scatter in host star masses across our diverse sample, which smears out a strict transition threshold. However, this plateau may also carry physical significance: a persistent statistical divergence over a range of mass ratios is synonymous with a gradual transition between dominant formation mechanisms when scaled by the primary's mass, closely mirroring the gradual dynamical transitions observed in close-in planetary systems \citep{Gilbert_2026}.

\subsection{Planet Multiplicity Dependence}

\begin{figure*}
    \centering
    \includegraphics[width=\textwidth]{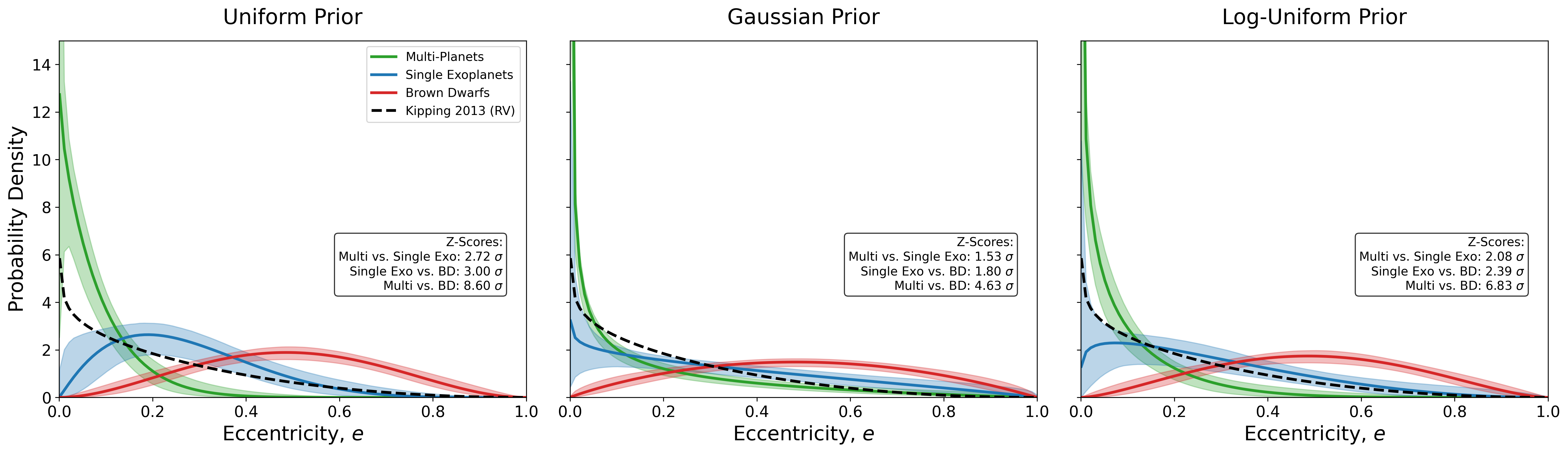}
    \caption{Detailed population-level eccentricity PDFs evaluating three distinct companion subtypes: Multi-Planet systems (green), Single exoplanets (blue), and drown dwarfs (red). For comparison, the reference \citet{Kipping2013} curve derived from radial velocity data is overlaid as a dashed black line. The annotated text boxes provide pairwise Z-scores, offering a comprehensive statistical evaluation of the separation between the identified companion populations.}
    \label{fig:hbm_3pop_comparison}
\end{figure*}

To further investigate these dynamical signatures, we explored whether system multiplicity correlates with orbital eccentricity. The relationship between multiplicity and orbital architecture is a fundamentally important feature of exoplanet demographics, with previous studies clearly establishing that multi-planet systems are dynamically cooler than their single-planet counterparts \citep{Limbach2015, VanEylen_2015}. We divided the planet sample into single-planet, brown dwarf, and multi-planet systems to examine this trend. Each subset was analyzed independently using the \textit{ePop!} framework. The inferred population distributions comparing multi-planets, single exoplanets, and brown dwarfs, separated by the 12 $M_\mathrm{Jup}$ mass boundary, are presented in Figure~\ref{fig:hbm_3pop_comparison}.

In strong agreement with both \citet{Limbach2015, VanEylen_2015}, our multi-companion systems exhibit eccentricity distributions that peak sharply near $e \approx 0$, with the probability density declining rapidly toward higher eccentricities (Figure~\ref{fig:hbm_3pop_comparison}). This is consistent with dynamically cold and stable architectures. The single exoplanet population displays a broader distribution. This suggests that dynamical stability constraints in multi-body systems strongly favor low-eccentricity orbits, while single-companion systems may represent the outcomes of past dynamical instabilities, such as early scattering events that ejected companions and left a single survivor on a more eccentric orbit.

To define our multi-companion subsample, we queried the NASA Exoplanet Archive and existing literature for all wide-separation companions in our dataset that possess at least one known additional planetary or brown dwarf companion in the system, regardless of their orbital separation (e.g., HR 8799, PDS 70, $\beta$ Pic).

When evaluating the distinct low-eccentricity peak of these multi-planet systems, it is crucial to consider the detection constraints of our ``single-planet'' sample. High-contrast imaging surveys naturally suffer from completeness limits, particularly at small separations and low masses. It is plausible that additional, unseen companions reside within some of our supposedly single-planet systems. However, this observational bias ultimately strengthens our conclusions: if some of the low-eccentricity ``singles'' are actually unrevealed multi-planet systems, properly reclassifying them would remove low-eccentricity data points from the single-planet distribution. This would push the true isolated single-planet distribution toward even higher eccentricities, further deepening the dichotomy between dynamically hot single planets and dynamically cold multi-planet architectures.

\section{Discussion}

In this study, we compile a list of 73 directly imaged planets and brown dwarfs spanning $3$--732\,au and study their population-level eccentricity distributions using a hierarchical Bayesian framework built upon updated orbit fits. The full compilation of astrometric measurements used to derive these updated orbits is summarized in Table \ref{tab:astrometry_sample}. Motivated by previous work demonstrating the sensitivity of population-level inference to hyperprior choices \citep[e.g.,][]{Bowler_2020, nagpal2023}, we adopt a flexible Beta-distribution parameterization to investigate how the inferred eccentricity distribution varies, both when we change priors, and when we subdivide according to physically motivated criteria.

When dividing the sample by companion mass into "exoplanets" and "brown dwarfs," we evaluated the boundary between these populations by calculating the Z-score for the difference in mean eccentricities across varying mass thresholds (summarized in Table \ref{tab:hbm_posteriors}). While the statistical divergence formally peaks at $12\,M_{\mathrm{Jup}}$, the Z-score for the canonical $13\,M_{\mathrm{Jup}}$ deuterium-burning limit remains statistically comparable. Because $13\,M_{\mathrm{Jup}}$ also represents a sufficiently significant boundary, we caution against over-interpreting $12\,M_{\mathrm{Jup}}$ as a strictly separate physical boundary.

Applying either threshold, however, recovers a robust mass-dependent eccentricity structure consistent with earlier population analyses. Planets exhibit a low-eccentricity distribution peaking near $e \approx 0$ with a mean eccentricity of $\langle e \rangle \approx 0.2$, whereas higher-mass brown dwarf companions preferentially occupy significantly more eccentric orbits, with a peak near $e \approx 0.4$. 

Our inferred distributions can be directly compared with previous population-level analyses of wide-separation companions. We find strong agreement with the initial statistical dichotomy proposed by \citet{Bowler_2020} and the framework explored by \citet{nagpal2023}, but with a critical distinction: our inferred eccentricity distributions are robust against prior dependency. Furthermore, our results align well with recent expansions of the astrometric catalog \citep[e.g.,][]{doo_2023}, which similarly found that brown dwarfs occupy systematically higher eccentricities compared to giant planets. As the time baselines have increased and \textsc{GRAVITY} measurements have been incorporated, the statistical divergence between the wide-separation planet and brown dwarf populations has only become more robust, confirming the broad demographic trends identified in these previous works.

This dichotomy supports distinct dominant formation scenarios coupled with differing dynamical histories. Planets form via core accretion \citep[e.g.,][]{lambrechts2014} within protoplanetary disks, a process that naturally yields initially circular orbits, with subsequent moderate scattering shaping the final configurations. Conversely, brown dwarf companions likely emerge from a more heterogeneous mix of formation pathways, spanning both disk instability \citep[e.g.,][]{boss1997, durisen2007} and molecular cloud fragmentation akin to binary star formation \citep[e.g.,][]{bate2009}. Recent population synthesis models by \citet{Schib2025,Kratter_2010} demonstrate that disk instability can yield wide-separation companions, frequently producing multiple initial brown dwarfs. These early $N$-body interactions lead to violent scattering and ejections \citep[e.g.,][]{RasioFord1996, Chatterjee2008}, typically leaving a single surviving brown dwarf companion on a moderately eccentric orbit. Remarkably, the predicted average eccentricity of $\sim 0.5$ for these lone survivors in the \citet{Schib2025} framework mirrors the empirical peak near $e \approx 0.5$ that we derive for our high-mass population. A combination of cloud collapse and disk instability, coupled with subsequent dynamical evolution—provides a highly plausible and comprehensive framework for explaining the orbital architectures of these massive companions.

Further evidence for these distinct dynamical histories arises when the planet sample is subdivided by system architecture. Companions in multi-planet systems exhibit markedly lower eccentricities than single-planet systems, with a mean eccentricity of $\langle e \rangle \approx 0.1$, likely preserving the dynamically cooler configurations of their natal disks. It is important to note that there is a tentative preference for multi-planet systems to possess lower eccentricities, but we remain statistically limited by the small sample size of single giant planets (yielding a significance of $z = 1.53$, as detailed in Table \ref{tab:hbm_posteriors}). If this tentative dichotomy holds true, elevated eccentricities for single giant planets are likely driven by post-formation dynamical scattering events \citep[e.g.,][]{juric2008, Gilbert_2026} following their initial formation via core accretion. Multi-planet systems, in contrast, appear to be the surviving populations that avoided such violent instabilities. Ultimately, the observed dichotomy between single and multi-planet systems is likely a direct consequence of which systems underwent violent scattering events versus those that remained stable.

It is also instructive to compare our wide-separation sample with closer-in giant planets and brown dwarfs that reside at shorter separations. Radial velocity and transit surveys have revealed that close-in exoplanets exhibit a pronounced pile-up at low eccentricities coupled with a broad, high-$e$ tail \citep[e.g.,][]{Gilbert_2026, Blunt_2026}. Specifically, \citet{Gilbert_2026} and \citet{Blunt_2026} both discuss how eccentricity increases toward higher companion masses (including brown dwarfs), a trend they attribute to violent dynamical interactions and scattering—a pattern perfectly mirrored by our wide-separation companions. The closer-in giant planets share a remarkably similar underlying eccentricity architecture to our wide-separation planet sample. This similarity suggests they experienced broadly consistent dynamical evolution: core accretion establishes a baseline of low-eccentricity orbits, while post-formation planet--planet scattering populates the higher eccentricity tail. The agreement between the short-period and wide-separation planetary distributions implies that dynamical scattering is a ubiquitous process shaping planetary architectures across a vast range of orbital scales.

It is also instructive to compare our wide-separation sample with closer-in giant planets and brown dwarfs that reside at shorter separations. While surveys of the broader exoplanet population reveal a general pile-up at low eccentricities coupled with a broad, high-$e$ tail \citep[e.g.,][]{Kipping2013}, focusing specifically on closer-in giant planets reveals a dynamically hotter architecture heavily shaped by scattering \citep{Morgan2025, Morgan2026}. Furthermore, \citet{Gilbert_2026} and \citet{Blunt_2026} note that eccentricity increases toward higher companion masses (extending across the 12 $M_\mathrm{Jup}$ boundary into the brown dwarf regime), a trend they also attribute to violent dynamical interactions, a pattern perfectly mirrored by our wide-separation companions. The closer-in giant planets share a remarkably similar underlying eccentricity architecture to our wide-separation planet sample. This similarity suggests they experienced broadly consistent dynamical evolution: core accretion establishes a baseline of low-eccentricity orbits, while post-formation planet-planet scattering populates the higher eccentricity tail. The agreement between the short-period and wide-separation planetary distributions implies that dynamical scattering is a ubiquitous process shaping planetary architectures across a vast range of orbital scales.

\section{Conclusion}

In this work, we first present 13 new orbit fits utilizing high-precision \textsc{GRAVITY} astrometry. Building upon these updated orbits, we compiled a sample of 73 wide-separation directly imaged companions spanning $\sim 3$--$420$\,au. By employing a hierarchical Bayesian framework, we modeled the underlying eccentricity populations using a Beta distribution, parameterized by $\alpha$ and $\beta$.

Our primary findings are as follows:
\begin{itemize}
    \item \textbf{Mass-Dependent Eccentricity \& Formation:} We confirm a distinct bifurcation in orbital eccentricity between giant planets and brown dwarfs beyond 2\,au. Exoplanets strongly favor low eccentricities (peaking near $e \approx 0$, with $\langle e \rangle \approx 0.2$), consistent with formation via a core accretion process that initially places planets on nearly circular orbits \citep{lambrechts2014}. In contrast, brown dwarfs occupy a dynamically hotter regime ($\alpha \approx 2.12, \beta \approx 2.39$, peaking at $e \approx 0.5$). This signature is indicative of a mixed-origin framework---combining disk instability \citep{boss1997, Schib2025} and turbulent cloud fragmentation \citep{Bate2002}---where subsequent dynamical scattering violently shapes the final architectures across these intermediate and wide separations.
    
    \item \textbf{System Architecture \& Scattering:} Multi-planet systems universally favor low-eccentricity orbits ($\langle e \rangle \approx 0.1$), likely preserving the cool dynamical state of their natal disks. Single companions exhibit much broader, highly eccentric distributions. This highlights that post-formation scattering \citep{RasioFord1996, juric2008} plays a dominant role in shaping final architectures: the observed eccentricity distributions are largely dictated by whether systems experienced violent dynamical instabilities or remained stable.
\end{itemize}

Ultimately, the defining achievement of this work is that, for the first time, we derive population-level eccentricity distributions for wide-separation giant planets that are no longer hyperprior dependent. Thanks to the unprecedented precision of \textsc{GRAVITY} astrometry, these robust distributions allow us to definitively extract insights on planet formation and dynamical evolution directly from the shapes of the orbital architectures. Continued astrometric monitoring, combined with new planet discoveries from ongoing and future direct-imaging surveys, will only further sharpen these constraints.


\begin{acknowledgements}
    J.J.W. and J.R. are supported by NASA XRP Grant 80NSSC23K0280. J.J.W. also is supposed by the Sloan Foundation.
    This work used computing resources provided by Northwestern University and the Center for Interdisciplinary Exploration and Research in Astrophysics (CIERA). This research was supported in part through the computational resources and staff contributions provided for the Quest high performance computing facility at Northwestern University which is jointly supported by the Office of the Provost, the Office for Research, and Northwestern University Information Technology. This work was supported by the Paris \^{I}le-de-France Region; the French National Research Agency (ANR) under grant ANR-23-EDIR-0003 (GRAFITY); and the ``Action Th\'ematique Gravitation R\'ef\'erences Astronomie M\'etrologie'' (ATGRAM), the ``Action Th\'ematique Ph\'enom\`enes Extr\^emes et Multimessagers'' (ATPEM), and the ``Action Th\'ematique Cosmologie et Galaxies'' (ATCG) of CNRS/INSU, with co-funding by CNRS/IN2P3, CNRS/INP, CEA, and CNES.
\end{acknowledgements}

\appendix

\section{Observing Log}
\label{appendix:observing_log_appendix}

This appendix provides the detailed observing log for the high-contrast imaging and interferometric observations presented in this work. Table~\ref{tab:observing_log} summarizes the target names, observation dates, instrument setups, and atmospheric conditions for each epoch.

\startlongtable
\begin{deluxetable*}{ccccccccc}
\tablewidth{\textwidth}
\tablecaption{Observing Log\label{tab:observing_log}}
\tablehead{
\colhead{Target} & \colhead{Date} & \colhead{Start} & \colhead{End} & \colhead{NEXP/NDIT/DIT} & \colhead{Airmass} & \colhead{$\tau_0$} & \colhead{Seeing} & \colhead{Fiber pointing} \\
\colhead{} & \colhead{UT date} & \colhead{UT time} & \colhead{UT time} & \colhead{} & \colhead{} & \colhead{} & \colhead{} & \colhead{$\Delta$RA/$\Delta$DEC}
}
\startdata
\multicolumn{9}{c}{\textbf{$\beta$ pic b and c}} \\
\hline
Beta Pic & 2022-01-25 & 2:55:39 & 4:05:12 & 2/64/0.3s & 1.13--1.21 & & 0.62--0.94$^{\prime\prime}$ & [0.0, 0.0] \\
Beta Pic & 2022-01-25 & 2:58:12 & 4:50:33 & 7/4/100.0s & 1.13--1.31 & & 0.49--1.01$^{\prime\prime}$ & [45.3, 79.2] \\
Beta Pic & 2022-01-25 & 3:12:48 & 4:28:54 & 4/4/100.0s & 1.14--1.27 & & 0.51--0.89$^{\prime\prime}$ & [256.6, 421.8] \\
Beta Pic & 2022-08-18 & 8:13:00 & 10:09:17 & 5/92/0.30s & 1.25--1.83 & & 0.70--1.44$^{\prime\prime}$ & [0.0, 0.0] \\
Beta Pic & 2022-08-18 & 8:15:47 & 10:27:41 & 10/32/10.00s & 1.26--1.77 & & 0.59--1.46$^{\prime\prime}$ & [45.7, 74.2] \\
Beta Pic & 2022-08-18 & 8:21:59 & 10:29:17 & 4/32/10.00s & 1.31--1.73 & & 0.90--1.24$^{\prime\prime}$ & [273.9, 447.5] \\
\hline
\multicolumn{9}{c}{\textbf{CD-35 2722}} \\
\hline
HD 30003 A & 2022-10-07 & 6:33:01 & 6:42:30 & 4/16/3.00s & 1.27--1.28 & & 0.40--0.48$^{\prime\prime}$ & [3933.0, 38.0] \\
CD-35 2722 & 2022-10-07 & 6:55:22 & 7:02:09 & 3/4/100.00s & 1.25--1.28 & & 0.45--0.48$^{\prime\prime}$ & [-2413.9, -1401.0] \\
HD 30003 A & 2022-10-07 & 7:27:40 & 7:36:09 & 4/16/3.00s & 1.22--1.23 & & 0.34--0.39$^{\prime\prime}$ & [-3933.0, -38.0] \\
CD-35 2722 & 2022-10-07 & 7:49:41 & 8:12:30 & 2/4/100.00s & 1.10--1.13 & & 0.36--0.39$^{\prime\prime}$ & [-2414.0, -1403.4] \\
HD 30003 A & 2023-10-04 & 6:57:44 & 7:05:08 & 4/8/3.00s & 1.26--1.27 & & 0.55--0.63$^{\prime\prime}$ & [3953.4, 41.1] \\
CD-35 2722 & 2023-10-04 & 7:13:07 & 7:35:29 & 2/4/100.00s & 1.21--1.24 & & 0.57--0.60$^{\prime\prime}$ & [-2384.5, -1397.1] \\
HD 30003 A & 2023-10-04 & 7:42:46 & 7:49:35 & 4/8/3.00s & 1.22--1.23 & & 0.47--0.52$^{\prime\prime}$ & [-3953.4, -41.1] \\
CD-35 2722 & 2023-10-04 & 7:56:38 & 8:19:02 & 2/4/100.00s & 1.11--1.13 & & 0.52--0.61$^{\prime\prime}$ & [-2381.8, -1398.9] \\
\hline
\multicolumn{9}{c}{\textbf{HD 984}} \\
\hline
HD 984 & 2022-10-24 & 1:12:26 & 1:49:59 & 2/8/10.00s & 1.08--1.14 & & 0.43--0.66$^{\prime\prime}$ & [0.0, 0.0] \\
HD 984 B & 2022-10-24 & 1:28:11 & 2:01:41 & 3/8/30.00s & 1.07--1.11 & & 0.51--0.60$^{\prime\prime}$ & [224.161, 273.197] \\
HD 984 B & 2022-10-24 & 1:17:37 & 1:56:50 & 3/8/30.00s & 1.07--1.13 & & 0.47--0.64$^{\prime\prime}$ & [161.738, 197.309] \\
\hline
\multicolumn{9}{c}{\textbf{HD 1160}} \\
\hline
HD 1160 & 2022-08-11 & 6:43:27 & 8:44:36 & 10/4/30.00s & 1.14--1.19 & & 0.48--0.97$^{\prime\prime}$ & [0.0, 0.0] \\
HD 1160 B & 2022-08-11 & 6:51:20 & 8:41:09 & 9/4/100.00s & 1.14--1.17 & & 0.40--0.78$^{\prime\prime}$ & [-714.9, -342.2] \\
HD 1160 & 2022-11-08 & 4:04:31 & 4:36:36 & 2/16/3.00s & 1.38--1.55 & & 0.52--0.66$^{\prime\prime}$ & [0.0, 0.0] \\
HD 1160 B & 2022-11-08 & 4:07:45 & 4:45:24 & 3/16/30.00s & 1.40--1.61 & & 0.52--0.73$^{\prime\prime}$ & [-721.0, -344.68] \\
HD 1160 & 2023-07-18 & 8:02:46 & 9:58:26 & 10/4/30.00s & 1.15--1.21 & & 0.45--0.64$^{\prime\prime}$ & [0.0, 0.0] \\
HD 1160 B & 2023-07-18 & 8:08:16 & 9:49:41 & 8/4/100.00s & 1.14--1.61 & & 0.53--0.73$^{\prime\prime}$ & [-716.1, -343.8] \\
\hline
\multicolumn{9}{c}{\textbf{HD 4113}} \\
\hline
HD 4113 & 2024-11-13 & 2:30:10 & 2:31:40 & 1/8/10.00s & 1.16--1.17 & & 0.97--1.00$^{\prime\prime}$ & [0.0, 0.0] \\
HD 4113 C & 2024-11-13 & 3:04:36 & 4:43:47 & 7/4/100.00s & 1.06--1.27 & & 0.82--1.22$^{\prime\prime}$ & [454.37, 573.27] \\
HD 25535 & 2024-11-13 & 5:13:23 & 5:16:38 & 2/64/1.00s & 1.01--1.01 & & 0.67--0.82$^{\prime\prime}$ & [695.47, 813.02] \\
HD 25535 & 2024-11-13 & 5:20:08 & 5:23:26 & 2/64/1.00s & 1.01--1.01 & & 0.74--0.78$^{\prime\prime}$ & [-695.47, -813.02] \\
HD 4113 C & 2024-11-18 & 23:58:14 & 1:20:54 & 8/4/100.00s & 1.03--1.10 & & 0.56--0.95$^{\prime\prime}$ & [463.0, 580.0] \\
HD 25535 & 2024-11-18 & 2:41:20 & 2:51:03 & 3/64/1.00s & 1.14--1.16 & & 0.60--0.79$^{\prime\prime}$ & [695.47, 813.02] \\
HD 25535 & 2024-11-18 & 2:55:14 & 3:05:18 & 2/64/1.00s & 1.11--1.13 & & 0.65--0.71$^{\prime\prime}$ & [-695.47, -813.02] \\
\hline
\multicolumn{9}{c}{\textbf{HD 4747}} \\
\hline
HD 4747 & 2022-08-11 & 8:53:51 & 9:43:03 & 5/8/10.00s & 1.01--1.07 & & 0.51--0.95$^{\prime\prime}$ & [0.0, 0.0] \\
HD 4747 & 2022-08-11 & 8:57:57 & 9:04:45 & 1/4/100.00s & 1.02--1.02 & & 0.51--0.67$^{\prime\prime}$ & [-274.6, -443.2] \\
HD 4747 & 2022-08-11 & 9:07:31 & 9:14:18 & 1/4/100.00s & 1.02--1.03 & & 0.56--0.63$^{\prime\prime}$ & [-275.0, -442.5] \\
HD 4747 & 2022-08-11 & 9:19:03 & 9:25:51 & 1/4/100.00s & 1.04--1.04 & & 0.55--0.56$^{\prime\prime}$ & [-274.4, -443.1] \\
HD 4747 & 2022-08-11 & 9:28:39 & 9:35:30 & 1/4/100.00s & 1.05--1.06 & & 0.66--0.68$^{\prime\prime}$ & [-275.0, -442.6] \\
HD 4747 & 2023-07-21 & 7:28:43 & 8:57:19 & 10/8/10.00s & 1.01--1.15 & & 0.29--0.54$^{\prime\prime}$ & [0.0, 0.0] \\
HD 4747 & 2023-07-21 & 7:32:55 & 8:24:22 & 2/4/100.00s & 1.04--1.14 & & 0.38--0.50$^{\prime\prime}$ & [-299.1, -397.8] \\
HD 4747 & 2023-07-21 & 7:42:30 & 8:34:01 & 2/4/100.00s & 1.03--1.11 & & 0.36--0.40$^{\prime\prime}$ & [-301.7, -397.2] \\
HD 4747 & 2023-07-21 & 7:54:08 & 8:45:34 & 2/4/100.00s & 1.02--1.09 & & 0.29--0.51$^{\prime\prime}$ & [-301.5, -397.1] \\
HD 4747 & 2023-07-21 & 8:03:45 & 8:55:10 & 2/4/100.00s & 1.01--1.07 & & 0.33--0.49$^{\prime\prime}$ & [-300.5, -398.9] \\
\hline
\multicolumn{9}{c}{\textbf{HR 7672}} \\
\hline
15 Sge & 2022-09-05 & 3:14:06 & 3:59:50 & 4/16/3.00s & 1.45--1.64 & & 0.35--0.57$^{\prime\prime}$ & [0.0, 0.0] \\
HR 7672 B & 2022-09-05 & 3:17:13 & 3:31:14 & 2/4/100.00s & 1.46--1.51 & & 0.38--0.47$^{\prime\prime}$ & [-376.9, 685.8] \\
HR 7672 B & 2022-09-05 & 3:33:32 & 3:47:35 & 2/4/100.00s & 1.52--1.57 & & 0.36--0.39$^{\prime\prime}$ & [-377.6, 686.7] \\
HR 7672 B & 2022-09-05 & 3:51:21 & 3:58:08 & 1/4/100.00s & 1.59--1.63 & & 0.39--0.42$^{\prime\prime}$ & [-376.9, 687.7] \\
HR 7672 & 2023-07-21 & 6:06:05 & 6:41:13 & 3/16/3.00s & 1.43--1.54 & & 0.39--0.43$^{\prime\prime}$ & [0.0, 0.0] \\
HR 7672 & 2023-07-21 & 6:09:14 & 6:23:16 & 2/4/100.00s & 1.43--1.47 & & 0.36--0.41$^{\prime\prime}$ & [-412.2, 724.0] \\
HR 7672 & 2023-07-21 & 6:25:33 & 6:39:31 & 2/4/100.00s & 1.48--1.53 & & 0.41--0.43$^{\prime\prime}$ & [-414.3, 723.6] \\
HR 7672 & 2023-08-20 & 4:23:53 & 4:59:19 & 3/16/3.00s & 1.47--1.61 & & 0.56--1.11$^{\prime\prime}$ & [0.0, 0.0] \\
HR 7672 & 2023-08-20 & 4:27:05 & 4:41:07 & 2/4/100.00s & 1.48--1.53 & & 0.63--0.87$^{\prime\prime}$ & [-412.2, 724.0] \\
HR 7672 & 2023-08-20 & 4:43:33 & 4:57:34 & 2/4/100.00s & 1.54--1.60 & & 0.56--0.81$^{\prime\prime}$ & [-414.3, 723.6] \\
\hline
\multicolumn{9}{c}{\textbf{HD 95086}} \\
\hline
HD95086 & 2021-01-06 & 6:11:28 & 7:35:39 & 16/96/0.30s & 1.41--1.52 & & 0.54--1.56$^{\prime\prime}$ & [0.0, 0.0] \\
HD95086 b & 2021-01-06 & 6:14:39 & 6:22:51 & 2/16/30.00s & 1.50--1.52 & & 0.64--0.71$^{\prime\prime}$ & [380.2, -499.6] \\
HD95086 b & 2021-01-06 & 6:25:14 & 6:33:27 & 2/16/30.00s & 1.49--1.50 & & 0.54--0.65$^{\prime\prime}$ & [379.9, -498.9] \\
HD95086 b & 2021-01-06 & 6:37:24 & 6:45:36 & 2/16/30.00s & 1.47--1.48 & & 0.59--0.68$^{\prime\prime}$ & [380.8, -499.4] \\
HD95086 b & 2021-01-06 & 6:48:19 & 6:56:30 & 2/16/30.00s & 1.45--1.46 & & 0.59--0.63$^{\prime\prime}$ & [380.2, -498.9] \\
HD95086 b & 2021-01-06 & 7:00:51 & 7:09:03 & 2/16/30.00s & 1.44--1.45 & & 0.84--1.41$^{\prime\prime}$ & [379.4, -498.7] \\
HD95086 b & 2021-01-06 & 7:11:23 & 7:19:33 & 2/16/30.00s & 1.43--1.44 & & 1.22--1.25$^{\prime\prime}$ & [380.3, -499.5] \\
HD95086 b & 2021-01-06 & 7:25:38 & 7:33:51 & 2/16/30.00s & 1.42--1.42 & & 1.49--1.55$^{\prime\prime}$ & [380.3, -498.6] \\
HD95086 b & 2021-01-06 & 7:36:14 & 7:44:27 & 2/16/30.00s & 1.41--1.41 & & 1.04--1.56$^{\prime\prime}$ & [380.7, -499.3] \\
HD95086 b & 2021-04-01 & 3:26:40 & 4:48:12 & 16/96/0.30s & 1.40--1.47 & & 0.75--1.66$^{\prime\prime}$ & [0.0, 0.0] \\
HD95086 b & 2021-04-01 & 3:29:49 & 3:38:00 & 2/16/30.00s & 1.40--1.40 & & 1.27--1.56$^{\prime\prime}$ & [382.6, -498.0] \\
HD95086 b & 2021-04-01 & 3:40:52 & 3:49:03 & 2/16/30.00s & 1.40--1.41 & & 1.08--1.09$^{\prime\prime}$ & [381.7, -496.6] \\
HD95086 b & 2021-04-01 & 3:52:55 & 4:01:06 & 2/16/30.00s & 1.41--1.42 & & 0.93--1.42$^{\prime\prime}$ & [382.5, -497.3] \\
HD95086 b & 2021-04-01 & 4:03:28 & 4:11:39 & 2/16/30.00s & 1.42--1.42 & & 0.78--0.93$^{\prime\prime}$ & [382.8, -497.8] \\
HD95086 b & 2021-04-01 & 4:15:34 & 4:23:45 & 2/16/30.00s & 1.43--1.44 & & 0.94--1.43$^{\prime\prime}$ & [381.9, -497.8] \\
HD95086 b & 2021-04-01 & 4:26:07 & 4:34:18 & 2/16/30.00s & 1.44--1.45 & & 1.01--1.08$^{\prime\prime}$ & [381.8, -499.4] \\
HD95086 b & 2021-04-01 & 4:38:11 & 4:46:24 & 2/16/30.00s & 1.45--1.46 & & 0.75--1.12$^{\prime\prime}$ & [383.0, -495.9] \\
HD91881 & 2022-02-20 & 6:19:39 & 6:24:06 & 4/96/0.30s & 1.03--1.03 & & 0.58--0.66$^{\prime\prime}$ & [-1111.0, 700.0] \\
HD95086 & 2022-02-20 & 5:03:19 & 5:09:59 & 3/64/1.00s & 1.40--1.40 & & 0.47--0.60$^{\prime\prime}$ & [0.0, 0.0] \\
HD95086 & 2022-02-20 & 5:17:46 & 7:07:00 & 6/4/100.00s & 1.39--1.44 & & 0.51--0.66$^{\prime\prime}$ & [391.0, -492.6] \\
HD95086 & 2022-02-20 & 5:47:33 & 7:36:21 & 6/4/100.00s & 1.39--1.48 & & 0.46--0.68$^{\prime\prime}$ & [392.2, -492.0] \\
HD95086 & 2022-02-20 & 7:37:01 & 8:35:00 & 7/4/100.00s & 1.48--1.60 & & 0.43--0.65$^{\prime\prime}$ & [393.2, -487.9] \\
HD123227 & 2023-05-10 & 1:48:25 & 1:51:39 & 3/96/0.30s & 1.19--1.20 & & 0.64--0.72$^{\prime\prime}$ & [-401.1, 888.7] \\
HD91881 & 2023-05-10 & 2:14:09 & 2:16:12 & 2/96/0.30s & 1.14--1.14 & & 0.81--0.82$^{\prime\prime}$ & [-1111.0, 699.0] \\
HD95086 & 2023-05-10 & 0:36:25 & 0:43:12 & 1/4/100.00s & 1.39--1.39 & & 0.72--0.77$^{\prime\prime}$ & [402.4, -483.5] \\
HD95086 & 2023-05-10 & 0:46:42 & 0:53:30 & 1/4/100.00s & 1.39--1.40 & & 0.72--0.80$^{\prime\prime}$ & [402.6, -485.3] \\
HD95086 & 2023-05-10 & 0:54:10 & 1:37:27 & 5/4/100.00s & 1.40--1.42 & & 0.58--0.77$^{\prime\prime}$ & [401.8, -484.9] \\
\hline
\multicolumn{9}{c}{\textbf{HIP 64892}} \\
\hline
HD 115470 & 2023-07-20 & 0:12:18 & 0:19:06 & 1/4/100.00s & 1.17--1.19 & & 0.42--0.47$^{\prime\prime}$ & [-957.4, 869.3] \\
HD 115470 & 2023-07-20 & 0:28:20 & 0:35:09 & 1/4/100.00s & 1.21--1.22 & & 0.41--0.44$^{\prime\prime}$ & [-956.6, 869.0] \\
HD 115470 & 2023-07-20 & 0:40:51 & 0:47:39 & 1/4/100.00s & 1.24--1.26 & & 0.43--0.52$^{\prime\prime}$ & [-957.4, 870.9] \\
HD 115470 & 2023-07-19 & 23:51:43 & 0:53:24 & 6/4/30.00s & 1.14--1.27 & & 0.39--0.52$^{\prime\prime}$ & [0.0, 0.0] \\
HD 115470 & 2023-07-19 & 23:57:14 & 1:03:30 & 2/4/100.00s & 1.14--1.30 & & 0.47--0.59$^{\prime\prime}$ & [-957.7, 871.6] \\
HD 115470 & 2023-07-20 & 23:43:44 & 23:50:30 & 1/4/100.00s & 1.13--1.14 & & 0.48--0.51$^{\prime\prime}$ & [-956.6, 869.0] \\
HD 115470 & 2023-07-20 & 23:51:52 & 0:05:03 & 2/4/30.00s & 1.14--1.17 & & 0.45--0.51$^{\prime\prime}$ & [0.0, 0.0] \\
HD 115470 & 2023-07-20 & 23:54:37 & 0:01:24 & 1/4/100.00s & 1.15--1.16 & & 0.44--0.45$^{\prime\prime}$ & [-957.4, 870.9] \\
HD 115470 & 2024-02-11 & 5:33:12 & 6:48:13 & 2/4/100.00s & 1.15--1.35 & & 0.46--0.55$^{\prime\prime}$ & [-958.8, 873.1] \\
HD 115470 & 2024-02-11 & 5:44:02 & 6:59:04 & 2/4/100.00s & 1.13--1.31 & & 0.46--0.54$^{\prime\prime}$ & [-956.6, 870.2] \\
HD 115470 & 2024-02-11 & 5:51:44 & 7:29:16 & 9/4/30.00s & 1.09--1.28 & & 0.43--0.64$^{\prime\prime}$ & [0.0, 0.0] \\
HD 115470 & 2024-02-11 & 5:57:52 & 7:13:16 & 2/4/100.00s & 1.11--1.27 & & 0.48--0.63$^{\prime\prime}$ & [-954.5, 871.7] \\
HD 115470 & 2024-02-11 & 6:08:31 & 7:24:04 & 2/4/100.00s & 1.10--1.24 & & 0.47--0.67$^{\prime\prime}$ & [-957.5, 872.6] \\
\hline
\multicolumn{9}{c}{\textbf{HR 3549}} \\
\hline
HD 76346 & 2022-12-20 & 4:31:42 & 6:17:50 & 8/4/30.00s & 1.23--1.45 & & 0.76--1.22$^{\prime\prime}$ & [0.0, 0.0] \\
HD 76346 & 2022-12-20 & 4:37:18 & 5:43:23 & 2/4/100.00s & 1.27--1.44 & & 0.70--1.19$^{\prime\prime}$ & [375.8, -726.4] \\
HD 76346 & 2022-12-20 & 4:55:21 & 6:01:59 & 2/4/100.00s & 1.25--1.38 & & 0.76--1.29$^{\prime\prime}$ & [383.2, -735.0] \\
HD 76346 & 2022-12-20 & 5:13:01 & 6:15:02 & 2/4/100.00s & 1.23--1.34 & & 0.76--1.31$^{\prime\prime}$ & [379.0, -732.3] \\
HD 76346 & 2023-11-18 & 6:15:41 & 6:49:46 & 3/4/30.00s & 1.42--1.54 & & 0.65--0.88$^{\prime\prime}$ & [0.0, 0.0] \\
HD 76346 & 2023-11-18 & 6:21:36 & 6:28:28 & 1/4/100.00s & 1.49--1.51 & & 0.70--0.97$^{\prime\prime}$ & [381.3, -722.2] \\
HD 76346 & 2023-11-18 & 6:39:55 & 6:46:49 & 1/4/100.00s & 1.43--1.45 & & 0.79--0.79$^{\prime\prime}$ & [384.5, -722.5] \\
HD 76346 & 2023-11-18 & 6:53:28 & 7:00:19 & 1/4/100.00s & 1.39--1.41 & & 0.70--0.81$^{\prime\prime}$ & [383.9, -722.6] \\
HD 76346 & 2023-12-18 & 5:50:31 & 7:31:33 & 8/4/30.00s & 1.18--1.28 & & 0.36--0.48$^{\prime\prime}$ & [0.0, 0.0] \\
HD 76346 & 2023-12-18 & 5:56:24 & 6:56:42 & 2/4/100.00s & 1.20--1.27 & & 0.40--0.46$^{\prime\prime}$ & [381.3, -722.2] \\
HD 76346 & 2023-12-18 & 6:14:44 & 7:15:03 & 2/4/100.00s & 1.19--1.24 & & 0.39--0.45$^{\prime\prime}$ & [384.5, -722.5] \\
HD 76346 & 2023-12-18 & 6:28:17 & 7:28:33 & 2/4/100.00s & 1.18--1.22 & & 0.37--0.44$^{\prime\prime}$ & [383.9, -722.6] \\
\hline
\multicolumn{9}{c}{\textbf{$\mu^2$ Sco}} \\
\hline
$\mu^2$ Sco & 2023-07-02 & 1:20:05 & 1:57:21 & 3/64/0.30s & 1.05--1.10 & & 0.68--0.80$^{\prime\prime}$ & [0.0, 0.0] \\
$\mu^2$ Sco & 2023-07-02 & 2:07:28 & 2:50:27 & 7/8/30.00s & 1.03--1.04 & & 0.59--0.97$^{\prime\prime}$ & [-1397.7, -1000.7] \\
HD174536 & 2023-07-02 & 2:58:45 & 3:02:45 & 2/32/3.00s & 1.12--1.13 & & 0.56--0.69$^{\prime\prime}$ & [315.5, -1486.3] \\
HD174536 & 2023-07-02 & 3:10:47 & 3:12:48 & 2/96/0.30s & 1.10--1.11 & & 0.75--0.96$^{\prime\prime}$ & [-315.5, 1486.3] \\
\hline
\multicolumn{9}{c}{\textbf{PZ Tel}} \\
\hline
PZ Tel & 2022-06-10 & 9:08:09 & 9:56:22 & 5/4/30.00s & 1.32--1.50 & & 0.40--0.73$^{\prime\prime}$ & [0.0, 0.0] \\
PZ Tel & 2022-06-10 & 9:13:31 & 9:20:19 & 1/4/100.00s & 1.34--1.36 & & 0.58--0.73$^{\prime\prime}$ & [561.6, 339.5] \\
PZ Tel & 2022-06-10 & 9:23:43 & 9:30:31 & 1/4/100.00s & 1.37--1.40 & & 0.57--0.63$^{\prime\prime}$ & [561.5, 337.6] \\
PZ Tel & 2022-06-10 & 9:36:34 & 9:43:22 & 1/4/100.00s & 1.42--1.45 & & 0.47--0.62$^{\prime\prime}$ & [562.1, 338.8] \\
PZ Tel & 2022-06-10 & 9:46:47 & 9:53:34 & 1/4/100.00s & 1.46--1.49 & & 0.41--0.44$^{\prime\prime}$ & [562.7, 338.7] \\
PZ Tel & 2022-08-14 & 5:14:02 & 6:02:29 & 5/4/30.00s & 1.39--1.61 & & 0.56--0.88$^{\prime\prime}$ & [0.0, 0.0] \\
PZ Tel & 2022-08-14 & 5:19:26 & 5:26:16 & 1/4/100.00s & 1.41--1.44 & & 0.62--0.64$^{\prime\prime}$ & [561.6, 339.5] \\
PZ Tel & 2022-08-14 & 5:29:43 & 5:36:29 & 1/4/100.00s & 1.45--1.48 & & 0.61--0.69$^{\prime\prime}$ & [561.5, 337.6] \\
PZ Tel & 2022-08-14 & 5:42:38 & 5:49:26 & 1/4/100.00s & 1.51--1.54 & & 0.61--0.68$^{\prime\prime}$ & [562.1, 338.8] \\
PZ Tel & 2022-08-14 & 5:52:50 & 5:59:41 & 1/4/100.00s & 1.56--1.60 & & 0.72--0.88$^{\prime\prime}$ & [562.7, 338.7] \\
PZ Tel & 2023-06-22 & 7:01:30 & 8:40:44 & 10/4/30.00s & 1.16--1.38 & & 0.41--0.67$^{\prime\prime}$ & [0.0, 0.0] \\
PZ Tel & 2023-06-22 & 7:06:58 & 8:04:32 & 2/4/100.00s & 1.17--1.27 & & 0.43--0.54$^{\prime\prime}$ & [577.0, 348.7] \\
PZ Tel & 2023-06-22 & 7:17:13 & 8:14:47 & 2/4/100.00s & 1.18--1.30 & & 0.41--0.59$^{\prime\prime}$ & [577.7, 348.7] \\
PZ Tel & 2023-06-22 & 7:30:09 & 8:27:41 & 2/4/100.00s & 1.20--1.34 & & 0.46--0.59$^{\prime\prime}$ & [577.4, 349.4] \\
PZ Tel & 2023-06-22 & 7:40:25 & 8:37:56 & 2/4/100.00s & 1.22--1.37 & & 0.45--0.67$^{\prime\prime}$ & [576.3, 349.4] \\
\enddata
\end{deluxetable*}
\clearpage

\section{Corner plots}
\label{appendix:cornerplots_appendix}
\begin{figure*}[p]
    \centering
    \begin{minipage}{\textwidth}
        \centering
        \includegraphics[width=0.75\linewidth,height=0.42\textheight,keepaspectratio]{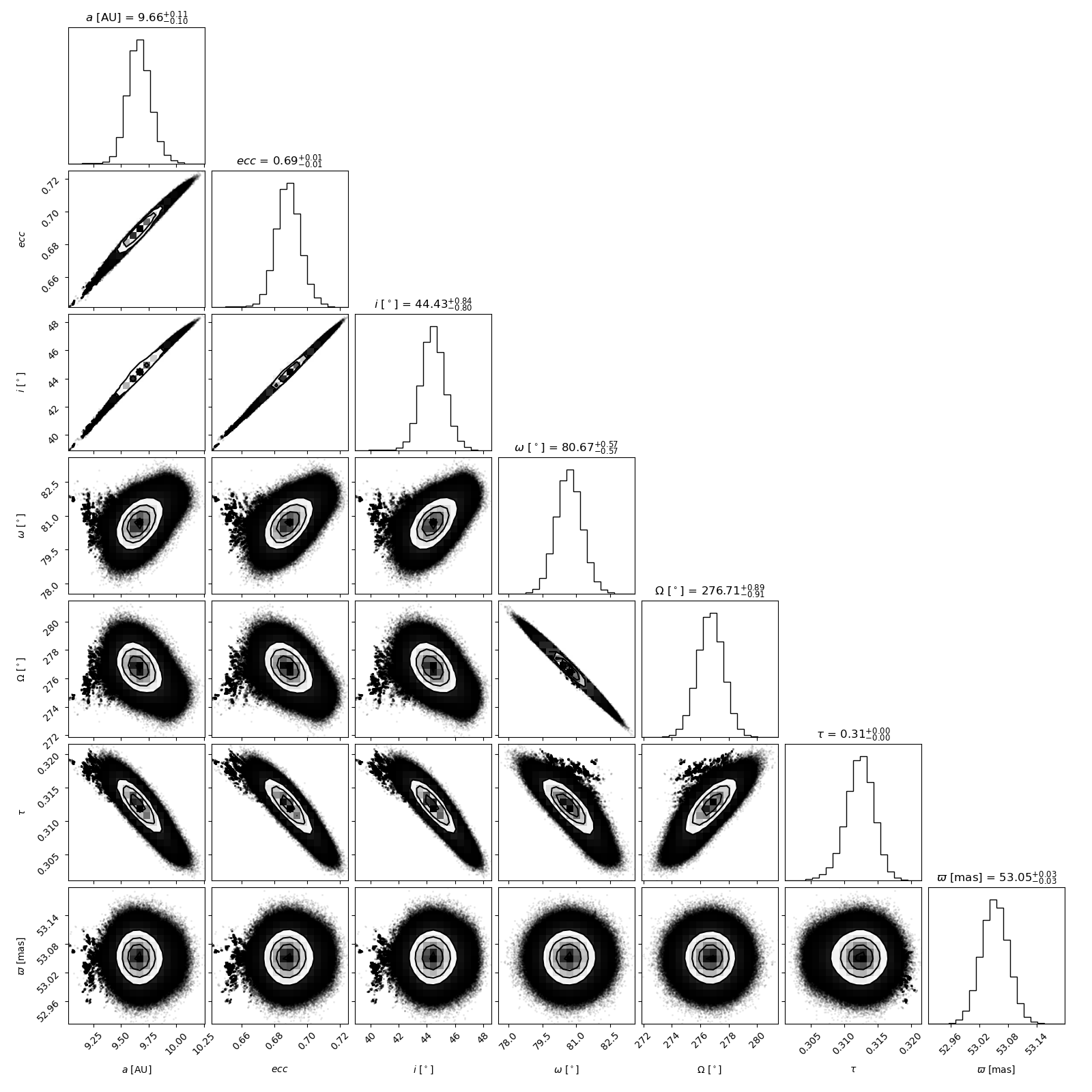}
        \caption{Corner plot for HD 4747 B. The eccentricity posterior yields $e = 0.69^{+0.01}_{-0.01}$ and the semi-major axis distribution peaks at $a = 9.66^{+0.11}_{-0.11}\text{ AU}$.}
        \label{fig:hd4747_corner}
    \end{minipage}
    
    \vfill

    \begin{minipage}{\textwidth}
        \centering
        \includegraphics[width=0.75\linewidth,height=0.42\textheight,keepaspectratio]{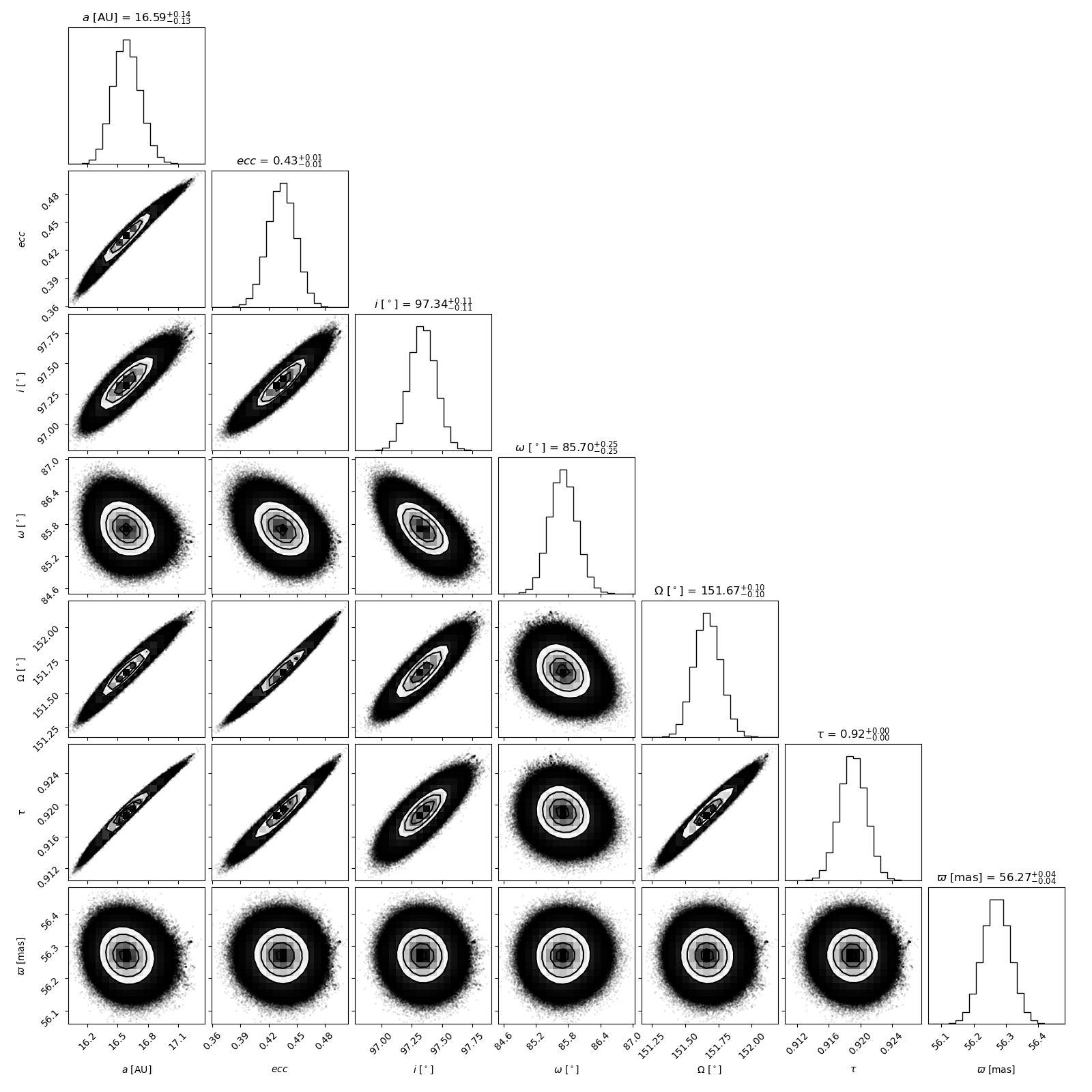}
        \caption{Corner plot for HR 7672 B. The eccentricity posterior yields $e = 0.43^{+0.01}_{-0.01}$ and the semi-major axis distribution peaks at $a = 16.59^{+0.14}_{-0.14}\text{ AU}$.}
        \label{fig:hr7672_corner}
    \end{minipage}
\end{figure*}

\begin{figure*}[p]
    \centering
    \begin{minipage}{\textwidth}
        \centering
        \includegraphics[width=0.75\linewidth,height=0.42\textheight,keepaspectratio]{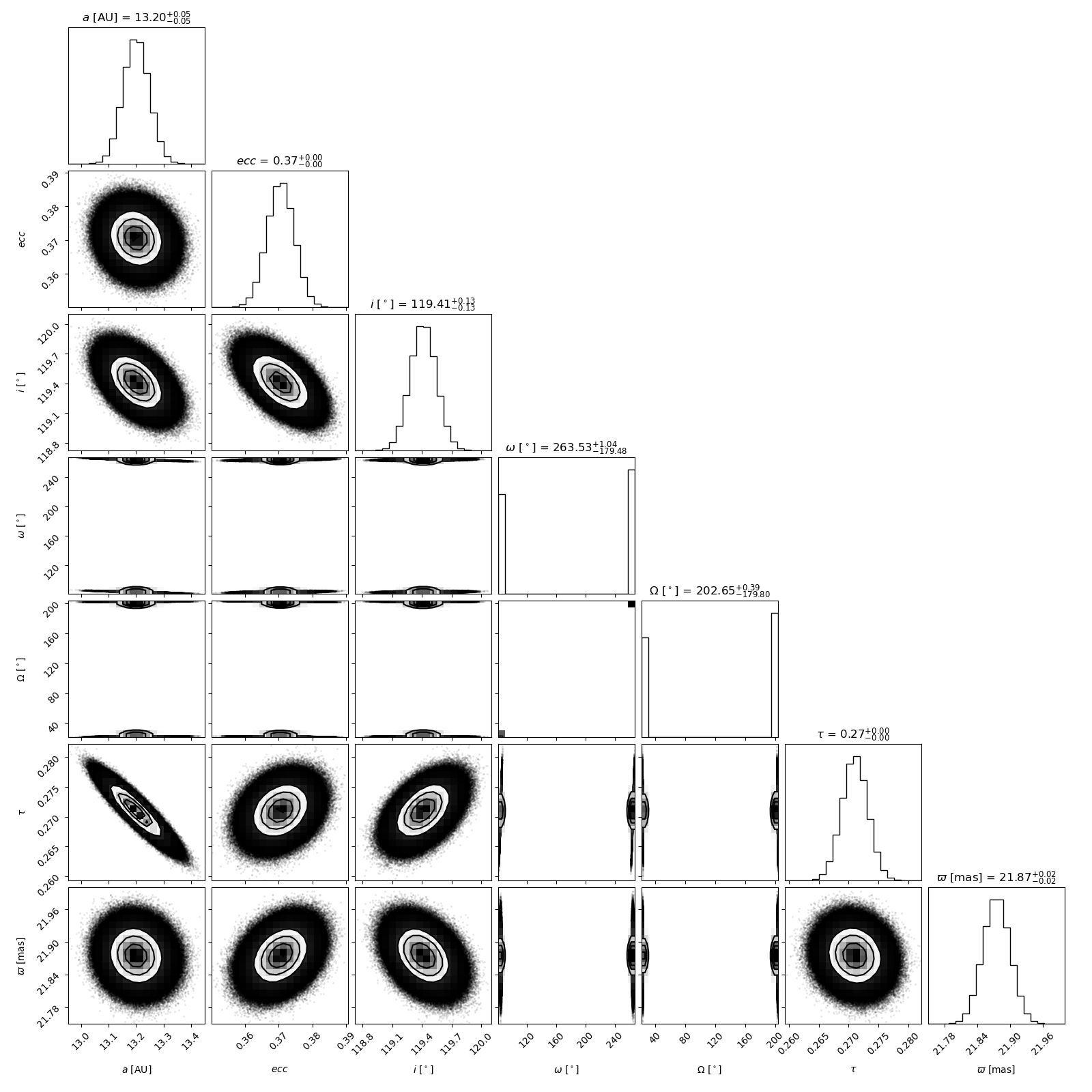}
        \caption{Corner plot for HD 984 B. The eccentricity posterior yields $e = 0.370^{+0.001}_{-0.001}$ and the semi-major axis distribution peaks at $a = 13.20^{+0.05}_{-0.05}\text{ AU}$.}
        \label{fig:hd984_corner}
    \end{minipage}
    
    \vfill

    \begin{minipage}{\textwidth}
        \centering
        \includegraphics[width=0.75\linewidth,height=0.42\textheight,keepaspectratio]{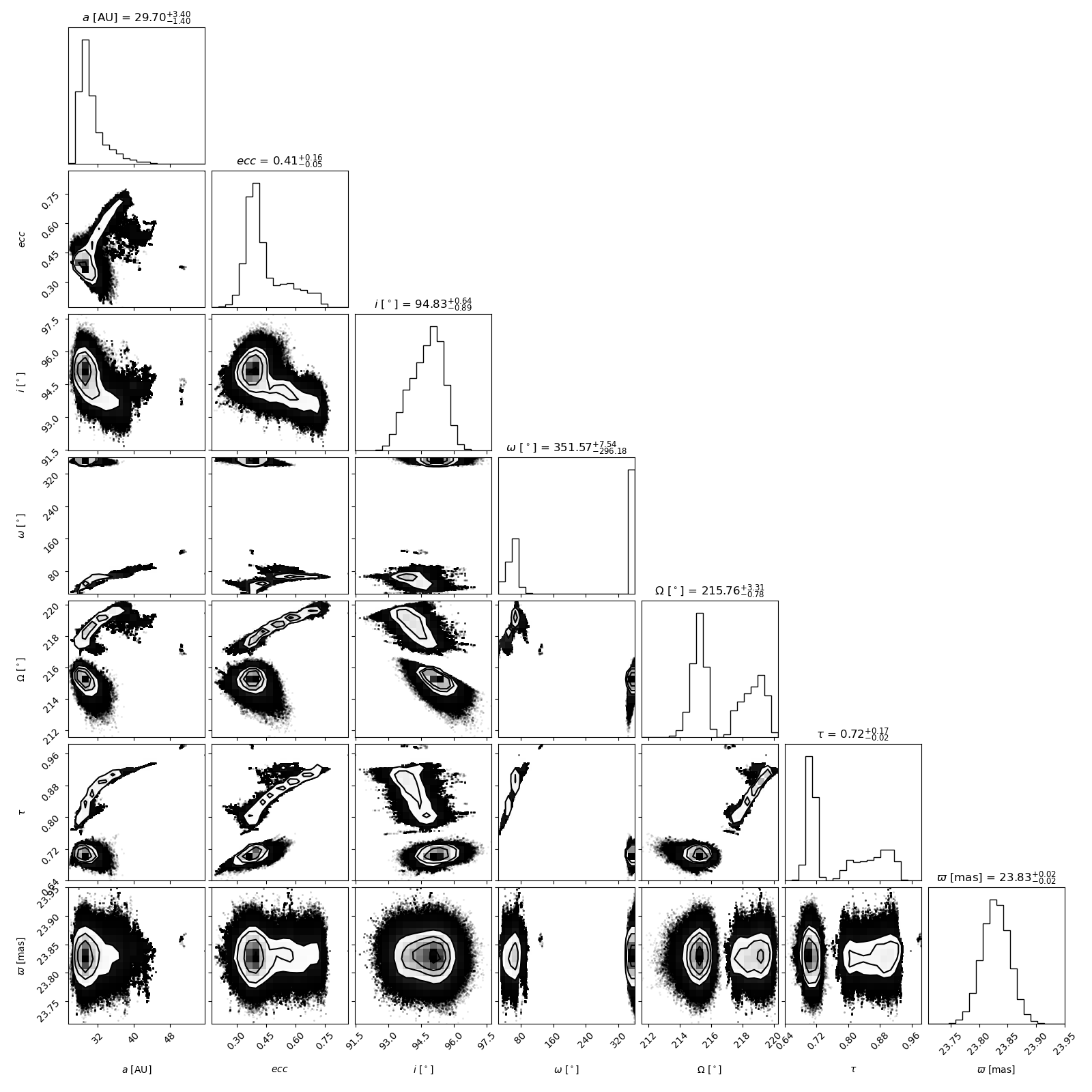}
        \caption{Corner plot for HD 4113 C. The eccentricity posterior yields $e = 0.41^{+0.16}_{-0.05}$ and the semi-major axis distribution peaks at $a = 29.7^{+3.4}_{-1.4}\text{ AU}$.}
        \label{fig:hd4113_corner}
    \end{minipage}
\end{figure*}

\begin{figure*}[p]
    \centering
    \begin{minipage}{\textwidth}
        \centering
        \includegraphics[width=0.75\linewidth,height=0.42\textheight,keepaspectratio]{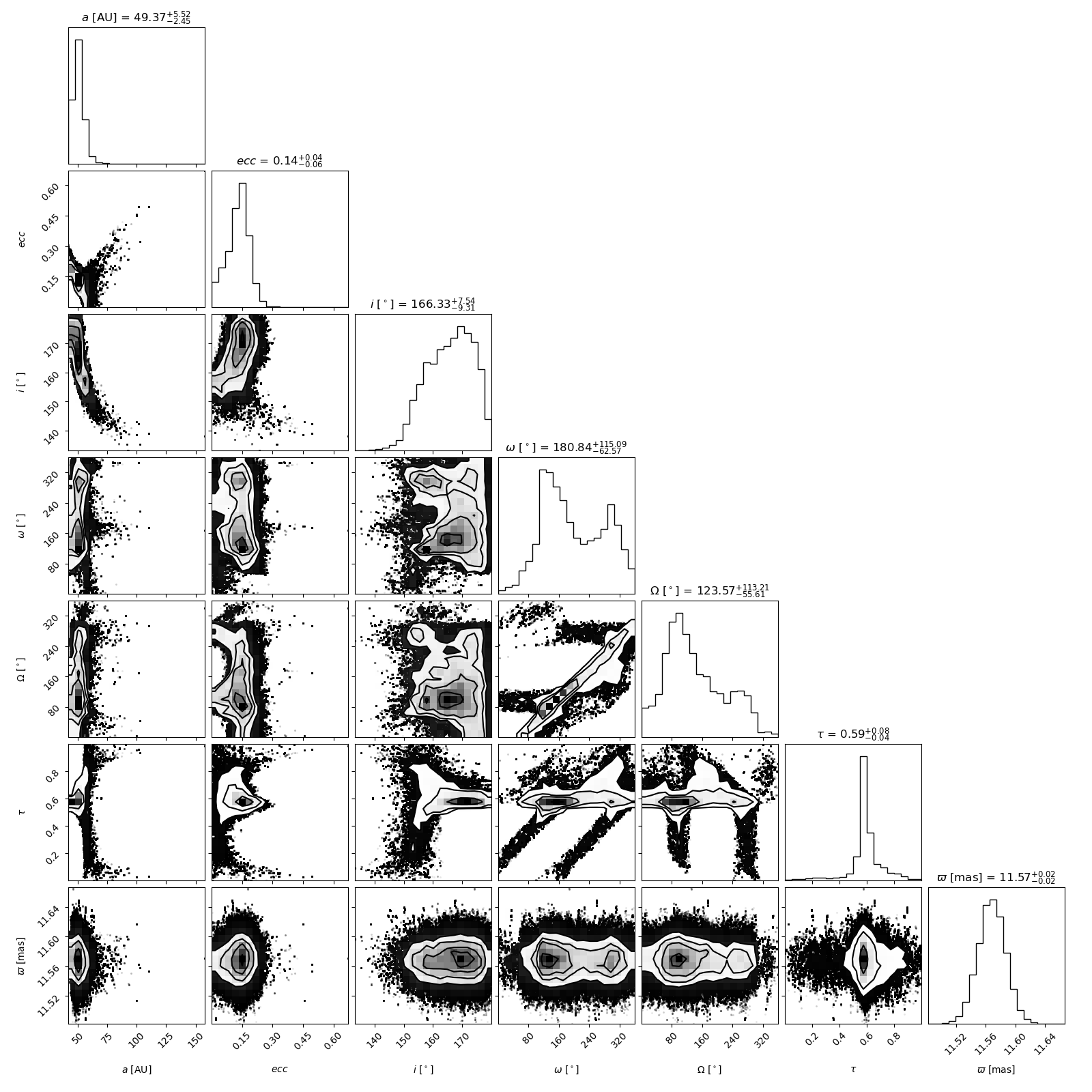}
        \caption{Corner plot for HD 95086 b. The eccentricity posterior yields $e = 0.14^{+0.04}_{-0.06}$ and the semi-major axis distribution peaks at $a = 49.4^{+5.5}_{-2.5}\text{ AU}$.}
        \label{fig:hd95086_corner}
    \end{minipage}
    
    \vfill

    \begin{minipage}{\textwidth}
        \centering
        \includegraphics[width=0.75\linewidth,height=0.42\textheight,keepaspectratio]{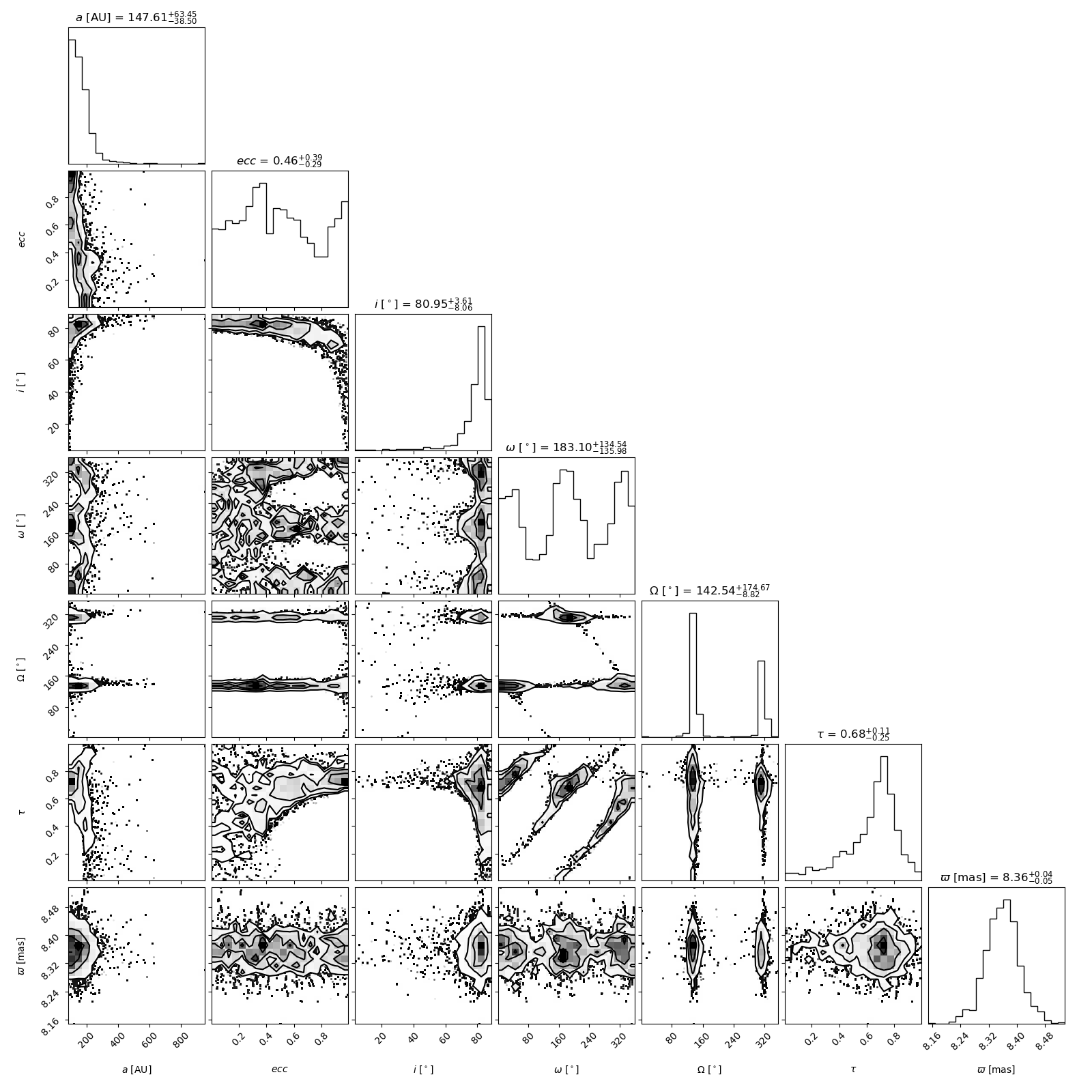}
        \caption{Corner plot for HIP 64892 b. The eccentricity posterior yields $e = 0.46^{+0.39}_{-0.29}$ and the semi-major axis distribution peaks at $a = 148^{+63}_{-39}\text{ AU}$.}
        \label{fig:hip64892_corner}
    \end{minipage}
\end{figure*}

\begin{figure*}[p]
    \centering
    \begin{minipage}{\textwidth}
        \centering
        \includegraphics[width=0.75\linewidth,height=0.42\textheight,keepaspectratio]{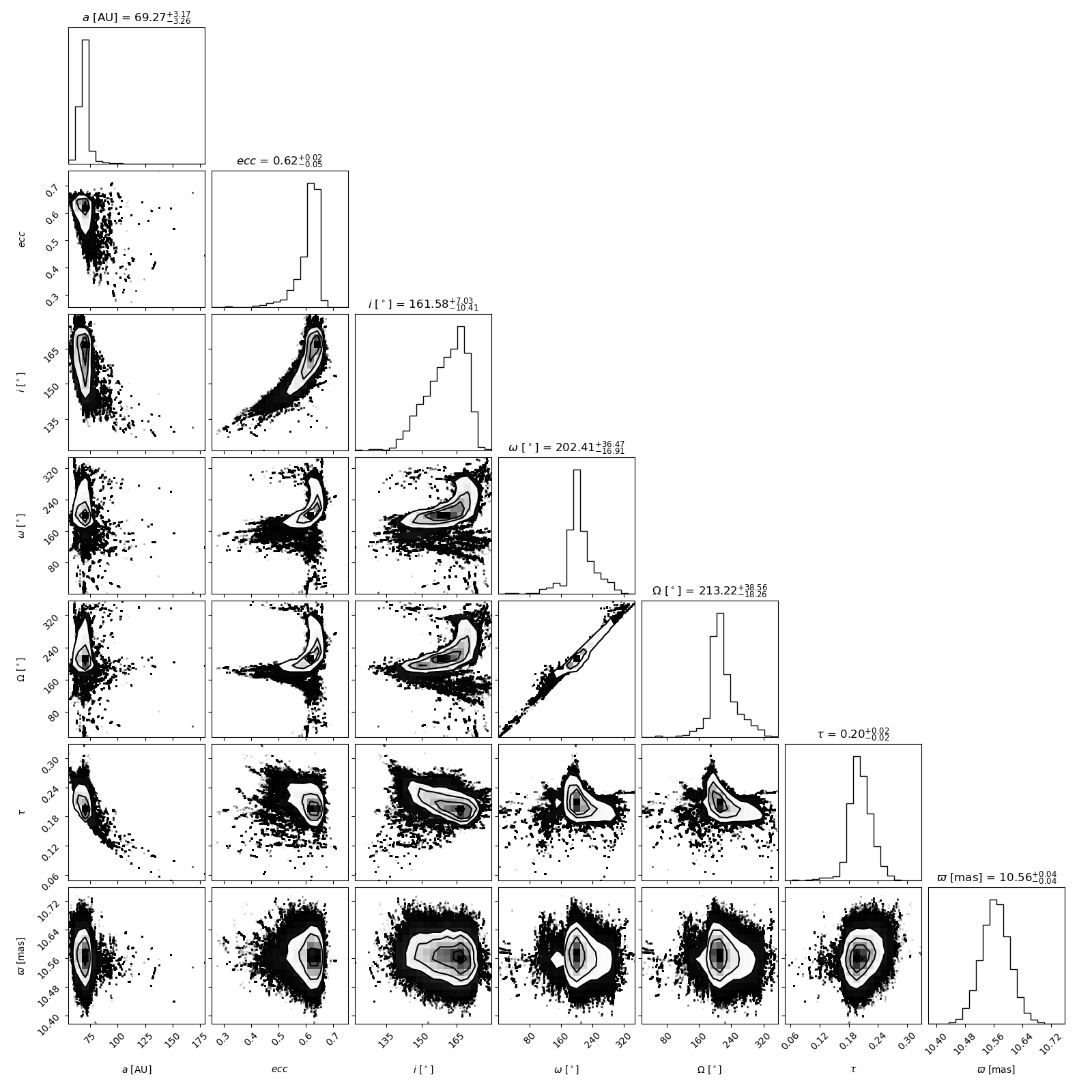}
        \caption{Corner plot for HR 3549 B. The eccentricity posterior yields $e = 0.62^{+0.02}_{-0.05}$ and the semi-major axis distribution peaks at $a = 69.3^{+3.2}_{-3.3}\text{ AU}$.}
        \label{fig:hr3549_corner}
    \end{minipage}
    
    \vfill

    \begin{minipage}{\textwidth}
        \centering
        \includegraphics[width=0.75\linewidth,height=0.42\textheight,keepaspectratio]{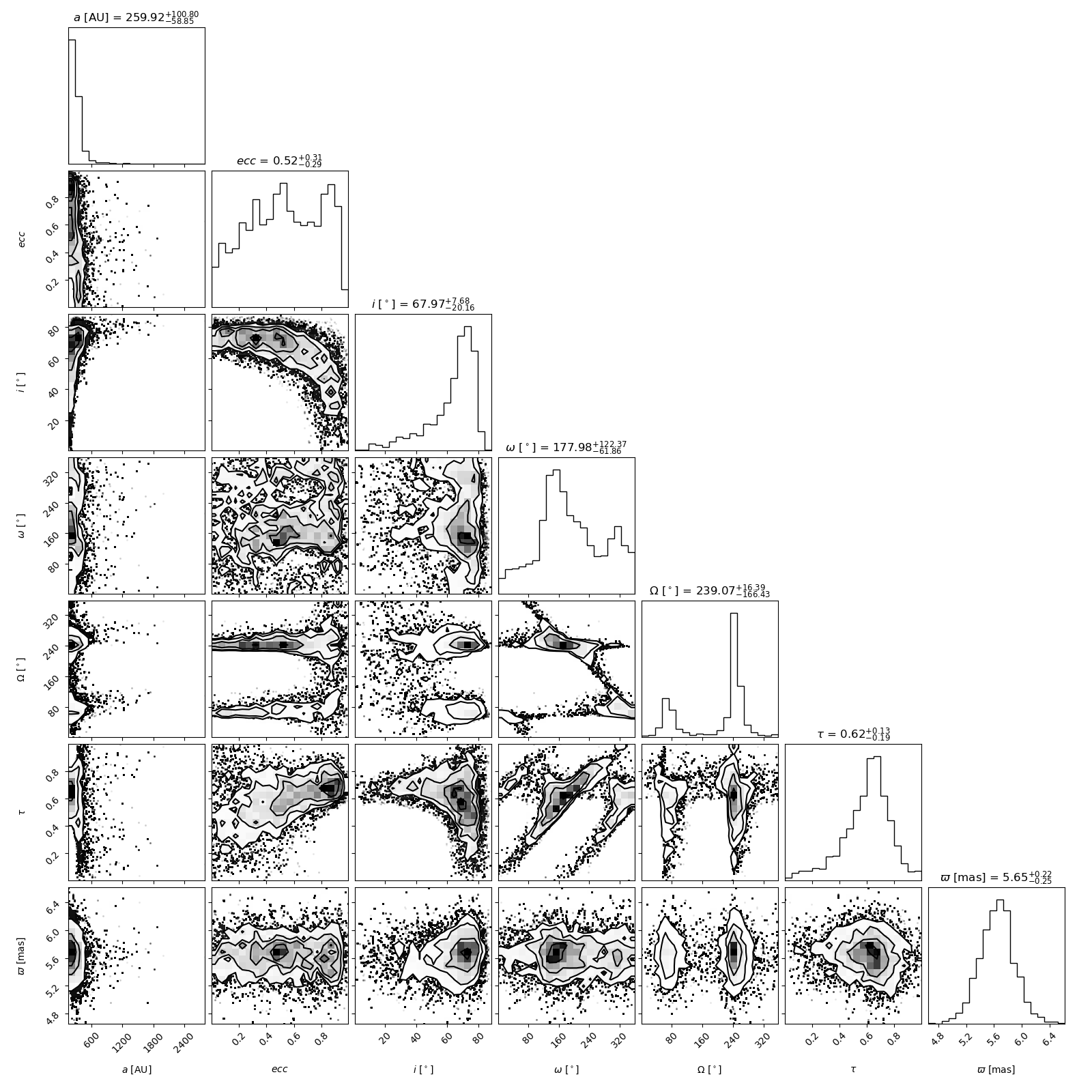}
        \caption{Corner plot for $\mu^2$ Sco b. The eccentricity posterior yields $e = 0.52^{+0.31}_{-0.29}$ and the semi-major axis distribution peaks at $a = 260^{+101}_{-59}\text{ AU}$.}
        \label{fig:mu2_corner}
    \end{minipage}
\end{figure*}

\begin{figure*}[p]
    \centering
    \begin{minipage}{\textwidth}
        \centering
        \includegraphics[width=0.75\linewidth,height=0.3\textheight,keepaspectratio]{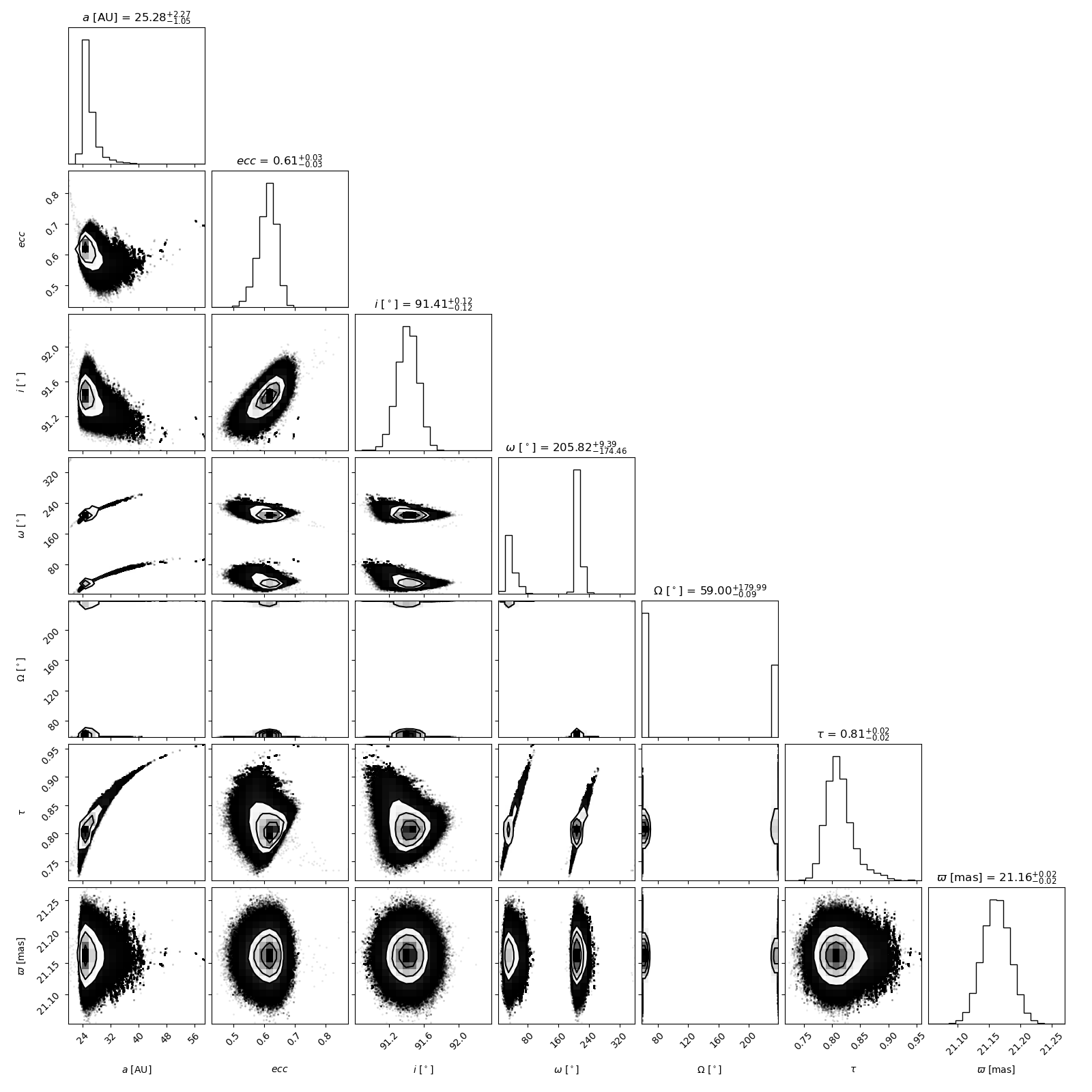}
        \caption{Corner plot for PZ Tel B. The eccentricity posterior yields $e = 0.61^{+0.03}_{-0.03}$ and the semi-major axis distribution peaks at $a = 25.3^{+2.3}_{-1.1}\text{ AU}$.}
        \label{fig:pztel_corner}
    \end{minipage}
    
    \vfill

    \begin{minipage}{\textwidth}
        \centering
        \includegraphics[width=0.75\linewidth,height=0.3\textheight,keepaspectratio]{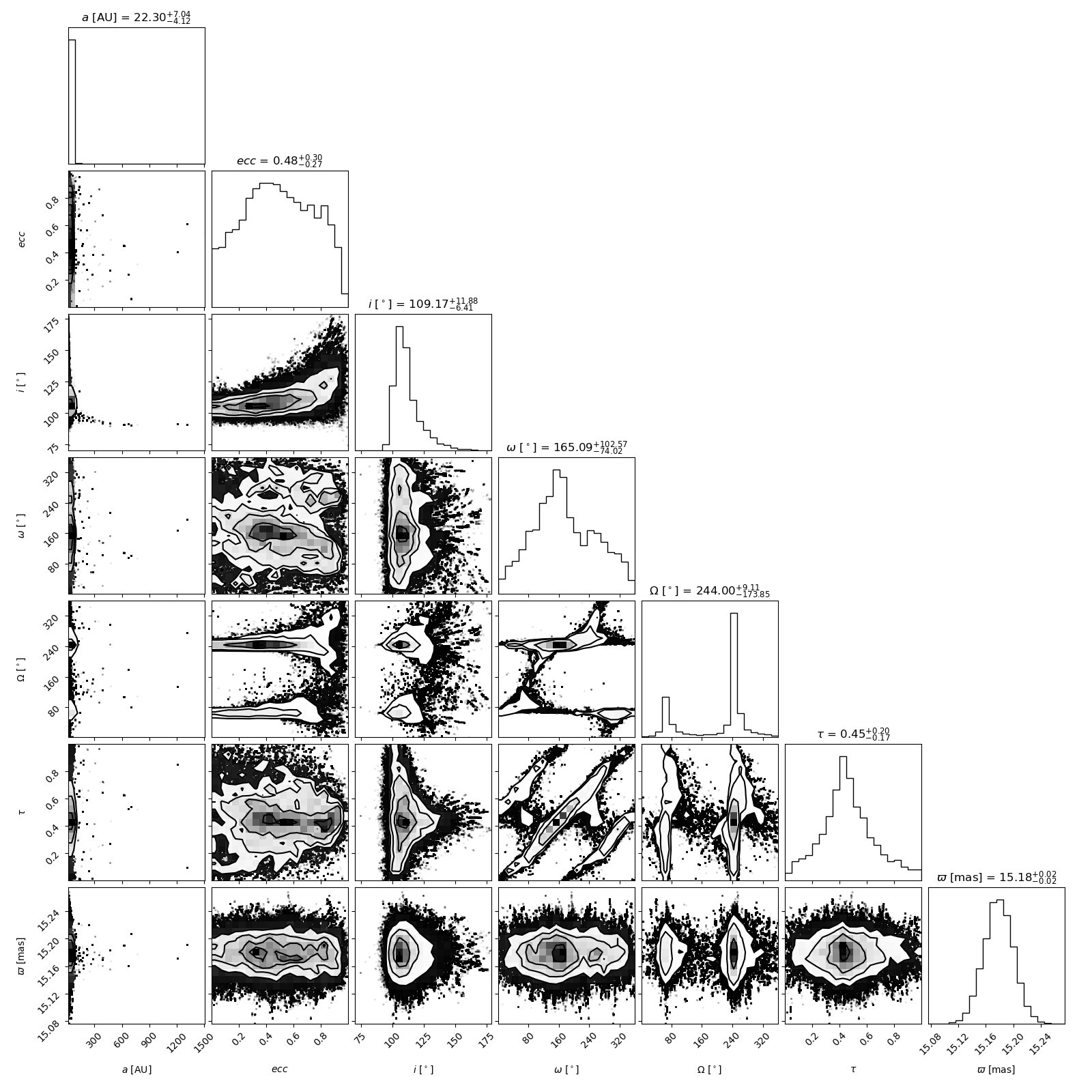}
        \caption{Corner plot for HIP 39017 B. The eccentricity posterior yields $e = 0.48^{+0.30}_{-0.27}$ and the semi-major axis distribution peaks at $a = 22.3^{+7.0}_{-4.1}\text{ AU}$.}
        \label{fig:hip39017_corner}
    \end{minipage}

    \vfill

    \begin{minipage}{\textwidth}
        \centering
        \includegraphics[width=0.75\linewidth,height=0.3\textheight,keepaspectratio]{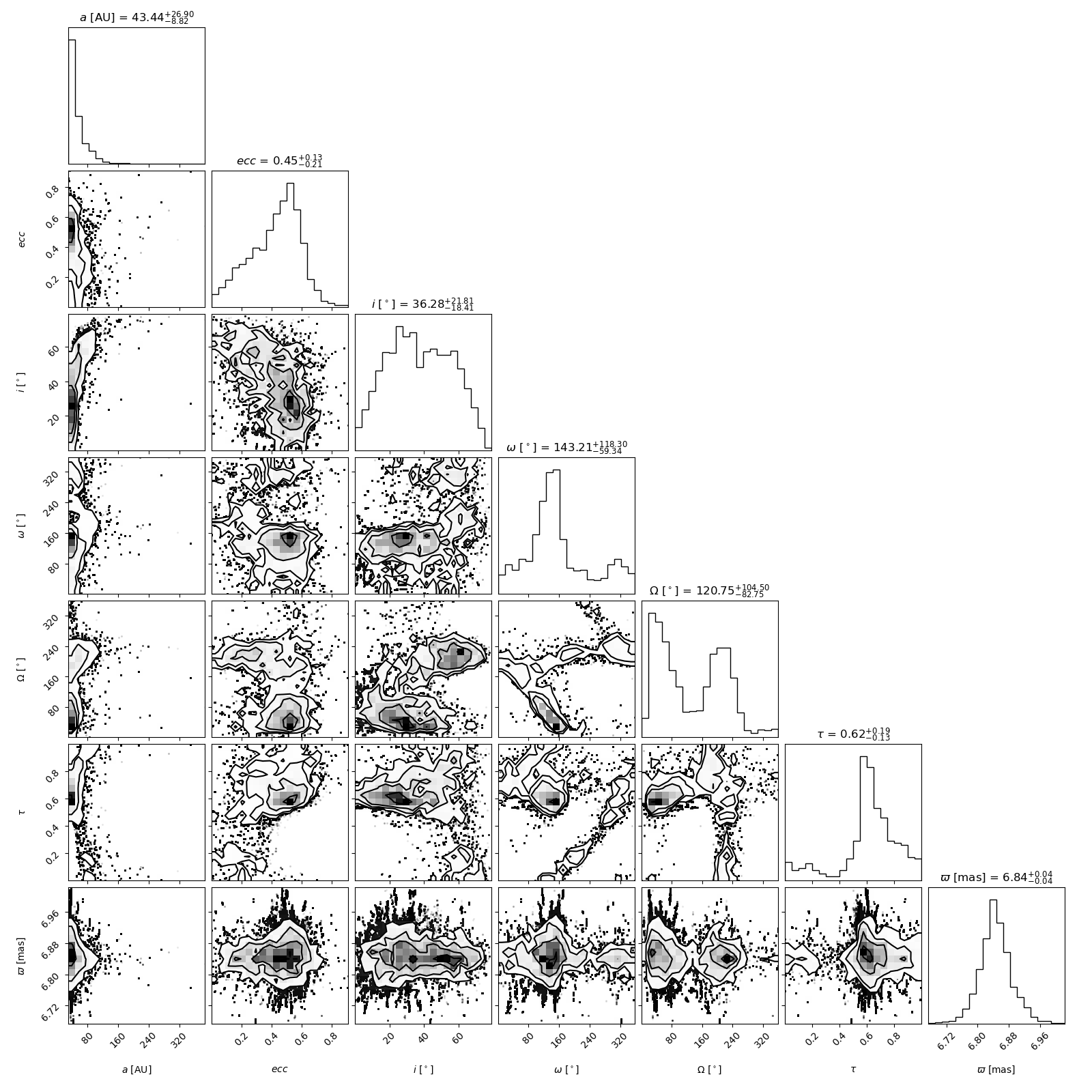}
        \caption{Corner plot for HIP 81208 B. The eccentricity posterior yields $e = 0.45^{+0.13}_{-0.21}$ and the semi-major axis distribution peaks at $a = 43^{+27}_{-9}\text{ AU}$.}
        \label{fig:hip81208_corner}
    \end{minipage}
\end{figure*}

This appendix contains the full corner plots illustrating the posterior distributions for our 13 updated orbital models, specifically: CD$-$35 2722 B (Figure~\ref{fig:cd35b_corner}), HD 1160 B (Figure~\ref{fig:hd1160_corner}), HD 4747 B (Figure~\ref{fig:hd4747_corner}), HR 7672 B (Figure~\ref{fig:hr7672_corner}), HD 984 B (Figure~\ref{fig:hd984_corner}), HD 4113 C (Figure~\ref{fig:hd4113_corner}), HD 95086 b (Figure~\ref{fig:hd95086_corner}), HIP 64892 b (Figure~\ref{fig:hip64892_corner}), HR 3549 B (Figure~\ref{fig:hr3549_corner}), $\mu^2$ Sco b (Figure~\ref{fig:mu2_corner}), PZ Tel B (Figure~\ref{fig:pztel_corner}), HIP 39017 B (Figure~\ref{fig:hip39017_corner}), and HIP 81208 B (Figure~\ref{fig:hip81208_corner}).
\noindent
\begin{minipage}{\textwidth}
    \centering
    \includegraphics[width=0.75\linewidth,height=0.38\textheight,keepaspectratio]{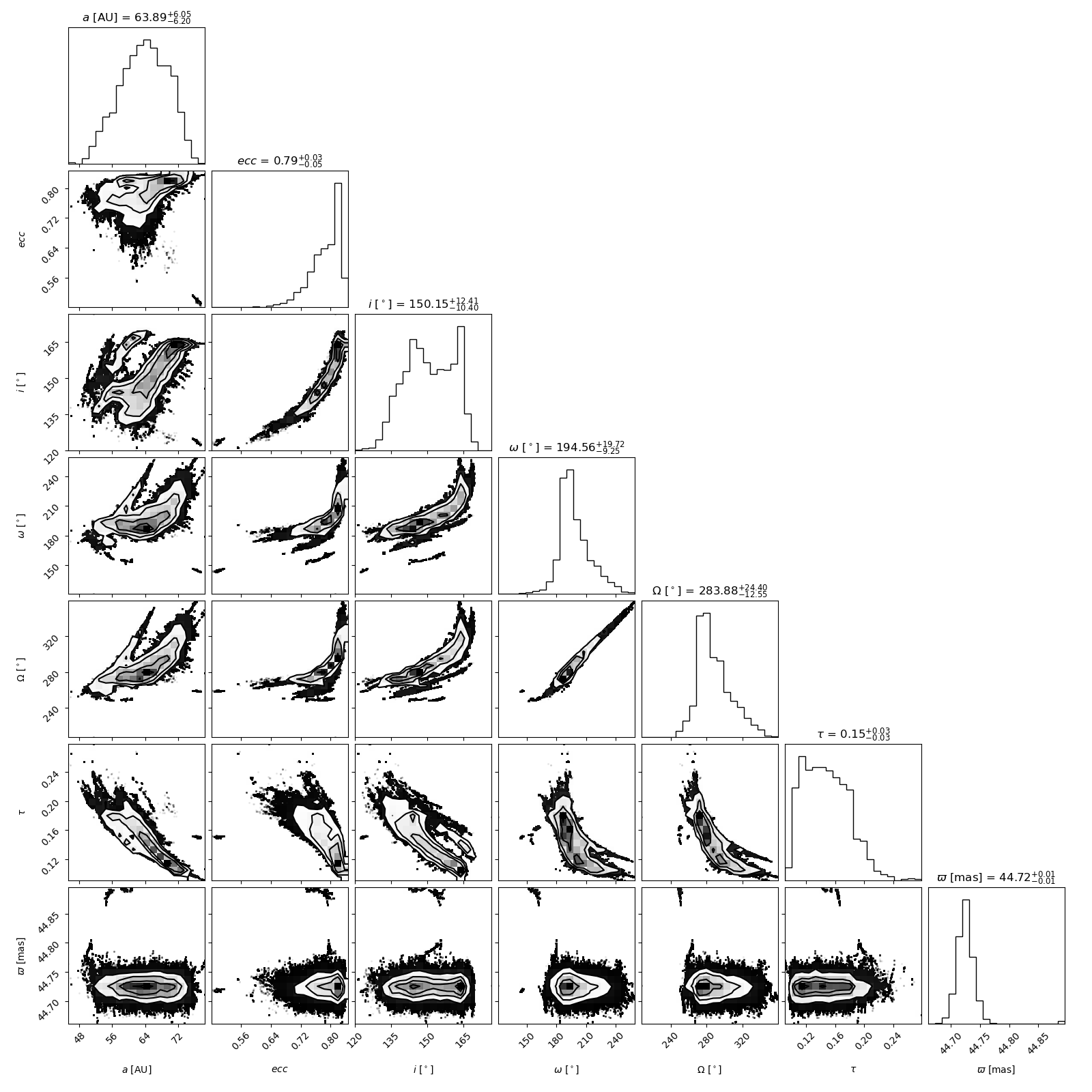}
    \captionof{figure}{Corner plot for CD$-$35 2722 B. The eccentricity posterior yields $e = 0.79^{+0.05}_{-0.05}$ and the semi-major axis distribution peaks at $a = 63.9^{+6.2}_{-6.2}\text{ AU}$.}
    \label{fig:cd35b_corner}
\end{minipage}

\begin{minipage}{\textwidth}
    \centering
    \includegraphics[width=0.75\linewidth,height=0.38\textheight,keepaspectratio]{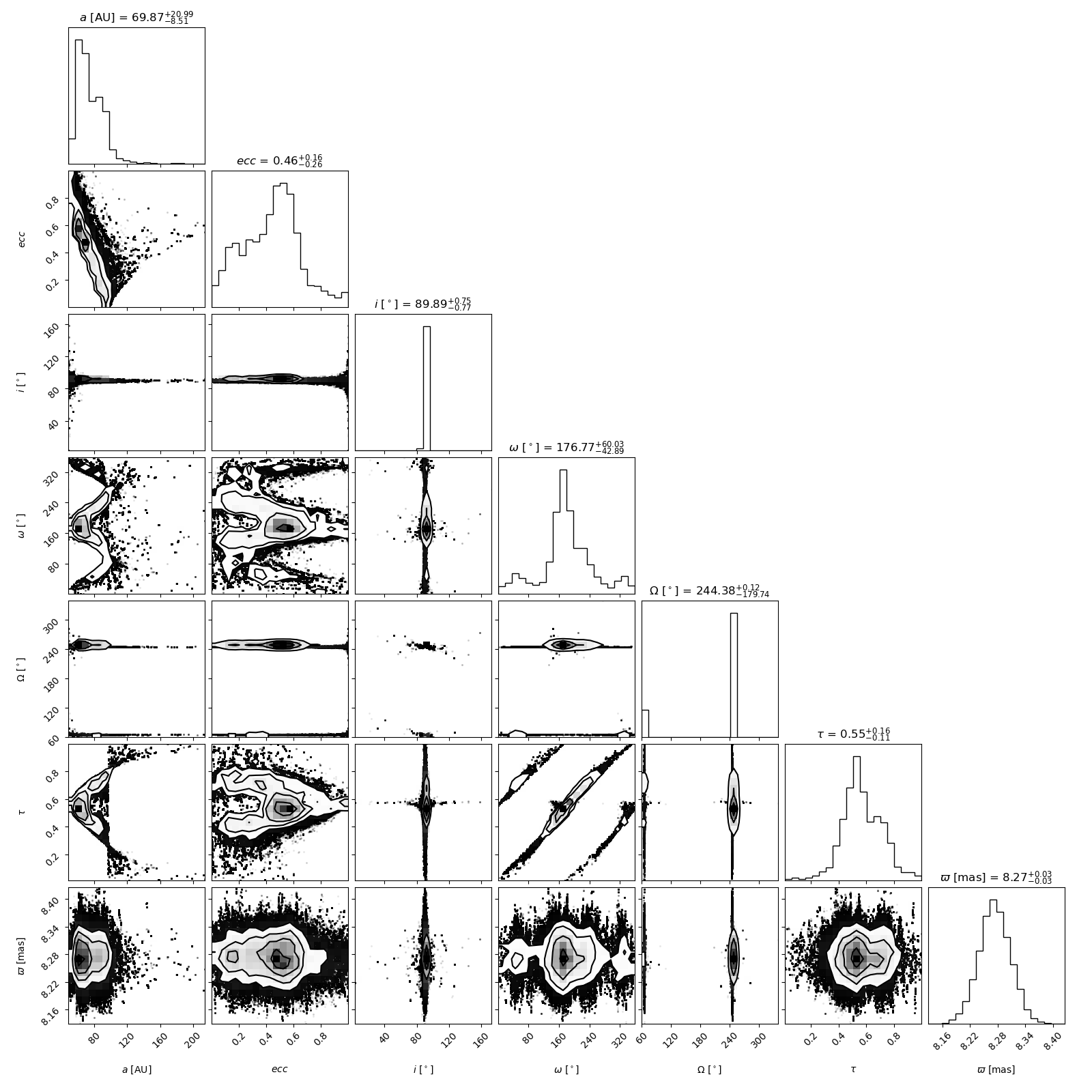}
    \captionof{figure}{Corner plot for HD 1160 B. The eccentricity posterior yields $e = 0.46^{+0.16}_{-0.26}$ and the semi-major axis distribution peaks at $a = 70^{+21}_{-9}\text{ AU}$.}
    \label{fig:hd1160_corner}
\end{minipage}
\clearpage

\clearpage

\clearpage

\clearpage

\clearpage

\clearpage

\section{Stellar Obliquities}
\label{appendix:obliquities_appendix}

\begin{figure*}[p]
    \centering
    \begin{minipage}{0.48\textwidth}
        \centering
        \includegraphics[width=\linewidth,height=0.19\textheight,keepaspectratio]{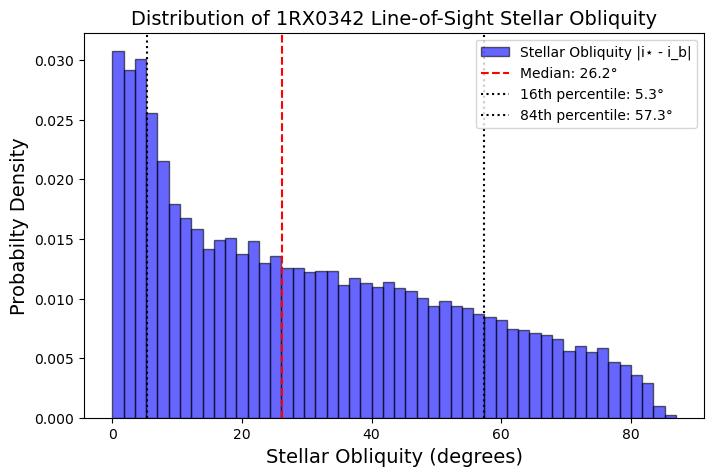}
        \caption{Line-of-sight stellar obliquity for 1RXS~J034231.8+121622~B.}
        \label{fig:obliq_1rxs}
    \end{minipage}
    \hfill
    \begin{minipage}{0.48\textwidth}
        \centering
        \includegraphics[width=\linewidth,height=0.19\textheight,keepaspectratio]{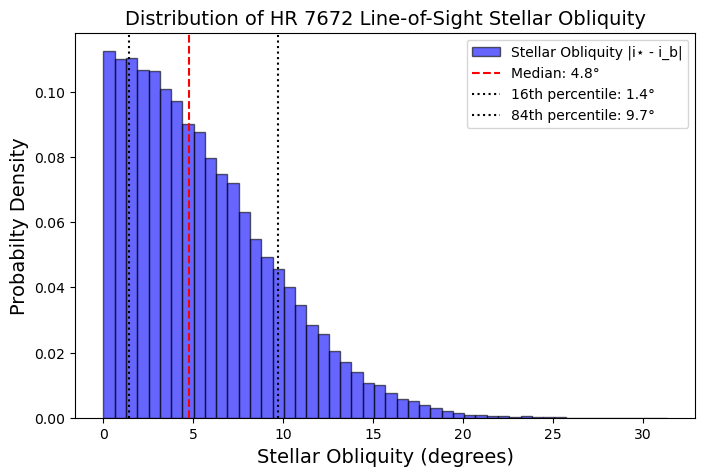}
        \caption{Line-of-sight stellar obliquity for HR~7672~B.}
        \label{fig:obliq_hd7672}
    \end{minipage}

    \vspace{0.8em}
    
    \begin{minipage}{0.48\textwidth}
        \centering
        \includegraphics[width=\linewidth,height=0.19\textheight,keepaspectratio]{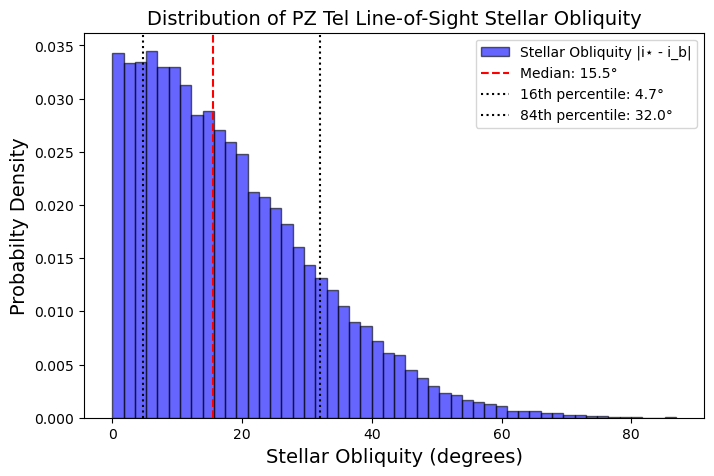}
        \caption{Line-of-sight stellar obliquity for PZ~Tel~B.}
        \label{fig:obliq_pztelb}
    \end{minipage}
    \hfill
    \begin{minipage}{0.48\textwidth}
        \centering
        \includegraphics[width=\linewidth,height=0.19\textheight,keepaspectratio]{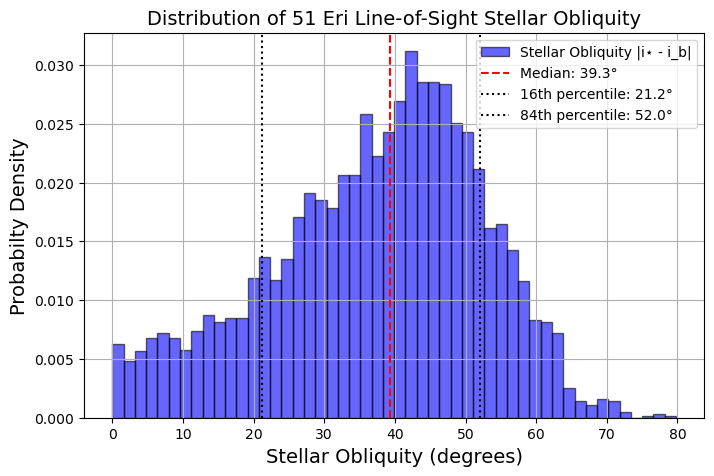}
        \caption{Line-of-sight stellar obliquity for 51~Eri~b.}
        \label{fig:obliq_51erib}
    \end{minipage}

    \vspace{0.8em}

    \begin{minipage}{0.48\textwidth}
        \centering
        \includegraphics[width=\linewidth,height=0.19\textheight,keepaspectratio]{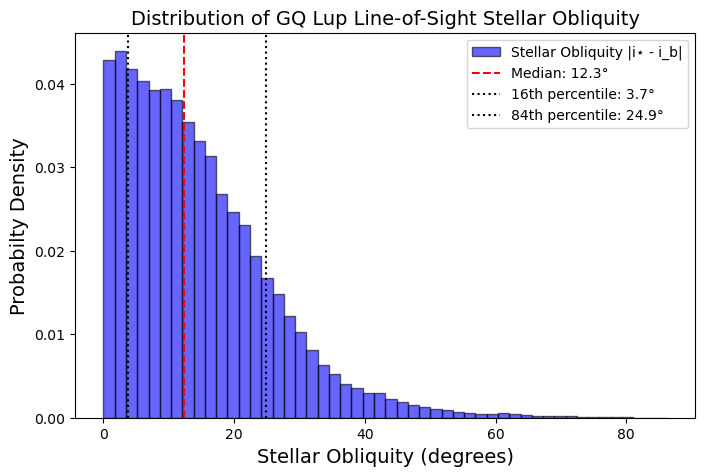}
        \caption{Line-of-sight stellar obliquity for GQ~Lup~B.}
        \label{fig:obliq_gqlup}
    \end{minipage}
    \hfill
    \begin{minipage}{0.48\textwidth}
        \centering
        \includegraphics[width=\linewidth,height=0.19\textheight,keepaspectratio]{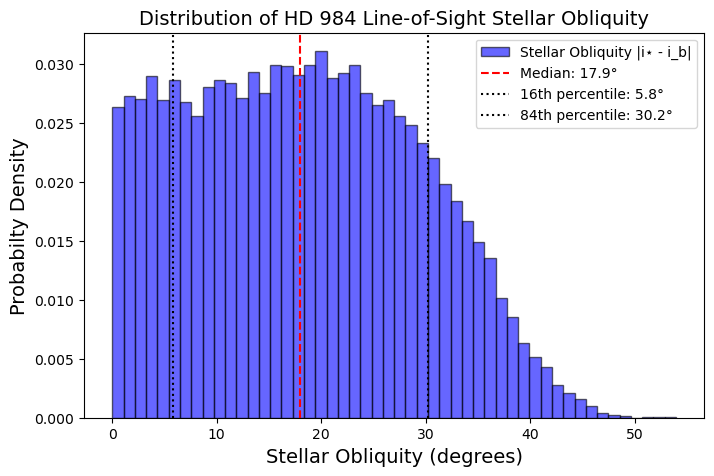}
        \caption{Line-of-sight stellar obliquity for HD~984~B.}
        \label{fig:obliq_hd984}
    \end{minipage}

    \vspace{0.8em}

    \begin{minipage}{0.48\textwidth}
        \centering
        \includegraphics[width=\linewidth,height=0.19\textheight,keepaspectratio]{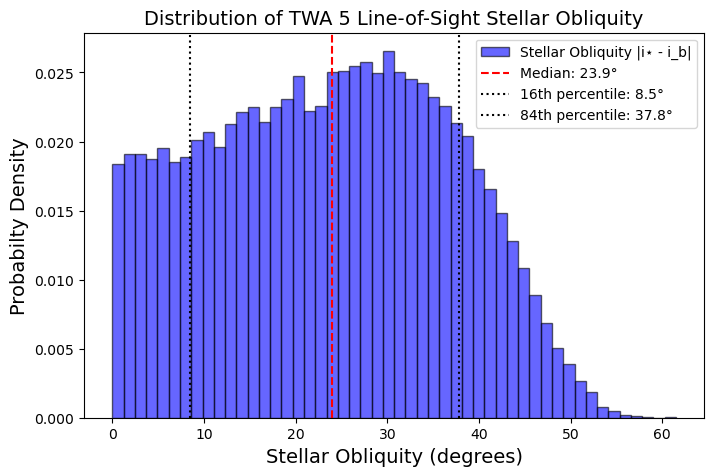}
        \caption{Line-of-sight stellar obliquity for TWA~5~B.}
        \label{fig:obliq_twa5}
    \end{minipage}
    \hfill
    \begin{minipage}{0.48\textwidth}
        \centering
        \includegraphics[width=\linewidth,height=0.19\textheight,keepaspectratio]{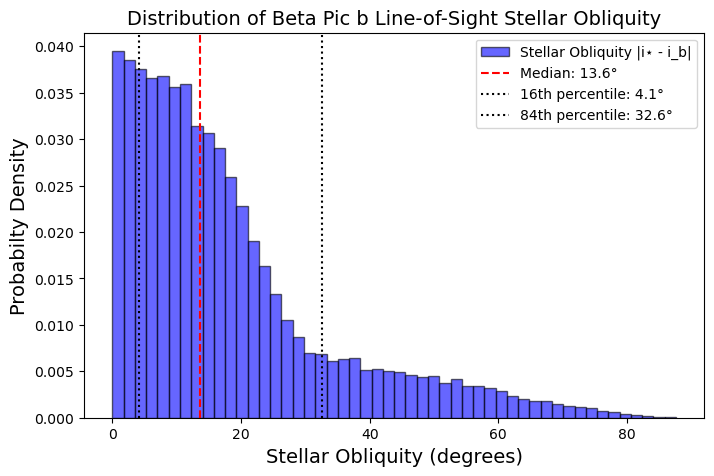}
        \caption{Line-of-sight stellar obliquity for $\beta$~Pic~b.}
        \label{fig:obliq_betapicb}
    \end{minipage}
\end{figure*}

\begin{figure*}[p]
    \centering
    \begin{minipage}{0.48\textwidth}
        \centering
        \includegraphics[width=\linewidth,height=0.19\textheight,keepaspectratio]{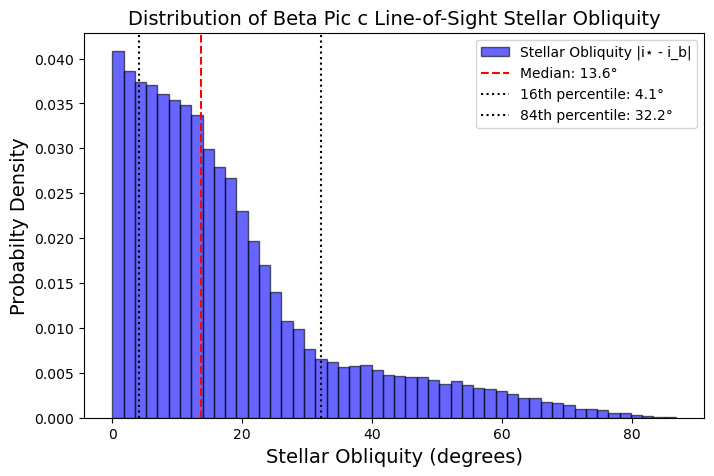}
        \caption{Line-of-sight stellar obliquity for $\beta$~Pic~c.}
        \label{fig:obliq_betapicc}
    \end{minipage}
    \hfill
    \begin{minipage}{0.48\textwidth}
        \centering
        \includegraphics[width=\linewidth,height=0.19\textheight,keepaspectratio]{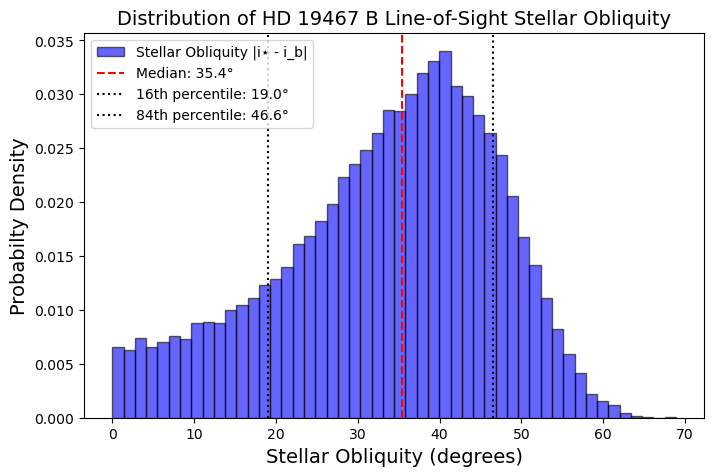}
        \caption{Line-of-sight stellar obliquity for HD~19467~B.}
        \label{fig:obliq_hd19467}
    \end{minipage}

    \vspace{0.8em}
    
    \begin{minipage}{0.48\textwidth}
        \centering
        \includegraphics[width=\linewidth,height=0.19\textheight,keepaspectratio]{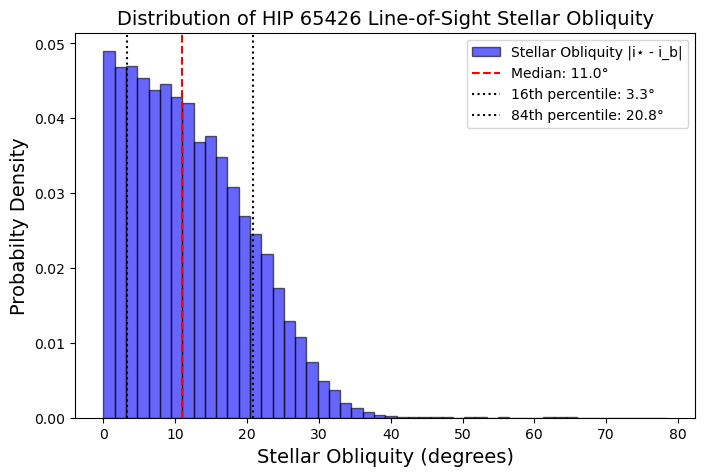}
        \caption{Line-of-sight stellar obliquity for HIP~65426~b.}
        \label{fig:obliq_hip65426}
    \end{minipage}
    \hfill
    \begin{minipage}{0.48\textwidth}
        \centering
        \includegraphics[width=\linewidth,height=0.19\textheight,keepaspectratio]{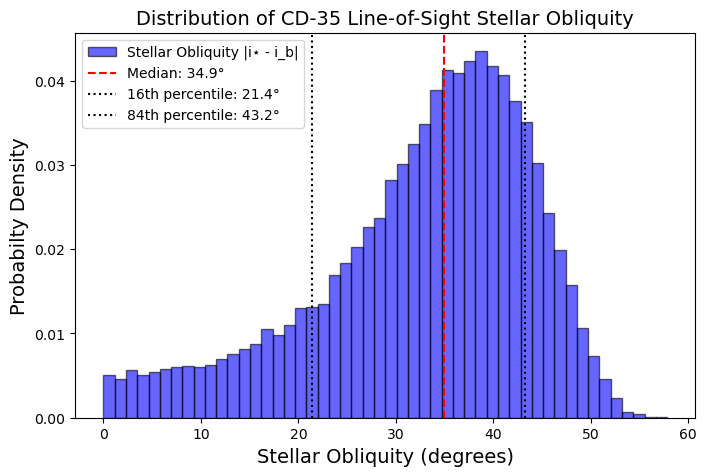}
        \caption{Line-of-sight stellar obliquity for CD$-$35~2722~B.}
        \label{fig:obliq_cd35}
    \end{minipage}

    \vspace{0.8em}

    \begin{minipage}{0.48\textwidth}
        \centering
        \includegraphics[width=\linewidth,height=0.19\textheight,keepaspectratio]{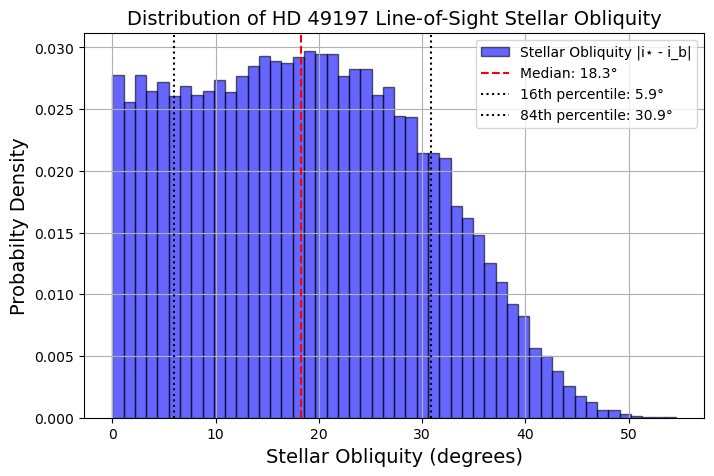}
        \caption{Line-of-sight stellar obliquity for HD~49197~B.}
        \label{fig:obliq_hd49197}
    \end{minipage}
    \hfill
    \begin{minipage}{0.48\textwidth}
        \centering
        \includegraphics[width=\linewidth,height=0.19\textheight,keepaspectratio]{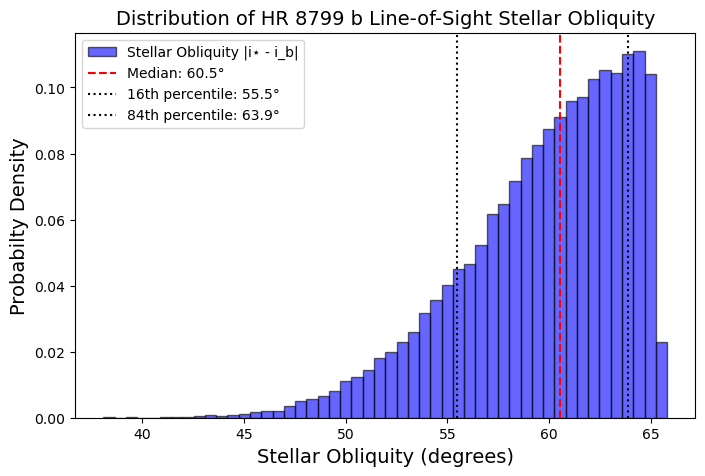}
        \caption{Line-of-sight stellar obliquity for HR~8799~b.}
        \label{fig:obliq_hr8799b}
    \end{minipage}

    \vspace{0.8em}

    \begin{minipage}{0.48\textwidth}
        \centering
        \includegraphics[width=\linewidth,height=0.19\textheight,keepaspectratio]{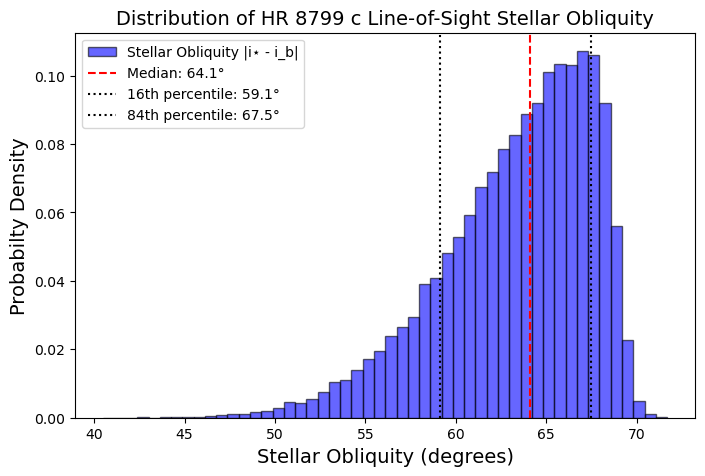}
        \caption{Line-of-sight stellar obliquity for HR~8799~c.}
        \label{fig:obliq_hr8799c}
    \end{minipage}
    \hfill
    \begin{minipage}{0.48\textwidth}
        \centering
        \includegraphics[width=\linewidth,height=0.19\textheight,keepaspectratio]{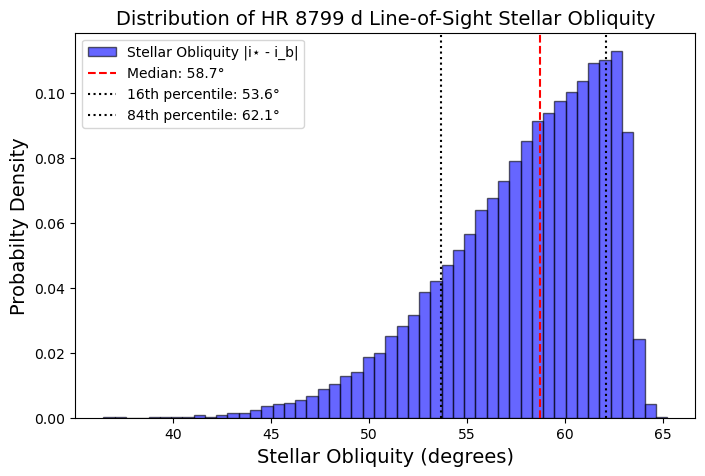}
        \caption{Line-of-sight stellar obliquity for HR~8799~d.}
        \label{fig:obliq_hr8799d}
    \end{minipage}
\end{figure*}

\begin{figure*}[p]
    \centering
    \begin{minipage}{0.48\textwidth}
        \centering
        \includegraphics[width=\linewidth,height=0.19\textheight,keepaspectratio]{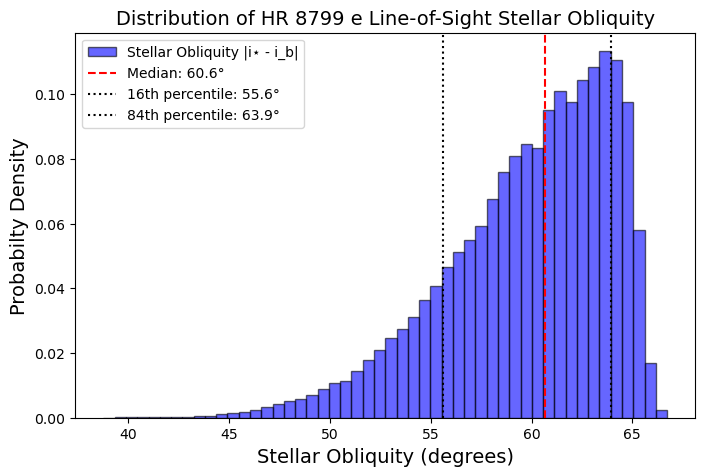}
        \caption{Line-of-sight stellar obliquity for HR~8799~e.}
        \label{fig:obliq_hr8799e}
    \end{minipage}
    \hfill
    \begin{minipage}{0.48\textwidth}
        \centering
        \includegraphics[width=\linewidth,height=0.19\textheight,keepaspectratio]{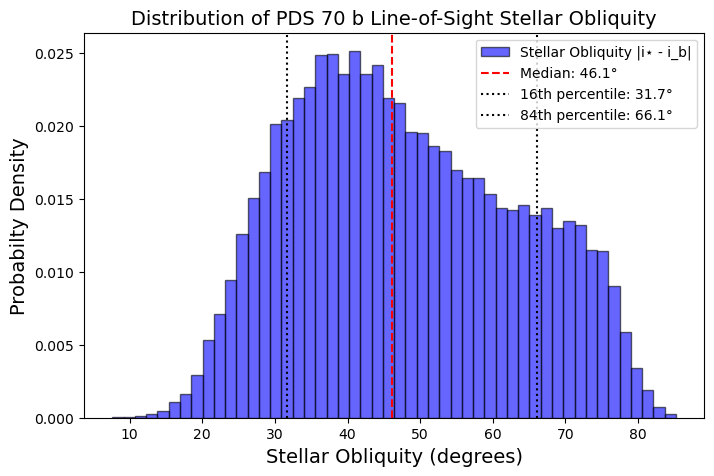}
        \caption{Line-of-sight stellar obliquity for PDS~70~b.}
        \label{fig:obliq_pds70b}
    \end{minipage}

    \vspace{0.8em}
    
    \begin{minipage}{0.48\textwidth}
        \centering
        \includegraphics[width=\linewidth,height=0.19\textheight,keepaspectratio]{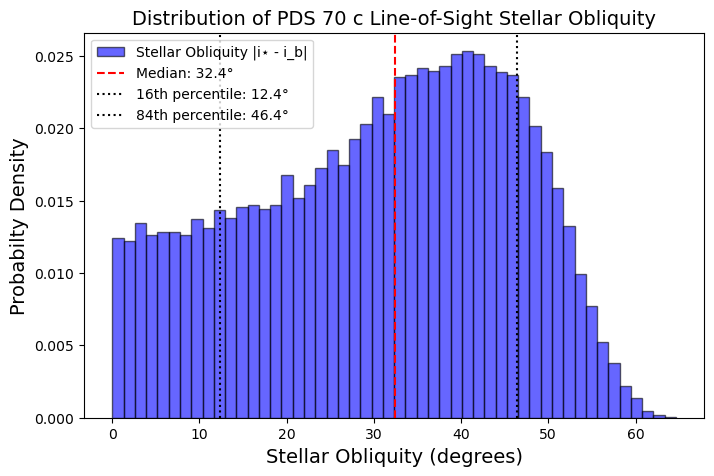}
        \caption{Line-of-sight stellar obliquity for PDS~70~c.}
        \label{fig:obliq_pds70c}
    \end{minipage}
    \hfill
    \begin{minipage}{0.48\textwidth}
        \centering
        \includegraphics[width=\linewidth,height=0.19\textheight,keepaspectratio]{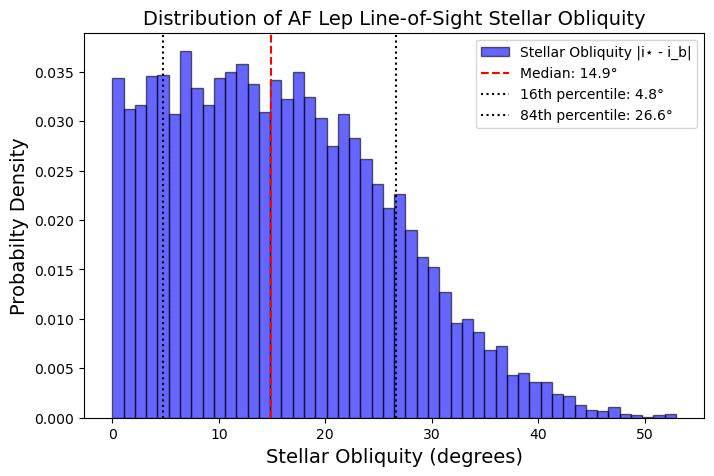}
        \caption{Line-of-sight stellar obliquity for AF~Lep~b.}
        \label{fig:obliq_aflep}
    \end{minipage}
\end{figure*}

This appendix presents the posterior probability distributions of the line-of-sight stellar obliquities, which are used to constrain the spin-orbit alignment of these systems, for all 20 analyzed companions (Figures~\ref{fig:obliq_1rxs}--\ref{fig:obliq_aflep}). For multi-planet systems ($\beta$ Pictoris, HR 8799, and PDS 70), independent posteriors are shown for each companion.

\clearpage

\clearpage

\clearpage

\section{All astrometry literature points}
\label{appendix:all_astrom}
This appendix presents the complete compilation of all historical and new astrometric measurements used for our orbital analyses. A truncated example of this dataset is provided in Table~\ref{tab:astrometry_sample}; the full, comprehensive list of all astrometry points is available in the online journal as a machine-readable table.
\begin{deluxetable*}{lccccccccccc}
\tablecaption{Astrometric Measurements for Directly Imaged Companions \label{tab:astrometry_sample}}
\tablehead{
\colhead{Name} & 
\colhead{Date} & 
\colhead{RA} & 
\colhead{$\sigma_{\mathrm{RA}}$} & 
\colhead{Dec} & 
\colhead{$\sigma_{\mathrm{Dec}}$} & 
\colhead{Sep} & 
\colhead{$\sigma_{\mathrm{Sep}}$} & 
\colhead{PA} & 
\colhead{$\sigma_{\mathrm{PA}}$} & 
\colhead{Correlation} & 
\colhead{Ref.} \\
\colhead{} & 
\colhead{(MJD)} & 
\colhead{(mas)} & 
\colhead{(mas)} & 
\colhead{(mas)} & 
\colhead{(mas)} & 
\colhead{(mas)} & 
\colhead{(mas)} & 
\colhead{($^\circ$)} & 
\colhead{($^\circ$)} & 
\colhead{($\rho$)} & 
\colhead{}
}
\startdata
14 Her c & 60448.77 & \nodata & \nodata & \nodata & \nodata & 1.115 & 0.005 & 225.84 & 0.26 & -0.5 & 1 \\
1RXS0342+1216 B & 54448.6 & \nodata & \nodata & \nodata & \nodata & 883 & 0.2 & 17.58 & 0.09 & \nodata & 2 \\
1RXS0342+1216 B & 54696.61 & \nodata & \nodata & \nodata & \nodata & 860 & 8 & 17.3 & 0.4 & \nodata & 3 \\
1RXS0342+1216 B & 54784.27 & \nodata & \nodata & \nodata & \nodata & 866 & 8 & 17.8 & 0.4 & \nodata & 3 \\
1RXS0342+1216 B & 55437.7 & \nodata & \nodata & \nodata & \nodata & 851 & 3 & 18.7 & 0.1 & \nodata & 2 \\
1RXS0342+1216 B & 55934.81 & \nodata & \nodata & \nodata & \nodata & 834 & 57 & 17.6 & 1.7 & \nodata & 4 \\
1RXS0342+1216 B & 56163.09 & \nodata & \nodata & \nodata & \nodata & 831 & 2 & 18.71 & 0.07 & \nodata & 5 \\
1RXS0342+1216 B & 56308.82 & \nodata & \nodata & \nodata & \nodata & 822 & 8 & 19.1 & 0.7 & \nodata & 5 \\
1RXS0342+1216 B & 58148.22 & \nodata & \nodata & \nodata & \nodata & 772.3 & 1.8 & 19.6 & 0.1 & \nodata & 6 \\
1RXS0342+1216 B & 59984.7 & \nodata & \nodata & \nodata & \nodata & 712.1 & 0.4 & 20.82 & 0.15 & \nodata & 7 \\
1RXS2351+3127 B & 55733.92 & \nodata & \nodata & \nodata & \nodata & 2392.2 & 2 & 91.77 & 0.05 & \nodata & 8 \\
1RXS2351+3127 B & 55880.38 & \nodata & \nodata & \nodata & \nodata & 2386.3 & 1.5 & 91.81 & 0.04 & \nodata & 8 \\
1RXS2351+3127 B & 56521.4 & \nodata & \nodata & \nodata & \nodata & 2391 & 4 & 91.63 & 0.02 & \nodata & 5 \\
1RXS2351+3127 B & 56521.4 & \nodata & \nodata & \nodata & \nodata & 2391 & 3 & 91.647 & 0.015 & \nodata & 5 \\
1RXS2351+3127 B & 56521.4 & \nodata & \nodata & \nodata & \nodata & 2390.7 & 1.1 & 91.65 & 0.01 & \nodata & 5 \\
1RXS2351+3127 B & 56521.4 & \nodata & \nodata & \nodata & \nodata & 2391.2 & 1.1 & 91.63 & 0.03 & \nodata & 5 \\
1RXS2351+3127 B & 56521.4 & \nodata & \nodata & \nodata & \nodata & 2391.6 & 1.7 & 91.643 & 0.014 & \nodata & 5 \\
1RXS2351+3127 B & 56521.4 & \nodata & \nodata & \nodata & \nodata & 2390 & 5 & 91.64 & 0.08 & \nodata & 5 \\
1RXS2351+3127 B & 58671.62 & \nodata & \nodata & \nodata & \nodata & 2395 & 2 & 90.71 & 0.1 & \nodata & 6 \\
1RXS2351+3127 B & 58005 & \nodata & \nodata & \nodata & \nodata & 2393 & 27 & 90.6 & 1 & \nodata & 10 \\
1RXS2351+3127 B & 58329 & \nodata & \nodata & \nodata & \nodata & 2427 & 49 & 90.1 & 0.9 & \nodata & 10 \\
2MASS J01225093$-$24 & 56211.9 & \nodata & \nodata & \nodata & \nodata & 1444 & 7 & 216.2 & 0.2 & \nodata & 9 \\
2MASS J01225093$-$24 & 56309.4 & \nodata & \nodata & \nodata & \nodata & 1448.6 & 0.6 & 216.14 & 0.08 & \nodata & 9 \\
2MASS J01225093$-$24 & 56309.4 & \nodata & \nodata & \nodata & \nodata & 1449.5 & 1.5 & 216.09 & 0.08 & \nodata & 9 \\
2MASS J01225093$-$24 & 56310.1 & \nodata & \nodata & \nodata & \nodata & 1452 & 5 & 216.1 & 0.4 & \nodata & 9 \\
2MASS J01225093$-$24 & 56472.3 & \nodata & \nodata & \nodata & \nodata & 1448 & 4 & 215.97 & 0.07 & \nodata & 9 \\
2MASS J01225093$-$24 & 56472.3 & \nodata & \nodata & \nodata & \nodata & 1433 & 10 & 216.4 & 0.4 & \nodata & 9 \\
2MASS J01225093$-$24 & 56520.9 & \nodata & \nodata & \nodata & \nodata & 1448 & 3 & 216.02 & 0.09 & \nodata & 2 \\
2MASS J01225093$-$24 & 56970.9 & \nodata & \nodata & \nodata & \nodata & 1450 & 1 & 215.98 & 0.02 & \nodata & 11 \\
2MASS J01225093$-$24 & 58651.8 & \nodata & \nodata & \nodata & \nodata & 1451 & 3 & 215.44 & 0.13 & \nodata & 12 \\
\enddata
\tablecomments{---This table represents a truncated version of the complete astrometric catalog compiled for all directly imaged objects in our sample. The full, machine-readable table containing all epochs, corresponding observational uncertainties, and complete reference mappings will be made available in electronic format. References shown in this table are as follows: 
(1) \citealt{BardalezGagliuffi2025}; 
(2) \citealt{Bowler2015a}; 
(3) \citealt{Janson2012}; 
(4) \citealt{Janson2014}; 
(5) \citealt{Bowler2015b}; 
(6) \citealt{Bowler_2020}; 
(7) \citealt{DoO2024}; 
(8) \citealt{Bowler2012}; 
(9) \citealt{Bowler2013};
(10) \citealt{Sanghi_2024};
(11) \citealt{Bryan_2016};
(12) \citealt{Bryan_2020}. 
A comprehensive list of references for the entire dataset includes \citet{Bardalez_Gagliuffi_2025, Bowler2015a, Janson2012, Janson2014, Bowler2015b, Bowler_2020, DoO2024, Bowler2012, Sanghi_2024, Bowler2013, Bryan_2016, Bryan_2020, Rosa_2015, Maire_2019, Rosa_2019, Currie_2022, Bowler_2025, bifani, Franson_2024, Janson_2021, Jia_2024, lacour_2021, Currie_2011, Chauvin_2012, Nielsen_2014, Nielsen_2020, Lagrange_2019, Wahhaj_2011, Ginski_2014, Itoh_2005, Matthews_2024, Townsend_2011, Kotilainen_2001, Gei_ler_2008, Rameau_2013, Nogueira_2024, Kuzuhara_2013, bonnefoy_2018, Brandt_2020, Brandt_Mirek_2021_dynmasses, Thalmann_2009, Janson_2011, bowler_2018, Currie_2010, Venkatesan_2025, Piffaretti_2006, Wu_2017, stolker_2021, Pearce_2019, Gei_ler_2012, Yamamoto_2013, Weible_2025, Nguyen_2020, Rickman_2024, Nielsen_2012, maire2016, Currie_2018, stolker_2025, Wagner_2020, Balmer_2024, Biller_2012, Lacour_2016, Balmer_2022, Rodigas_2014, Colling_2018, Koch_2019, Mingozzi_2019, Nowak_2024, maire_2024, Crepp_2014, Crepp_2015, chauvin2011, Chauvin_2023, Milli_2016, Delorme_2017, Grandjean_2019, rodriguez_2012, Bonavita_2017, Currie_2020, Cheetham2018, Peretti_2019, Crepp_2016, Crepp_2018, metchev_2004, Serabyn_2009, Bottom_2016, Rameau_2016, hd95086_mass, Orienti_2015, Johnson_Groh_2017, Franson_2022, Dainotti_2022, Kuzuhara_2022, Franson_2023, Tobin_2024, Currie_2025, Chauvin2017_HIP65426b, Cheetham_2019, Clarke_2002, Janson_2019, Chomez_2023, winter_2025, Roberts_2025, Mawet_2015, Mesa_2016, Liu2002, Boccaletti_2003, Crepp_2012, Lafreni_re_2009, Soummer_2011, Fukagawa_2009, Konopacky_2016, Currie_2012, Zurlo_2022, Carson_2013, squicciarini2022, Keppler_2018, Christiaens_2019, Muller2018_PDS70b, Haffert_2019, Wang__2020, Wang__2021, Wahhaj_2024, Close_2024, Blakely_2025, Christiaens_2024, trevascus_2025, Mesa_2019, Pradhan_2024, Mugrauer_2012, biller2010, Beust_2016, Bernardi_2026, Mann_2019, Ward_Duong_2015, Polehampton_2005, Kraus_2013, Lowrance_1999, Brandeker_2003, Galicher_2016, K_hler_2013, Semczuk_2022, Capelleveen_2025, Close_2025, Martinez_2021, Lafreni_re_2010, Ireland_2010, Bailey_2013, Wu_2015, Lazzoni_2026, Lafreni_re_2011, Lachapelle_2015, Langlois_2021, Schmidt_2008, Schmidt_2009, Neuh_2003, Chauvin_2003, Chauvin_2005, Ginski_2013, Sutlieff_2026, Lagrange_2020}}
\end{deluxetable*}
\clearpage

\bibliography{population}
\bibliographystyle{yahapj.bst}
\allauthors
\end{document}